\documentclass{amsart}

\usepackage{tikz-cd,subcaption}
\usepackage[all]{xy}

\usepackage[top=1in, bottom=1in, left=1in, right=1in]{geometry}
\usepackage{graphicx,hyperref,multicol,amsthm,amssymb,tikz,mathtools,xcolor,tikz,tikz-3dplot,ytableau,enumerate,appendix,comment}
\usepackage{makecell}

\newcommand{\Winf}{\mathcal{W}_{\infty}}

\newcommand{\WNtwo}{\mathcal{W}^{\mathcal{N}=2}_{\infty}}

\newcommand{\gluedR}[9]{%
  \begin{scope}[shift={#1}, scale=0.72, thick, line cap=round,
                every node/.style={font=\small}]
    \def\leg{1.1}\def\edge{1.4}%
    \coordinate (C) at (0,0);
    \coordinate (A) at ($(C)+(210:\edge/2)$);
    \coordinate (B) at ($(C)+(30:\edge/2)$);
    \draw (A) -- (B);
    \draw (A) -- ++(270:\leg) node[below] {$#2$};
    \draw (A) -- ++(150:\leg) node[above left] {$#3$};
    \draw (B) -- ++(90:\leg)  node[above] {$#4$};
    \draw (B) -- ++(-30:\leg) node[right] {$#5$};
    \node at ($(A)+(210:0.55)$) {$#6$};
    \node at ($(C)+(120:0.75)$) {$#7$};
    \node at ($(C)+(300:0.75)$) {$#8$};
    \node at ($(B)+(30:0.55)$)  {$#9$};
  \end{scope}%
}

\newcommand{\gluedF}[9]{%
  \begin{scope}[shift={#1}, scale=0.72, thick, line cap=round,
                every node/.style={font=\small}]
    \def\leg{1.1}\def\edge{1.4}%
    \coordinate (C) at (0,0);
    \coordinate (A) at ($(C)+(150:\edge/2)$);
    \coordinate (B) at ($(C)+(-30:\edge/2)$);
    \draw (A) -- (B);
    \draw (A) -- ++(90:\leg)  node[above] {$#2$};
    \draw (A) -- ++(210:\leg) node[left] {$#3$};
    \draw (B) -- ++(30:\leg)  node[above right] {$#4$};
    \draw (B) -- ++(270:\leg) node[below] {$#5$};
    \node at ($(A)+(150:0.55)$) {$#6$};
    \node at ($(C)+(60:0.75)$)  {$#7$};
    \node at ($(C)+(240:0.75)$) {$#8$};
    \node at ($(B)+(-30:0.55)$) {$#9$};
  \end{scope}%
}

\usetikzlibrary{calc}

\numberwithin{equation}{section}

\newtheorem{theorem}{Theorem}[section]
\newtheorem{definition}[theorem]{Definition}
\newtheorem{lemma}[theorem]{Lemma}
\newtheorem{remark}[theorem]{Remark}
\newtheorem{proposition}[theorem]{Proposition}

\newtheorem{corollary}[theorem]{Corollary}

\newtheorem{conjecture}[theorem]{Conjecture}

\def\vac{\textbf{\textup{1}}}

\newcommand{\CC}{\mathbb{C}}
\newcommand{\ZZ}{\mathbb{Z}}
\newcommand{\B}[1]{\textbf{#1}}

\newcommand{\T}[1]{\text{#1}}

\newcommand{\fr}[1]{\mathfrak{#1}}

\def\cA{{\cal A}}

\def\cA{{\mathcal A}}
\def\cB{{\mathcal B}}
\def\cC{{\mathcal C}}
\def\cD{{\mathcal D}}
\def\cE{{\mathcal E}}
\def\cF{{\mathcal F}}

\def\cH{{\mathcal H}}

\def\cJ{{\mathcal J}}

\def\cN{{\mathcal N}}

\def\cS{{\mathcal S}}

\def\cV{{\mathcal V}}
\def\cW{{\mathcal W}}

\def\ga{{\mathfrak a}}

\def\gg{{\mathfrak g}}

\def\gl{{\mathfrak l}}

\def\gn{{\mathfrak n}}
\def\go{{\mathfrak o}}
\def\gp{{\mathfrak p}}

\def\gs{{\mathfrak s}}

\title{$D_4$-ality of  $\mathcal N=2$ $\cW$-superalgebras}

\author{Thomas Creutzig}
\address{FAU Erlangen}
\email{creutzigt@math.fau.de}

\author{Volodymyr Kovalchuk}
\address{Department Mathematik, FAU Erlangen}
\email{v.dexter97@gmail.com}

\author{Andrew R. Linshaw}
\address{University of Denver}
\email{andrew.linshaw@du.edu}

\author{Arim Song}
\address{Department Mathematik, FAU Erlangen}
\email{arimsong11@gmail.com}

\author{Uhi Rinn Suh}
\address{Department of Mathematical Sciences and Research institute of Mathematics, Seoul National University}
\email{uhrisu1@snu.ac.kr}

\begin{document}
	\maketitle

\begin{abstract}
Universal structures like the $\cW_\infty$-algebra have turned out to be extremely useful tools in answering many questions in the theory of vertex (super)algebras. We recently constructed the universal $\cW^{\mathcal N=2}_\infty$-superalgebra as an analogue of $\cW_\infty$ with $\mathcal N=2$ superconformal structure and 
here we use the power of the universal structure to solve many problems of current interest for those vertex superalgebras that appear as subquotients of the $\cW^{\mathcal N=2}_\infty$-superalgebra: 

We prove that in these instances $\cW$-superalgebras can also be obtained via iterated quantum Hamiltonian reduction. We use this to introduce $X^\psi_{K,L,M,N}$-algebras as cosets of (iterated) reductions and in particular prove many isomorphism that can be organized in a $D_4$-ality of  $X$-algebras as suggested by Prochazka and Rap\v{c}\'ak and in analogy to the triality ($S_3$-ality) of the $Y$-algebras of Gaiotto and Rap\v{c}\'ak.

Corollaries of our studies are many conformal embeddings of $\cW$-algebras into $\mathcal N=2$ superconformal $\cW$-superalgebras. 
\end{abstract}

\section{Introduction}

The slogan of the present work is that universal structures allow one to answer many questions of current interest in the theory of vertex superalgebras. 

By a universal structure one means a vertex superalgebra (VsA) that depends on parameters (viewed as a VsA over rational functions in the parameters), such that all VsAs that have a certain type have to be quotients of specializations of the universal structure. The prime example is the $\cW_\infty$-algebra of  \cite{Lin21} that was used to prove the Gaiotto-Rap\v{c}\'ak triality conjectures \cite{GR, CL2}. By now there are more universal structures \cite{KL19, CKL24, CKL25} and in particular we recently constructed the $\mathcal N=2$ super conformal version $\cW^{\mathcal N=2}_\infty$ \cite{ CKLSS26} and used it to prove Ito's conjecture \cite{I1, I2}, that is, the coset realization of principal $\cW$-superalgebras of types $\mathfrak{sl}_{n+1|n}$. 

There are various timely problems of affine VsAs and $\cW$-superalgebras as reduction in stages or iterated reduction, conformal embeddings and new dualities. We use $\cW^{\mathcal N=2}_\infty$ to solve such problems for algebras that arise as specializations of the universal $\cW^{\mathcal N=2}_\infty$. We motivate and explain all our results in detail in Section \ref{sec:motivation} and here we give a quicker overview:

\subsection{Iterated quantum Hamiltonian reduction}

$\cW$-superalgebras are defined as quantum Hamiltonian reductions of affine VsAs with respect to the choice of a nilpotent element $f\in\gg_{\bar 0}$ \cite{KRW04, KW}. The element $f$ belongs to an $\gs\gl_2$-triple $\{ e, h, f\}$  and sometimes there exist two $\gs\gl_2$-triples $\{ e_1, h_1, f_1\}$ and $\{ e_2, h_2, f_2\}$ that centralize each other and such that $f = f_1 +  f_2$. In this case, one can compare the $\cW$-algebra associated to $f$ with the iteration of quantum Hamiltonian reductions $H_{f_2} H_{f_1}$. The idea/conjecture is that the iterated reduction coincides with the $\cW$-algebra associated to $f$ up to tensoring with suitable free field VsAs. 
This idea has been introduced in \cite{CDM}, proven in some cases in \cite{CFLN}. It is closely related to the reduction in stages for (finite) $\cW$-algebras studied in \cite{GJ1, GJ2}. Our first theorem says that this is indeed true for families of $\cW$-superalgebras of $\cN=2$ type, see Theorem \ref{thm: iterated} or Theorem $A$.
Besides being interesting in its own right, the iterated reduction results turns out to be very useful in proving the following statements.

\subsection{$D_4$-alities} 

By a duality of VsAs, one usually means an isomorphism of VsAs, e.g., the isomorphism $V_{\mathbb Z} \cong \cF(2)$ between the lattice VsA of the integer lattice and the VsA of two free fermions. 
Sometimes, one has more than just one interesting isomorphism of a given VsA and then these isomorphisms are sometimes organized by certain groups.
For example, recall the Feigin-Frenkel duality of principal $\cW$-algebras \cite{FF} and the coset construction of them in the simply laced case \cite{ACL}. In fact, this relation in type A is precisely the first instance of the triality of VAs at the corner of Gaiotto and Rap\v{c}\'ak \cite{GR}. In general, this is a conjectural isomorphism of cosets (the $Y^\psi_{M, N, L}$-algebras) of three different $\cW$-superalgebras. Using the universal structure $\cW_\infty$ of \cite{Lin21}, this conjecture has been proven if at least one of the $\cW$-superalgebras is already even, that is, a $\cW$-algebra \cite{CL2}. This triality is reviewed in Section \ref{subsection:triality} and its representation theoretical perspective in Section \ref{sec: rep motivation}.
In \cite{CL2}, a perspective of the triality in terms of the quantum geometric Langlands kernel VsAs of \cite{CG} has been given as well via a long and tedious character computation. We are able to replace this character computation by a more efficient argument, see Section \ref{sec:diaomond}. In particular, one can view the triality (and also the Feigin-Frenkel type duality of $X$-algebras) more naturally from the perspective of kernel VsAs, see Sections \ref{subsec:diaomond} and \ref{sec:diaomond}.

In Section \ref{seclgluings}, we define VsAs depending on four non-negative integer labels and a complex parameter $\psi$, the $X^\psi_{K, L, M, N}$-algebras as cosets of iterated quantum Hamiltonian reductions. These algebras had already been studied in physics \cite{PR} and are expected to describe the Borel-Moore homologies of instanton moduli spaces on the resolved conifold. 

Our aim is to find an analogue of triality of this algebra with the expectation that this more-ality is associated to a subgroup of $S_4$. The generating type of an $X^\psi_{K, L, M, N}$-algebra depends on $\rho = \frac{1}{2}(K-M -L+ N)$ and $\cW^{\mathcal N=2}_\infty$ is a universal structure for these algebras if $\rho = \frac{1}{2}$. 
We show that $\cW^{\mathcal N=2}_\infty$ tensored with two free fermions is a universal structure for these algebras if $\rho = -\frac{1}{2}$, see 
Prop. \ref{prop: W inf -1/2},  Thm. \ref{thm:W-1/2 extension} or Thm. B. In \cite{CKLSS26}, certain Feigin-Frenkel type dualities had already been proven and they translate to some isomorphisms of $X$-algebras of type $\rho=\frac{1}{2}$. Furthermore, as a result of iterated reduction theorem, we get more such isomorphisms for $X$-algebra of type $\rho = -\frac{1}{2}$, see Thm. \ref{thm: FF-1/2} or Thm. C.

In order to get more relations between $X$-algebras, we consider a weaker notion than isomorphism. This weaker notion we call stable equivalence and we say that two VsAs $V_1, V_2$ are stably equivalent (over the category of free fermion VsAs) if there exists free fermion VsAs $\cF(n_1), \cF(n_2)$ of some ranks $n_1, n_2$, such that $V_1 \otimes \cF(n_1) \cong V_2 \otimes \cF(n_2)$.  
This phenomenon is not new, e.g., Theorem 2.10 of \cite{CGL} shows that certain quantum Hamiltonian reduction of the large $\mathcal N=4$-superconformal algebras at level $1/2$ coincides with the $\mathcal N=1$ superconformal algebras times a single free fermion. See section 1.2 of \cite{CGL} for a detailed summary. Our next result is such stable equivalences between $X$-algebras of type $\rho = \frac{1}{2}$ and type $\rho = -\frac{1}{2}$, see Thm. \ref{thm: flip} or Thm. D.

In analogy to the triality of Gaiotto-Rap\v{c}\'ak \cite{GR}, we explain in Section \ref{sec:D4} that our Feigin-Frenkel type isomorphisms together with our stable equivalence theorem can be viewed as  $D_4$-alities of $X$-algebras as anticipated by Proch\'azka and Rap\v{c}\'ak. 

\subsection{Conformal embeddings} It has been a major endeavor over the last years to study conformal embeddings of affine VAs into $\cW$-algebras \cite{AKPP17, AKPP18, AKPP20, AMP, AvEM24, AACLMFP}. More generally (and more difficult), it is interesting if one can find conformal embeddings of $\cW$-superalgebras into larger ones. Our iterated reduction theorem is perfectly adapted to answer such questions and we find a few series of such conformal embeddings, see Thm. \ref{thm: collapsing} or Thm. E.

\subsection*{Acknowledgements}
We are thankful to Thibault Juillard for explaining to us the proof of Theorem \ref{thm: grading invariance}.
T. Creutzig is supported by DFG project Projektnummer 551865932. A. Linshaw is supported by NSF Grant DMS-2401382 and Simons Foundation Grant MPS-TSM-00007694. V. Kovalchuk and A. Song are supported by the Alexander von Humboldt Foundation. U.R. S. is supported by NRF Grant 2022R1C1C1008698 and Creative-Pioneering Researchers Program by Seoul National University.

\subsection*{Declaration on the use of AI}
No AI was used for this research project, except for making several diagrams.

\section{Motivation and detailed overview of results}\label{sec:motivation}
Consider a basic classical Lie superalgebra $\gg$. To the affine VsA $V^k(\gg)$ of $\gg$ at level $k$ and a nilpotent element $f\in\gg_{\bar 0}$, one can associate the $\cW$-algebra $H_f(V^k(\gg))$ via quantum Hamiltonian reduction $H_f$ \cite{KW}. The $\cW$-algebra only depends on the nilpotent orbit of $f$  and in particular, when $\gg=\gs\gl_N$, nilpotent orbits in $\mathfrak{sl}_N$ are parameterized by partitions of $N$. Those in turn are identified with Young tableaux with $N$ boxes. 
The partitions of type $N = n + 1 + \dots +1$ corresponds to a hook-type Young tableau. 
\begin{figure}[h!]
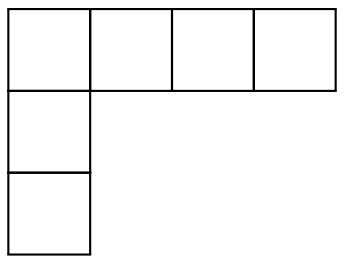

    \centering
\ydiagram{4,1,1}
    \caption{Young diagram associated to a hook-type nilpotent element $f_{4,1,1}\in\fr{sl}_{6}$.}
    \label{fig:placeholder}
\end{figure}

In particular, there are trialities of $Y$-algebras of types $A$ \cite{CL2} and $BDC$ \cite{CL3}, which generalize both the Feigin-Frenkel duality and the coset realization of principal $\cW$-algebras to $\cW$-algebras of hook-type. In general the isomorphisms are between cosets of $\cW$-algebras, so-called $Y$-algebras.   We will now first review the trialities in type $A$.

\subsection{Trialities of $\cW$-algebras of type $A$}\label{subsection:triality}

For any Lie superalgebra equipped with an even supersymmetric bilinear form, we denote the associated affine VsA of level $k$ by
\begin{equation} \label{eq: affine level shifted}
\mathcal{V}^{\psi_\gg}(\gg) = V^{k}(\gg), \qquad \psi_\gg=k+h^{\vee}_\gg.
\end{equation}
If there is no confusion, we omit $\gg$ and denote $\psi=\psi_\gg$. In this section, we consider the Lie superalgebra $\gg=\gg\gl_{M|N}$, whose dual Coxeter number is $h^{\vee}=M-N$. The corresponding affine VsA is defined via the supertrace form $(\cdot|\cdot)$ on $\gg$, which satisfies $k(a|a')=\frac{1}{2h^{\vee}_{\fr{gl}_M}}(a|a')_{\fr{gl}_{M}}$ for $a,a'\in \fr{gl}_M$ and  $h^{\vee}_{\fr{gl}_{M}}=M$. For a nilpotent element $f\in\gg_{\bar 0}$, one can associate the $\cW$-algebra of level $k$, denoted by
\begin{equation}
\cW^\psi(\gg,f)=H_f(\cV^{\psi}(\gg))=H_f(V^k(\gg))
\end{equation}
using the shifted level $\psi$ in \eqref{eq: affine level shifted}. The $\cW$-algebra depends on the nilpotent orbit of $f\in \gg\gl_{M}\oplus \gg\gl_N$, which is now parametrized by partitions of $M|N$. We say that $(m_1, \cdots, m_r|n_1, \cdots,n_s)$ is a partition of $M|N$ if $m_1 + \cdots + m_r =M$, $n_1+\cdots+n_s=N$ and $n_i$, $m_j$ are non-negative ordered integers, that is, $n_{i} \geq n_{i+1}\geq 0$ and $m_{i} \geq m_{i+1}\geq 0$ for all $i$. If $f$ corresponds to a partition $\lambda$ then we will often write $H_\lambda$ for $H_f$. We also include the tuple $(0,1^M|1^N)$, and define the corresponding VsAs by
\begin{equation} \label{eq: reduction by partition}
    H_{N-M,1^M|1^L}(\cV^{\psi}(\fr{gl}_{N|L})):=\begin{cases}
       \cW^{\psi}(\fr{gl}_{N|L},f_{N-M,1^M|1^L})& N>M,\\
        \cV^{\psi}(\fr{gl}_{M|L})\otimes (bc)^{M}\otimes (\beta\gamma)^{L}& N=M.
  \end{cases}
\end{equation}
This convention allows for uniform description of the triality. 
We denote the hook-type $\cW$-algebra appearing in \eqref{eq: reduction by partition} by
\begin{equation}
\cW^{\psi}_{L,M,N}:=H_{N-M,1^M|1^L}(\cV^{\psi}(\fr{gl}_{N|L})).
\end{equation}
This family of algebras includes many well-known families $\cW$-superalgebras of type $A$ as special cases - the principal $\cW^{\psi}_{0,0,N} = \cW^{\psi}(\fr{gl}_N)$, the subregular $\cW^{\psi}_{0,1,N} = \cW^{\psi}(\fr{gl}_{N},f_{N-1,1})$, the minimal $\cW^{\psi}_{0,N-2,N} = \cW^{\psi}(\fr{gl}_{N},f_{2,1^{N-2}})$, and the affine $\cW^{\psi}_{L,N-1,N} = \cV^{\psi}(\fr{gl}_{N|L})$.

We now define the $Y$-algebras, the main objects in the description of triality.
\begin{definition}\label{def:Yalg}
Let $L,M,N\geq 0$.
Then the $Y$-algebras are the VAs
    \begin{equation} \label{eq: def Y-alg}
        Y_{L,M,N}^{\psi}:=\begin{cases}
            \textup{Com}(\cV^{\psi-1}(\fr{gl}_{M|L}),\cW^{\psi}_{L,M,N}) & N\geq M,\\
             \textup{Com}(\cV^{-\psi}(\fr{gl}_{N|L}),\cW^{-\psi+1}_{L,N,M}) & N< M,
        \end{cases}
    \end{equation}
defined over a localization of a polynomial ring $\mathbb{C}[\psi]$.
\end{definition}

We associate $Y^{\psi}_{L,M,N}$ to the diagram in Figure \ref{fig:Yalg}, which comes from VAs at the corner \cite{GR} and S-duality of vertex
algebra \cite{CG}.

\newcommand{\threerayscustom}[6]{
    \def\angleA{30}
    \def\angleB{150}
    \def\angleC{270}

    \draw[thick] (0,0) -- (\angleA:0.8) node[above right] {#2};
    \draw[thick] (0,0) -- (\angleB:0.8) node[above left]  {#1};
    \draw[thick] (0,0) -- (\angleC:0.8) node[below]       {#3};

    \node at (90:0.5)  {#4};
    \node at (210:0.5) {#6};
    \node at (330:0.5) {#5};
}

\newcommand{\twonodediagram}[9]{
\def\len{1}
\coordinate (O) at (-\len/2,-\len/2);
\coordinate (P) at (\len/2,\len/2);

\draw (O) -- ++(-\len,0) node[above left] {\footnotesize{#1}};
\draw (O) -- ++(0,-\len) node[below left] {\footnotesize{#2}};
\draw (O) -- (P);

\draw (P) -- ++(\len,0) node[below right] {\footnotesize{#3}};
\draw (P) -- ++(0,\len) node[above right] {\footnotesize{#4}};

\node[left=6pt]  at (O) {#5};
\node[above=6pt] at ($(O)!0.5!(P)$) {#6};
\node[below=6pt] at ($(O)!0.5!(P)$) {#7};
\node[right=6pt] at (P) {#8};
}

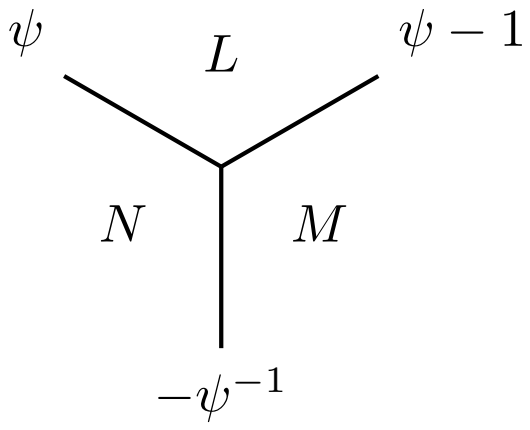
\begin{figure}[h!]
    \centering
     \begin{tikzpicture}[scale=1.5]
       \threerayscustom{{$\psi$}}{{$\psi-1$}}{{$-\psi^{-1}$}}{$L$}{$M$}{$N$}\label{fig:Yalg}
     \end{tikzpicture}
    \caption{$Y_{L,M,N}^{\psi}$-algebra diagram.}
    \label{fig:Yalg}
\end{figure}
The three labels in the picture come from expectation that there is a connection between the VA sitting at the vertex (corner) and the Kazhdan-Lusztig categories. We expect that there is a certain subcategory $KL_\phi(A|B)$ in the Kazhdan-Lusztig category $KL^\phi(\mathfrak{gl}_{A|B})$ such that the edges support braided tensor categories of boundary conditions of types $KL^\psi(\mathfrak{sl}_{N|L}),  KL^{\psi-1}(\mathfrak{sl}_{L|M})$ and $ KL^{-\psi^{-1}}(\mathfrak{sl}_{M|N})$. We explain our expectation in detail in Section \ref{sec: rep motivation}. Furthermore, the appearance of the diagram suggests an $S_3$-symmetry of the corresponding VA, which is manifested in the triality of $Y$-algebras, as stated below.

\begin{figure}[h!]
    \centering
    \begin{tikzpicture}[scale=1.8, >=Latex]
\def\R{3}

\coordinate (V12)  at ({\R*sqrt(3)/2}, {\R/2});
\coordinate (V0)   at (0, {\R});
\coordinate (V23)  at ({-\R*sqrt(3)/2}, {\R/2});
\coordinate (V132) at ({-\R*sqrt(3)/2}, {-\R/2});
\coordinate (V13)  at (0, {-\R});
\coordinate (V123) at ({\R*sqrt(3)/2}, {-\R/2});

\begin{scope}[shift={(V0)},scale=0.6]
    \threerayscustom{\footnotesize{$\psi$}}{\footnotesize{$\psi-1$}}{\footnotesize{$-\psi^{-1}$}}{$L$}{$M$}{$N$}
\end{scope}

\begin{scope}[shift={(V12)},scale=0.6]
    \threerayscustom{\footnotesize{$\psi^{-1}$}}{\footnotesize{$\psi^{-1}-1$}}{\footnotesize{$-\psi$}}{$M$}{$L$}{$N$}
\end{scope}

\begin{scope}[shift={(V23)},scale=0.6]
    \threerayscustom{\footnotesize{$1-\psi$}}{\footnotesize{$-\psi$}}{\footnotesize{$(\psi-1)^{-1}$}}{$L$}{$N$}{$M$}
\end{scope}

\begin{scope}[shift={(V13)},scale=0.6]
    \threerayscustom{\footnotesize{$(1-\psi^{-1})^{-1}$}}{\footnotesize{$(1-\psi^{-1})^{-1}-1$}}{\footnotesize{$\psi^{-1}-1$}}{$N$}{$M$}{$L$}
\end{scope}

\begin{scope}[shift={(V132)},scale=0.6]
    \threerayscustom{\footnotesize{$(1-\psi)^{-1}$}}{\footnotesize{$(1-\psi)^{-1}-1$}}{\footnotesize{$\psi-1$}}{$N$}{$L$}{$M$}
\end{scope}

\begin{scope}[shift={(V123)},scale=0.6]
    \threerayscustom{\footnotesize{$1-\psi^{-1}$}}{\footnotesize{$-\psi^{-1}$}}{\footnotesize{$(\psi^{-1}-1)^{-1}$}}{$M$}{$N$}{$L$}
\end{scope}

\draw[->]
  ($(V12)!0.6!(V0)$)
  -- 
($(V0)!0.6!(V12)$)
  node[midway, below left] {\footnotesize{$(12)$}};

\draw[->]
  ($(V23)!0.6!(V0)$)
  --
  ($(V0)!0.6!(V23)$)
  node[midway, below right] {\footnotesize{$(23)$}};

\draw[->]
  ($(V132)!0.6!(V23)$)
  --
  ($(V23)!0.6!(V132)$)
  node[midway, right] {\footnotesize{$(12)$}};

\draw[->]
  ($(V13)!0.6!(V132)$)
  --
  ($(V132)!0.6!(V13)$)
  node[midway, above right] {\footnotesize{$(23)$}};

\draw[->]
  ($(V13)!0.6!(V123)$)
  --
  ($(V123)!0.6!(V13)$)
  node[midway, above left] {\footnotesize{$(12)$}};

\draw[->]
  ($(V123)!0.6!(V12)$)
  --
  ($(V12)!0.6!(V123)$)
  node[midway, left] {\footnotesize{$(23)$}};

\useasboundingbox (-2,-2) rectangle (2,2);
\end{tikzpicture}
    \caption{Action of $S_3$ on $Y$-diagrams.}
    \label{fig:S3}
\end{figure}
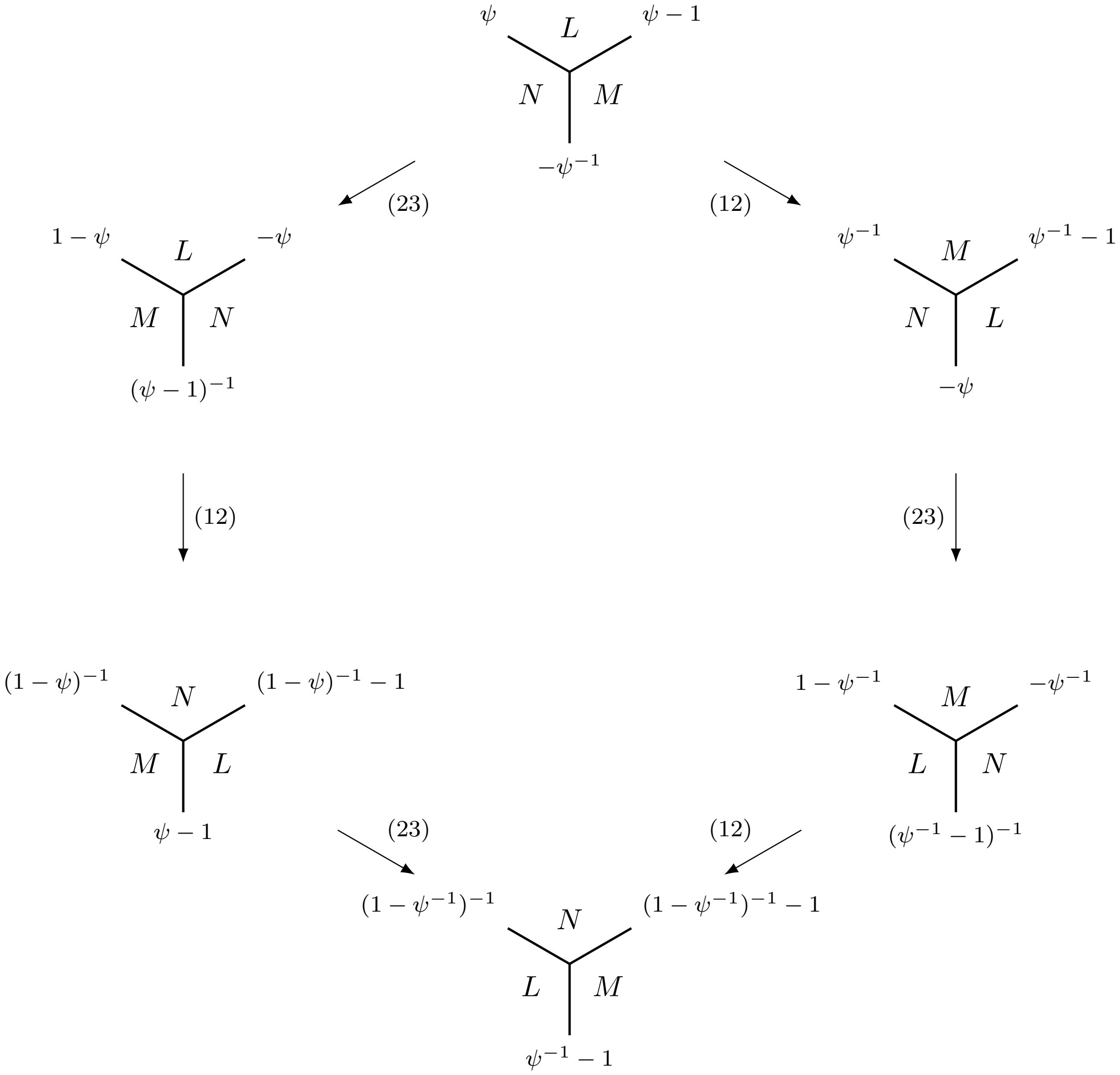

For appropriate permutation of the labels, introduce parameters $\epsilon_1,\epsilon_2,\epsilon_3$  
\[\epsilon_1+\epsilon_2+\epsilon_3=0,\quad \psi = -\frac{\epsilon_2}{\epsilon_1}\]
and write $Y_{N_1,N_2,N_3}^{\epsilon_1,\epsilon_2,\epsilon_3}=Y_{N_1,N_2,N_3}^{\psi}$. Note that the three labels in Figure \ref{fig:Yalg} are related to the ratio between the three parameters by
\begin{equation*}
    \psi-1=-\frac{\epsilon_3}{\epsilon_1}, \qquad -\psi^{-1}=-1-\frac{\epsilon_3}{\epsilon_2}.
\end{equation*}
Then, the triality conjecture states that the $Y$-algebras invariant under the permutation of the three areas and labels in Figure \ref{fig:Yalg}.
\begin{conjecture}\cite[Eq. 1.1]{GR}\label{conj: triality}
We have the following isomorphisms of one-parameter VAs
\begin{equation}\label{eq:triality}
    Y^{\epsilon_1,\epsilon_2,\epsilon_3}_{N_1,N_2,N_3}\cong Y_{N_{\sigma(1)},N_{\sigma(2)},N_{\sigma(3)}}^{\epsilon_{\sigma(1)},\epsilon_{\sigma(2)},\epsilon_{\sigma(3)}},\quad \sigma \in S_3,
\end{equation}
or in terms of the parameter $\psi$, 
\begin{equation*}
    Y^{\psi}_{N_1,N_2,N_3}\cong Y^{\psi^{-1}}_{N_2,N_1,N_3}\cong Y^{1-\psi}_{N_1,N_3,N_2}\cong Y^{(1-\psi)^{-1}}_{N_3,N_1,N_2}\cong Y^{1-\psi^{-1}}_{N_2,N_3,N_1}\cong Y^{(1-\psi^{-1})^{-1}}_{N_3,N_2,N_1}.
\end{equation*}
\end{conjecture}
The $S_3$-action in Conjecture \ref{conj: triality} is illustrated in Figure \ref{fig:S3}. 
At the level of $\psi$-parameter, $S_3$ arises as an anharmonic group. 
It is convenient to denote by $\widetilde\psi$ the Hölder conjugate of $\psi$, or equivalently, the common value
\begin{equation}\label{def:psiprime}
    \widetilde\psi=\frac{1}{1-\frac{1}{\psi}} = 1-\frac{1}{1-\psi},\quad (1-\psi)(1-\widetilde\psi)=1,\quad  \frac{1}{\widetilde\psi}+\frac{1}{\psi}=1.
\end{equation}
The triality \eqref{eq:triality} instantiates many celebrated isomorphisms:
\begin{itemize}
    \item The Feigin-Frenkel duality in type $A$ arises as $Y^{\psi}_{0,0,N}\cong Y^{\psi^{-1}}_{0,0,N}$, or the permutation $(12)$.
    \item The coset realization in type $A$ arises as $Y^{\psi}_{0,0,N}\cong Y^{\widetilde\psi}_{N,0,0}$, or the permutation $(13)$.
\end{itemize}

While in its full generality the Conjecture  \ref{conj: triality} yet stands, in \cite{CL2} it is shown to be true when at least one of the labels $N_1,N_2,N_3$ is zero, or equivalently, when $Y_{N_1,N_2,N_3}^{\psi}$ are \textit{simple}.
To distinguish these, we follow the notation of \cite{CL2} and denote the simple VAs
\begin{equation}
\begin{aligned}
        \cC^{\psi}(n,m)&:=\T{Com}(\cH,Y^{\psi}_{0,m,n+m})=\textup{Com}(\cV^{\psi-1}(\fr{gl}_m),\cW^{\psi}(\fr{sl}_{n+m},f_{n,1^m})),\\
 \quad \cD^{\psi}(n,m)&:=\T{Com}(\cH,Y^{\psi}_{m,0,n})=\begin{cases}
     \textup{Com}(\cV^{1-\psi}(\fr{gl}_m),\cW^{\psi}(\fr{sl}_{n|m},f_{n|1^m})) & n\neq m,\\
     \textup{Com}(\cV^{1-\psi}(\fr{gl}_n),\cW^{\psi}(\fr{psl}_{n|n},f_{n|1^n}))^{U(1)}&n=m,
 \end{cases}
\end{aligned}
\end{equation}
for the Heisenberg VA $\cH$.

\begin{theorem}[\cite{CL2}, Thm. 1.1] \label{thm: triality}
Let $n\geq m$ and $\widetilde{\psi}$ be defined as in \eqref{def:psiprime}.
Then we have the following isomorphisms of one-parameter VAs
\begin{equation} \label{eq: CL triality}
    \cD^{\psi}(n,m) \cong \cC^{\psi^{-1}}(n-m,m)\cong \cD^{\widetilde\psi}(m,n).
\end{equation}
\end{theorem}

\subsection{Representation theory behind trialities} \label{sec: rep motivation}

If Conjecture \ref{conj: triality} is true, then one can expect certain properties of $Y$-algebra modules, based on known results for Kazhdan-Lusztig categories. In this section, we recall some known results for Kazhdan-Lusztig categories and explain how it connects to the $Y$-algebra modules.

Let $\gg$ be a basic classical Lie superalgebra and consider the Kazhdan-Lusztig category $KL^{\psi}(\gg)$, that is, the category of weight modules of $\cV^\psi(\gg)$ on which $G[t]$ acts locally finitely with $G$ the Lie supergroup of $\gg$. Assume that $N\geq M \geq L$, as the other cases are similar. We recall below several known results concerning the Kazhdan--Lusztig category, together with the corresponding expectations for a more general setting.

\begin{enumerate}
    \item[(a)] By definition of $Y$-algebras, there is a functor
    \begin{equation}\label{eq:trialityfunctor1}
        KL^\psi(\mathfrak{gl}_{N|L}) \boxtimes KL^{\psi-1}(\mathfrak{gl}_{M|L}) \rightarrow Y^\psi_{L, M, N}\text{-mod}, \quad X \boxtimes Z \mapsto \text{Hom}_{KL^{\psi-1}(\mathfrak{gl}_{M|L})}(Z,H_{N-M,1^M|1^L}(X)) ).
    \end{equation}
    In a similar way, one also obtain functors
    \begin{align} \label{eq:trialityfunctor2}
        KL^{(1-\psi)^{-1}}(\mathfrak{gl}_{M|N}) \boxtimes KL^{(1-\psi)^{-1}-1}(\mathfrak{gl}_{L|N}) &\rightarrow Y^{(1-\psi)^{-1}}_{N,L,M}\text{-mod},  \\ \label{eq:trialityfunctor3}
        KL^{\psi^{-1}}(\mathfrak{gl}_{N|M}) \boxtimes KL^{-1+\psi^{-1}}(\mathfrak{gl}_{L|M}) &\rightarrow Y^{1-\psi^{-1}}_{M, N, L}\text{-mod}.
    \end{align}

    \item[(b)] The quantum Hamiltonian reduction on the category $KL^\psi(\gg)$ defines a braided tensor functor, where $\gg$ is a simply laced Lie algebra and $\psi$ is irrational \cite{CDN}. It is thus reasonable to expect that an analogous, or possibly weaker, statement holds for basic classical Lie superalgebras.
    
    \item[(c)] If $KL^{\psi-1}(\mathfrak{gl}_{M|L})$ is semisimple (e.g., $\psi$ is irrational and either $M=0$ or $L=0$), then under certain tensor category assumptions on $Y^\psi_{L, M, N}$-\text{mod}, the subcategory of $Y^\psi_{L, M, N}$-\text{mod} whose objects are direct sums of objects appearing in the decomposition of $\cW^\psi_{L, M, N}$ is braid-reversed equivalent to $KL^{\psi-1}(\mathfrak{gl}_{M|L})$ \cite{CKM2}. This result suggests that an analogous categorical relation may extend to the case where $KL^{\psi-1}(\mathfrak{gl}_{M|L})$ is not semisimple, possibly in a weaker form. 

    \item[(d)] For a simple Lie algebra $\gg$ and irrational $\psi$, there is a braid-reversed equivalence between $KL^\psi(\gg)$ and $KL^{-\psi}(\gg)$ \cite[Cor.1.4]{CKM2}. One might expect an analogous statement for basic classical Lie superalgebras.

    \item[(e)] It is well-known that for $\gg$ a simple Lie algebra and $\psi$ non-negative rational that $KL^\psi(\gg)$ is equivalent as a braided tensor category to the category of finite dimensional $U_q(\gg)$-modules of type $1$ with $q = \text{exp}\left(\frac{\pi i }{r^{\vee}\psi}\right)$, where $r^{\vee}$ is the lacing number of $\gg$ \cite{KL94a,KL94b}. In particular, this implies that
    \[
    KL^\psi(\gg) \cong KL^\phi(\gg) \qquad \text{for} \qquad \frac{1}{\psi} \equiv \frac{1}{\phi} \mod r^{\vee}
    \]
    under appropriate choices of braidings. Note that in this paper, the lacing number is always one, that is, $r^{\vee} =1$. It is natural to expect a similar statement for basic classical Lie superalgebras. This is in fact already a theorem in the simplest cases of $\gg = \gg\gl_{1|1}$ \cite{CMY22} and $\gg = \go\gs\gp_{1|2n}$ \cite{CMY26}.
\end{enumerate}

With the expectations listed above, one can deduce a functor related to the diagram in Figure \ref{fig:Yalg}. The functor \eqref{eq:trialityfunctor1} is expected to be braided tensor in the first factor by (b) and braid-reversed tensor in the second factor by (c). Moreover, by (d), $KL^{\psi-1}(\mathfrak{gl}_{M|L})$ should be braid-reversed equivalent to $KL^{-\psi+1}(\mathfrak{gl}_{M|L}) \cong KL^{\psi-1}(\mathfrak{gl}_{L|M})$. Thus, it gives a braided tensor functor
\begin{equation} \label{eq: KL Y expectation1}
        KL^\psi(\mathfrak{gl}_{N|L}) \boxtimes KL^{\psi-1}(\mathfrak{gl}_{L|M}) \rightarrow Y^\psi_{L, M, N}\text{-mod}.
\end{equation}
For \eqref{eq:trialityfunctor2}, one can argue similarly but also using (e). By (e), we have braided equivalences of categories
\begin{equation*}
    KL^{(1-\psi)^{-1}}(\gg\gl_{M|N})\cong KL^{-\psi^{-1}}(\gg\gl_{M|N}), \quad KL^{(1-\psi)^{-1}-1}(\gg\gl_{L|N})\cong KL^{\psi}(\gg\gl_{L|N})\cong KL^{-\psi}(\gg\gl_{N|L})
\end{equation*}
As before, apply the expectations in (b), (c), and (d) so that we obtain a braided tensor functor. One can argue similarly for \eqref{eq:trialityfunctor3}. Now, if we assume that the triality conjecture holds, then one has braided tensor functors
\begin{equation} \label{eq: KL Y expectation2}
\begin{aligned}
        KL^{-\psi^{-1}}(\mathfrak{gl}_{M|N}) \boxtimes KL^{\psi-1}(\mathfrak{gl}_{L|M}) &\rightarrow Y^\psi_{L, M, N}\text{-mod}.
\end{aligned}
\end{equation}
Combining \eqref{eq: KL Y expectation1} and \eqref{eq: KL Y expectation2}, we expect that there is a braided tensor functor
\begin{equation} \label{eq: Y-alg rep}
KL^\psi(\gg\gl_{N|L}) \boxtimes KL^{\psi-1}(\gg\gl_{L|M}) \boxtimes KL^{-\psi^{-1}}(\gg\gl_{M|N}) \rightarrow Y^{\psi}_{L,M,N}\text{-mod}.
\end{equation}
We further expect that there are certain subcategories $KL_{\phi}(A|B)\subset KL^{\phi}(\gg\gl_{A|B})$ such that $Y^\psi_{L, M, N}$ has a braided tensor category of modules of the form
\[
KL_\psi(N|L) \boxtimes KL_{\psi-1}(L|M) \boxtimes KL_{-{\psi}^{-1}}(M|N).
\]
This is how we pick the three labels of the $Y$-algebras in Figure \ref{fig:Yalg}.

\begin{remark}
    In (a), we only consider the $Y$-algebras obtained from even permutations in \(S_3\). The same argument applies to the $Y$-algebras obtained from odd permutations.
\end{remark}

\subsection{Iterated reduction} \label{sec: intro iterated}

Let $\gg$ be a basic classical Lie superalgebra and let $\{e_1, h_1, f_1\}$ and $\{e_2, h_2, f_2\}$ be two $\mathfrak{sl}_2$-triples in $\gg$ that commute with each other. Then $H_{f_1}(V^k(\gg))$ contains an affine vertex subalgebra $V^{k^\sharp}(\gg^\sharp)$ of some subalgebra $\gg^\sharp$ of $\gg$ at some level $k^\sharp$ depending on $k, \gg, f_1$. Moreover $\{e_2, h_2, f_2\} \subset \gg^\sharp$ and hence we can do a second reduction corresponding to $f_2$ viewed as a nilpotent element in $\gg^\sharp$. This is called the iterated reduction $H_{f_2}\left(H_{f_1}(V^k(\gg))\right)$ \cite{CDM} and it is conjectured and partially proven that for suitable $f_1$ and $f_2$, we have $H_{f_2}\left(H_{f_1}(V^k(\gg))\right) \cong  H_{f_1+f_2}(V^k(\gg))$ \cite{CFLN}. This is closely related to the reduction in stages for finite $\cW$-algebras studied in \cite{GJ1, GJ2}. Furthermore, it is related to the overall picture that universal structures can be obtained by gluing basic ones, a part of which is studied in \cite{CKL24, CKL25}.

One of the basic universal structures called $\cW_{\infty}$ was constructed in \cite{Lin21} and used in \cite{CL2} as a key tool to prove the trialities. $\cW_\infty$ is a VA that depends on two parameters and is strongly generated by one field in each conformal weight $2, 3, 4, \dots, \infty$. It has a universal property that guarantees that any one-parameter VA that has a strong generating type given by one field in each conformal weight $2, 3, \dots, N$ for some $N \in \mathbb Z_{\geq 3}$ needs to be a one-parameter quotient of the $\cW_{\infty}$. Proving the triality then amounts to showing that when one of the parameters is zero, the $Y^\psi_{L, M, N}$-algebras are of such a type and then identifying the one-parameter quotients.  

The $\mathcal{N}=2$ supersymmetric $\mathcal{W}_{\infty}$ algebra, $\mathcal{W}^{\mathcal{N}=2}_{\infty}$ algebra, is an $\mathcal N= 2$-analogue, that is, it is a two-parameter VsA with one $\mathcal N=2$-diamond at each conformal weight $1, 2, \dots, \infty$. The $\mathcal N=2$-diamond at weight $n$ consists of two even fields at weight $n, n+1$ and two odd fields at weight $n+\frac{1}{2}$. The diamond at weight one is just the $\mathcal N=2$ superconformal algebra and the other diamonds each correspond to a single module of this algebra. 
This algebra was constructed in \cite{CKLSS26} and was proven to satisfy a similar universal property to $\cW_\infty$. Another result in the paper is that $\mathcal{W}^{\mathcal{N}=2}_{\infty}$ is in fact a conformal extension of the tensor product of two copies of $\mathcal{W}_{\infty}$ and a Heisenberg VA. This property descends to one-parameter quotients and allows us to prove an iterated reduction in Theorem $A$. This is in fact our main result in the sense that the other ones are consequences. 
 
Let $K,L,M,N$ be nonnegative integers denoting Lie algebra ranks and denote by $\rho$ the half-integer 
\begin{equation}\label{def: rho}
    \rho:=\frac{1}{2}((K-M)-(L-N)),
\end{equation}
which corresponds to the half the {difference} of heights of nilpotent blocks $K-M$ and $L-N$.
Let $\cF(n)$ denote the free fermion algebra of rank $n$.

Similarly to \eqref{eq: reduction by partition}, we define the reduction
\begin{equation} \label{def:totalreduction}
    H_{K-M,1^M |L-N,1^N}(\cV^{\psi}(\gg\gl_{K|L})):=\left\{\begin{array}{ll}\cW^{\psi}(\gg\gl_{K|L},f_{K-M,1^M|L-N,1^N}), & K>M,\ L>N, \\
    H_{K-M,1^M|1^L}(\cV^{\psi}(\gg\gl_{K|L}))\otimes (bc)^M\otimes (\beta \gamma)^N, & K>M,\ L=N,\\
    H_{1^M|L-N,1^N}(\cV^{\psi}(\gg\gl_{K|L}))\otimes (bc)^N\otimes (\beta\gamma)^M, & K=M,\ L>N,\\
    \cV^{\psi}(\mathfrak{gl}_{K|L}) \otimes (bc)^M \otimes (\beta\gamma)^N \otimes (bc)^N\otimes (\beta\gamma)^M, &K=M,\ L=N.
    \end{array}\right.
\end{equation}
For the iterated reduction, we let
\begin{equation} \label{def:iteratedreduction}
    H_{1^M|L-N,1^N}H_{K-M,1^M|1^L}\cV^{\psi}(\gg\gl_{K|L}):=\left\{\begin{array}{ll}
    H_{f_{1^M|L-N,1^N}}H_{f_{K-M,1^M|1^L}}(\cV^{\psi}(\gg\gl_{K|L})), &K>M,\ L>N\\
    \cW^\psi(\gg\gl_{K|L},f_{1^M|L-N,1^N})\otimes (bc)^L\otimes (\beta \gamma)^M,& K=M,\ L>N,\\
    \cW^{\psi}(\gg\gl_{K|L},f_{K-M,1^M|1^L})\otimes (bc)^M\otimes(\beta\gamma)^N, & K>M,\ L=N, \\
    \cV^{\psi}(\mathfrak{gl}_{K|L}) \otimes (bc)^M \otimes (\beta\gamma)^N \otimes (bc)^N\otimes (\beta\gamma)^M, &K=M,\ L=N.
    \end{array}\right.
\end{equation}

\newtheorem*{thmA}{Theorem A}
\begin{thmA}[Thm. \ref{thm: iterated}]\label{thm:iterate reduction}
Let $K,L,M,N\in\mathbb{N}$ with $K-M \geq L-N\geq 0$.
Then we have an isomorphism of one-parameter VsAs
    \begin{equation}\label{conj: iterated}
    \begin{aligned}
    H_{1^M|L-N,1^N}H_{K-M,1^M|1^L}\cV^{\psi}(\fr{sl}_{K|L})& \cong H_{K-M,1^M|L-N,1^N}\cV^{\psi}(\fr{sl}_{K|L}), &\\
    H_{K-M,1^M|1^N}H_{1^K|L-N,1^N}\cV^{\psi}(\fr{sl}_{K|L})& \cong H_{K-M,1^M|L-N,1^N}\cV^{\psi}(\fr{sl}_{K|L})\otimes \cF(4\rho), &
    \end{aligned}
    \end{equation}
     where the first one holds when $M=0$, and the second one when $N=0$, and $\rho=1/2$.
\end{thmA}
The restrictions appearing at the end of Theorem A arise as follows.
First, the restriction $M=0$ or $N=0$ is due to Corollary \ref{cor:N=2 N=2}, where we use Theorem \ref{thm: hamiltonian via convolution}.
Next, the restriction $\rho=1/2$ is because only the universal object $\WNtwo = \cW_{1|1\times\infty}^{1/2}$ has been constructed, and the associated to the reconstruction theorem proven, see Theorem \ref{thm:N=2 reconstruction}.
If universal objects $\cW_{1|1\times\infty}^{\rho}$ were to be constructed for $\rho\neq 1/2$, then more cases of Theorem \ref{thm:iterate reduction} would follow using our methods.
We conjecture that isomorphisms \eqref{conj: iterated} continue to hold for the whole family $\fr{sl}_{K|L}$ with arbitrary $\rho$ and no restriction on the labels except the obvious one $K-M\geq L-N \geq 0$.

\subsection{Gluings}\label{seclgluings}
Recall from Section \ref{sec: rep motivation} that we expect that $Y_{L,M,K}^{\psi}$ to have a representation category of type
$KL_{\psi-1}(L|M) \subset KL^{\psi-1}(\gg\gl_{L|M})$. Similarly $Y^{1-\psi}_{M, N, L}$, which conjecturally is isomorphic to $Y^{\psi^{-1}}_{L, M, N}$, has a category of modules of type $KL_{\psi^{-1}-1}(L|M)$. Note that
\[
\frac{1}{\psi-1}+\frac{1}{\psi^{-1}-1}  = -1 \equiv 0 \mod 1.
\]
Therefore, by (d) and (e) in Section \ref{sec: rep motivation}, the two categories are expected to be braided-reversed equivalent and thus it should be possible to glue these two $Y$-algebras to a larger VsA via the theory of gluing of vertex operator algebras \cite{CKM2}.

While this Conjecture is out of reach, 
the following family of algebras arises naturally as such gluings.

\begin{definition}\label{def:X}
Let $K,L,M,N$ be nonnegative integers and let $\psi$ be a complex number. Set $\rho$ as in \eqref{def: rho}. If $\rho \geq 0$, then the $X$-algebras are defined as
    \begin{equation} \label{eq: X-alg1}
        X_{K,L,M,N}^{\psi}:=\begin{cases}
            \textup{Com}(\cV^{\psi}(\gg\gl_{M|N}),H_{K-M,1^M|L-N,1^N}\cV^{\psi}(\gg\gl_{K|L})), & K\geq  M,\ L\geq N,\\
            \textup{Com}(\cV^{-\psi}(\gg\gl_{K|L}),H_{M-K,1^K|N-L,1^L}\cV^{-\psi}(\gg\gl_{M|N})), & K<M,\ L<N,\\
        \end{cases}
        \end{equation}
If $\rho<0$, the $X$-algebras are the following composition of quantum Hamiltonian reduction functors
       \begin{equation} \label{eq: X-alg2}
        X_{K,L,M,N}^{\psi}:=\begin{cases}
            \textup{Com}(\cV^{\psi}(\fr{gl}_{M|N}),H_{1^M|L-N,1^N}H_{K-M,1^M|1^{L}}\cV^{\psi}(\fr{gl}_{K|L})) & K\geq M,\ L\geq N,\\
     \textup{Com}(\cV^{-\psi}(\fr{gl}_{K|L}),H_{M-K,1^K|1^L}H_{1^M|N-L,1^L}\cV^{-\psi}(\fr{gl}_{M|N})) & K<M,\ L<N,\\
        \end{cases}
    \end{equation}
    considered as one-parameter VsAs over a localization of the polynomial ring $\mathbb{C}[\psi]$.
    We say that the $X$-algebra $X^{\psi}_{K,L,M,N}$ is of type $\rho$ if the nonnegative integers $K,L,M,N$ satisfy the relation \eqref{def: rho}.
\end{definition}

\begin{figure}[h!]
\centering
\tikzset{xdiag/.style={thick, line cap=round, scale=0.72,
                       every node/.style={font=\small}}}

\begin{tikzpicture}[xdiag]
\def\gap{8.5}
\def\arrowstart{5.6}
\def\arrowend{\gap-1.6}
  \def\leg{1.1}
  \def\mid{1.2}

  \coordinate (A) at (0,0);
  \coordinate (B) at (30:4.0);

  \draw (A) -- ++(270:\leg) node[below] {$-\psi^{-1}$};
  \draw (A) -- ++(150:\leg) node[above left] {$\psi$};
  \draw (A) -- ++(30:\mid) coordinate (A1)
        node[pos=0.9, above, inner sep=7pt] {$\psi-1$};

  \draw (B) -- ++(90:\leg)  node[above] {$(1-\psi)^{-1}$};
  \draw (B) -- ++(-30:\leg) node[right] {$\psi$};
  \draw (B) -- ++(210:\mid) coordinate (B1)
        node[pos=0.9, above left, inner sep=1pt] {$\psi-1$};

  \draw[dashed] (A1) -- (B1);

  \node at ($(A)+(210:0.55)$) {$K$};
  \node at ($(A)+(330:0.55)$) {$M$};
  \node at ($(A)+(90:0.65)$)  {$L$};
  \node at ($(B)+(150:0.55)$) {$L$};
  \node at ($(B)+(30:0.55)$)  {$N$};
  \node at ($(B)+(270:0.55)$) {$M$};

  \draw[double, double distance=2pt, -{Implies[length=5pt]}]
    ({\arrowstart},1) -- ({\arrowend},1)
    node[midway, above=3pt] {\footnotesize Gluing};

  \def\edge{1.4}
  \coordinate (C) at (9.5,1);
  \coordinate (A) at ($(C)+(210:\edge/2)$);
  \coordinate (B) at ($(C)+(30:\edge/2)$);
  \draw (A) -- (B);
  \draw (A) -- ++(270:\leg) node[below] {$-\psi^{-1}$};
  \draw (A) -- ++(150:\leg) node[above left] {$\psi$};
  \draw (B) -- ++(90:\leg)  node[above] {$(1-\psi)^{-1}$};
  \draw (B) -- ++(-30:\leg) node[right] {$\psi$};
  \node at ($(A)+(210:0.55)$) {$K$};
  \node at ($(C)+(120:0.75)$) {$L$};
  \node at ($(C)+(300:0.75)$) {$M$};
  \node at ($(B)+(30:0.55)$)  {$N$};

\end{tikzpicture}

\medskip

\begin{tikzpicture}[xdiag]
\def\gap{8.5}
\def\arrowstart{5.6}
\def\arrowend{\gap-1.6}
  \def\leg{1.1}
  \def\mid{1.2}

  \coordinate (A) at ({4.0*cos(30)},0);
  \coordinate (B) at ($(A)+(150:4.0)$);

  \draw (A) -- ++(270:\leg) node[below] {$(\psi-1)^{-1}$};
  \draw (A) -- ++(30:\leg) node[above right] {$-\psi$};
  \draw (A) -- ++(150:\mid) coordinate (A1)
        node[pos=0.9, below left, inner sep=2pt] {$-\psi+1$};

  \draw (B) -- ++(90:\leg)  node[above] {$\psi^{-1}$};
  \draw (B) -- ++(210:\leg) node[left] {$-\psi$};
  \draw (B) -- ++(330:\mid) coordinate (B1)
        node[pos=0.9, above right, inner sep=1pt] {$-\psi+1$};

  \draw[dashed] (A1) -- (B1);

  \node at ($(A)+(330:0.55)$) {$K$};
  \node at ($(A)+(210:0.55)$) {$M$};
  \node at ($(A)+(90:0.65)$)  {$L$};
  \node at ($(B)+(30:0.55)$)  {$L$};
  \node at ($(B)+(150:0.55)$) {$N$};
  \node at ($(B)+(270:0.55)$) {$M$};

  \draw[double, double distance=2pt, -{Implies[length=5pt]}]
    ({\arrowstart},1) -- ({\arrowend},1)
    node[midway, above=3pt] {\footnotesize Gluing};

  \def\edge{1.4}
  \coordinate (C) at (9.5,1);
  \coordinate (A) at ($(C)+(330:\edge/2)$);
  \coordinate (B) at ($(C)+(150:\edge/2)$);
  \draw (A) -- (B);
  \draw (A) -- ++(270:\leg) node[below] {$(\psi-1)^{-1}$};
  \draw (A) -- ++(30:\leg) node[above right] {$-\psi$};
  \draw (B) -- ++(90:\leg)  node[above] {$\psi^{-1}$};
  \draw (B) -- ++(210:\leg) node[left] {$-\psi$};
  \node at ($(A)+(330:0.55)$) {$K$};
  \node at ($(C)+(60:0.75)$)  {$L$};
  \node at ($(C)+(240:0.75)$) {$M$};
  \node at ($(B)+(150:0.55)$) {$N$};
\end{tikzpicture}

\caption{The diagram for $X^{\psi}_{K,L,M,N}$ when Top: $K\geq M$ and $L\geq N$; Bottom: $K<M$ and $L<N$.} \label{fig: X-alg diagram}
\end{figure}
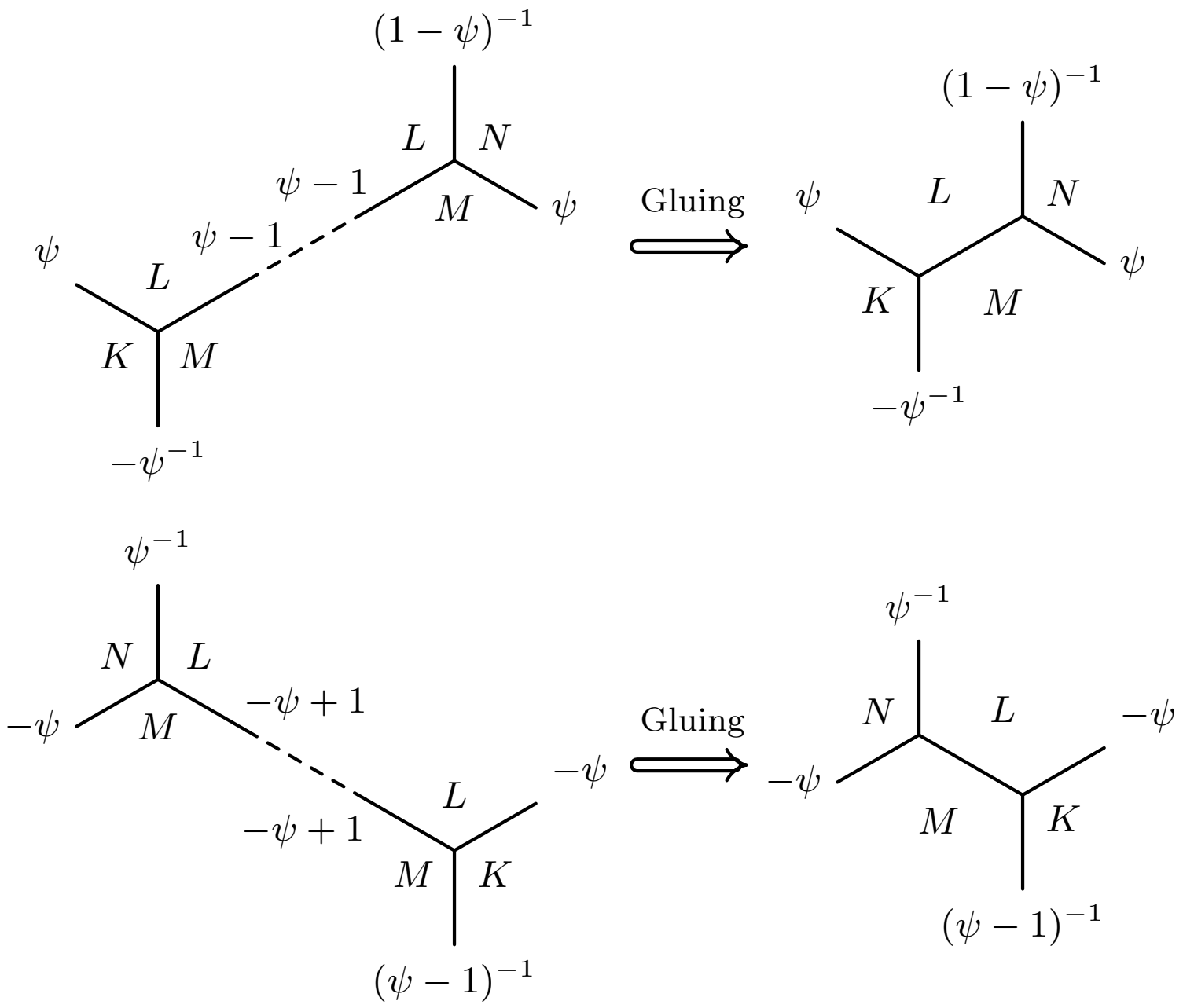

Note that in \eqref{eq: X-alg1} and \eqref{eq: X-alg2}, the level $\psi$ is fixed by the affine VsA that is being reduced. For example, when $K\geq M$ and $L\geq N$, the level is $\psi=k+h^{\vee}_{\fr{gl}_{K|L}}=k+K-L$. The following conformal extension is immediate from Definition \ref{def:X}. Under the assumption $K\geq M$ and $L\geq N$ with $\rho<0$, we have
\begin{equation}\label{eq:X=YY}
\begin{split}
    X^{\psi}_{K,L,M,N} \cong \ & \textup{Com}(\cV^{\psi}(\fr{gl}_{M|N}),H_{1^M|L-N,1^N}H_{K-M,1^M|1^{L}}\cV^{\psi}(\fr{gl}_{K|L}))\\
    \hookleftarrow \ & \textup{Com}(\cV^{\psi-1}(\fr{gl}_{M|L}),\cW^{\psi}(\fr{gl}_{K|L},f_{K-M,1^M|1^{L}}))
    \\\otimes& \textup{Com}(\cV^{\psi}(\fr{gl}_{M|N}),\cW^{\psi-1}(\fr{gl}_{M|L},f_{1^M|L-N,1^N}))\cong Y^{\psi}_{L,M,K}\otimes Y^{-\psi+1}_{M,N,L},
\end{split}
\end{equation}
Similarly, one also has an embedding $Y^{1-\psi}_{L,K,M}\otimes Y^{\psi}_{M,L,N}\hookrightarrow X^{\psi}_{K,L,M,N}$ when $K<M$ and $L<N$. We display these as a diagram in Figure \ref{fig: X-alg diagram}, where the bigger indices are always on the left. The purpose of the diagram is to express the fact that any given $X$-algebra is an extension of two commuting copies of the $Y$-algebras as in \eqref{eq:X=YY}.

\begin{remark}
    There exists another natural family of VAs arising as gluings of two $Y$-algebras, namely the iterates 
        \begin{equation*}
     \textup{Com}(\cV^{\psi}(\fr{gl}_{K+L}),H_{M-K,1^{K+L}}H_{N-L,1^{L+M}}\cV^{\psi}(\fr{gl}_{M+N})).
        \end{equation*}
    Our methods can be extended to handle those cases as well, given that one proves existence and uniqueness of the associated $\cW_{\infty}$-type algebras. 
    Since this has not yet been done, we omit discussion on these algebras from this work.
\end{remark}

\begin{figure}[h!]
\begin{center}
\begin{tikzpicture}[thick, line cap=round, >={Stealth}]
  \gluedR{(3,1)}{-\psi^{-1}}{\psi}{(1-\psi)^{-1}}{\psi}{K}{L}{M}{N}
  \gluedF{(10,1)}{\psi^{-1}}{-\psi}{-\psi}{(\psi-1)^{-1}}{K}{M}{L}{N}

  \draw[<-] (7.7,1.2) -- node[above] {$(14)(23)$} (5.5,1.2);
\end{tikzpicture}
\end{center} \caption{The identification of $X$-algebras} \label{fig: X-alg identity}
\end{figure}
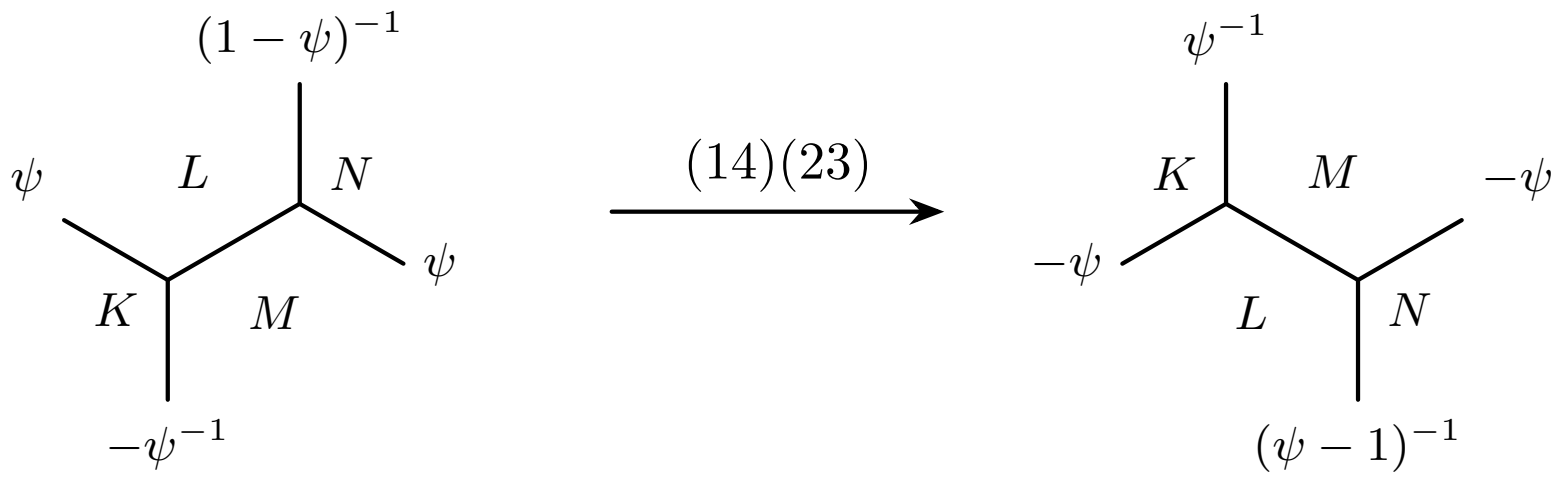

By definition, we have an obvious identification of $X$-algebras
\begin{equation} \label{eq: X-alg identity}
    X^{\psi}_{K,L,M,N}=X^{\psi}_{N,M,L,K},
\end{equation}
which trivially preserves the type $\rho$. As a diagram, this identification corresponds to Figure \ref{fig: X-alg identity}, where the RHS is the mirror image of the LHS.

For a fixed $\rho$, $X$-algebras of type $\rho$ fall in families with a {common} generating type. This suggests that for each $\rho$, there exists an associated universal structure denoted $\cW_{1|1\times\infty}^{\rho}$ that \textit{classifies} $X$-algebras of type $\rho$, i.e., it gives rise to $X$-algebras of type $\rho$ as one-parameter quotients.
One such algebra, $\cW^{\cN=2}_{\infty}=\cW_{1|1\times\infty}^{1/2}$, is already constructed in \cite{CKLSS26}.
In this paper, we do not prove the universal property of $\cW_{1|1\times\infty}^{-1/2}$ analogous to that of $\cW^{\cN=2}_{\infty}$, instead we define
\begin{equation}\label{def: W inf -1/2}
   \cW_{1|1\times\infty}^{-1/2}:= \cW^{\cN=2}_{\infty}\otimes \cF(2).
\end{equation}

\newtheorem*{thmB}{Theorem B}
\begin{thmB}[Prop. \ref{prop: W inf -1/2} and Thm. \ref{thm:W-1/2 extension}]\label{thm:W inf -1/2}
 $\cW_{1|1\times \infty}^{-1/2}$ classifies $X_{K,L,M,N}^{\psi}$ with $\rho=-\frac{1}{2}$ and $M$ or $L$ is zero.
 Moreover, $\cW_{1|1\times \infty}^{-1/2}$ is a conformal extension of the Heisenberg VA and two commuting copies of $\cW_{\infty}$-algebras. 
 The explicit forms of the generators of $\cW^{-1/2}_{1|1\times \infty}$ are given in the Appendix \ref{appW}.
\end{thmB}
In \cite{PR}, authors conjecture that $X$-algebras enjoy a Feigin-Frenkel type duality. 
This is already established for $\rho=\frac{1}{2}$ \cite{CKLSS26}, and in this work we prove it for the case $\rho=-\frac{1}{2}$.
\newtheorem*{thmC}{Theorem C}
\begin{thmC}[{Thm. \ref{thm: FF-1/2} and \cite[Thm. 9.2]{CKLSS26}}]\label{thm:FF}
Let $K-M-L+N=\pm1$, corresponding to $X$-algebras of $\rho=\pm\frac{1}{2}$ types. Assume that $K\geq M$ and $L \geq N$.
Then we have the following isomorphisms of one-parameter VsAs
    \begin{equation}\label{eq:FF}
        X^{\psi}_{K,L,M,N}\cong \begin{cases}
            X^{\psi^{-1}}_{K,M,L,N} & M\geq N, \ K\geq L,\\
            X^{\psi^{-1}}_{N,L,M,K} & M\leq N, \  K\leq L,
        \end{cases}
    \end{equation}
if one of the labels is zero when $\rho=\frac{1}{2}$, and if $L$ or $M$ is zero when $\rho=-\frac{1}{2}$.
\end{thmC}

Note that the Feigin-Frenkel type duality for $X$-algebras with $K<M$ and $L<N$ follows from applying the identity \eqref{eq: X-alg identity} to Theorem C. The case $X^{\psi}_{N+1,N,0,0} \cong X^{\psi^{-1}}_{N+1,0,N,0}$ provides a coset realization of $\cW^\psi(\gg\gl_{N+1|N})$; this is just Ito's conjecture \cite{I1,I2}, proved in \cite{CKLSS26}. More generally, for $\rho >0$, the expected Feigin-Frenkel duality $X^{\psi}_{K,L,0,0} \cong X^{\psi^{-1}}_{K,0,L,0}$ provides a conjectural coset realization for $\cW^{\psi}(\gg\gl_{K|L})$ for all $K\geq L$. In addition to the case $\rho = \frac{1}{2}$, this was also proven for $\rho = 0$ and $K = L= 2$ in \cite{CL0}. In \cite{ACL2}, similar coset realizations of principal $\cW$-superalgebras for orthosymplectic types are conjectured, as well as analogous conjectures for all exceptional types.
\begin{figure}[h!]
\begin{center}
\begin{tikzpicture}[thick, line cap=round, >={Stealth}]
  \gluedR{(3,-0.3)}{-\psi^{-1}}{\psi}{(1-\psi)^{-1}}{\psi}{K}{L}{M}{N}
  \gluedR{(10,1)}{-\psi}{\psi^{-1}}{\frac{\psi}{\psi-1}}{\psi^{-1}}{K}{M}{L}{N}

  \gluedR{(10,-2)}{-\psi}{\psi^{-1}}{\frac{\psi}{\psi-1}}{\psi^{-1}}{N}{L}{M}{K}

  \draw[<-] (7.7,1.2) -- node[above, sloped] {$(23)$} (5,0.5);
  \draw[<-] (7.7,-1.5) -- node[above, sloped] {$(14)$} (5,-0.5);
\end{tikzpicture}
\end{center}
\caption{Feigin-Frenkel type dualities for $X$-algebras when Top: $M\geq N$ and $K\geq L$; Bottom: $M<N$ and $K<L$.} \label{fig: FF duality for X}
\end{figure}
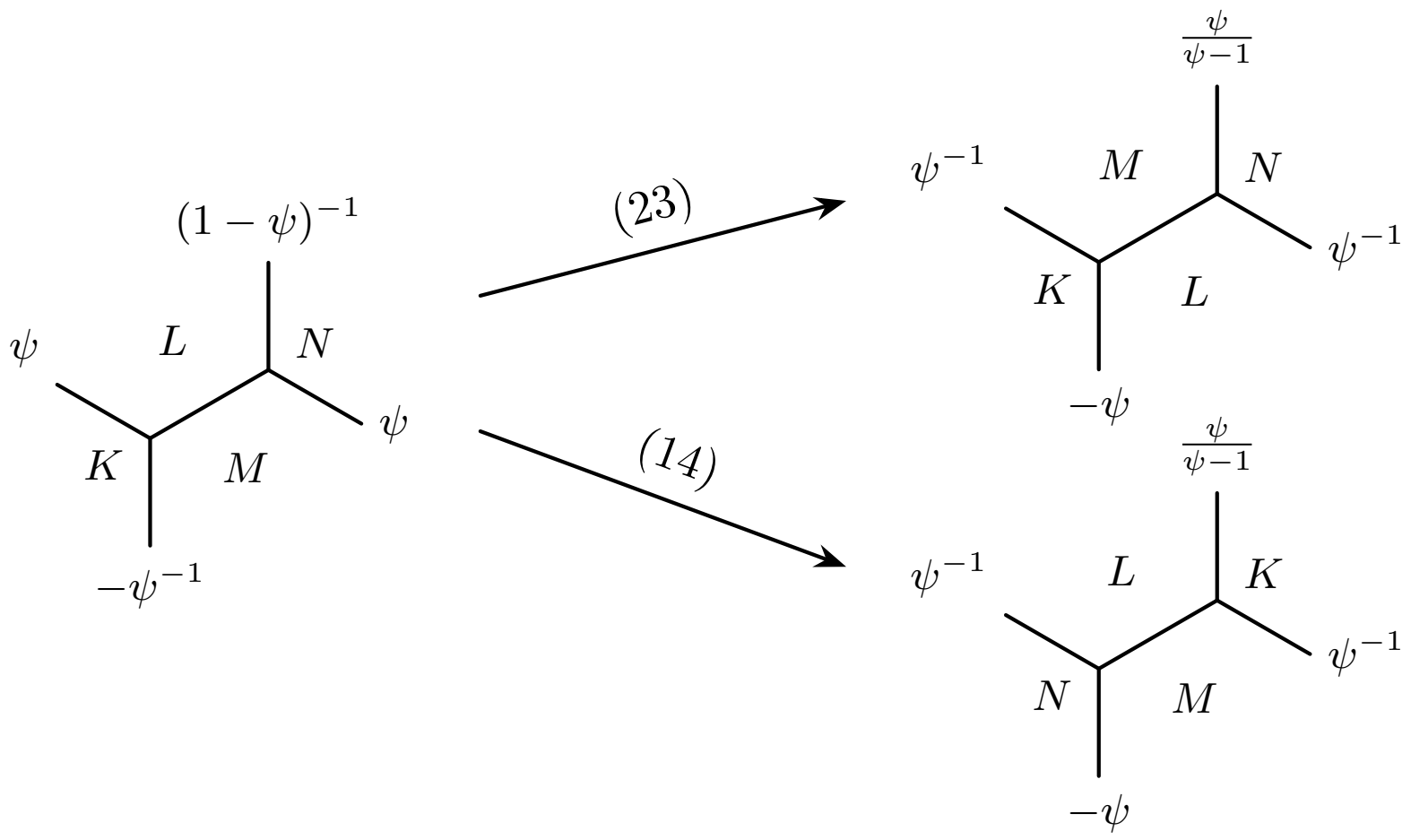

\subsection{Stable equivalence} \label{sec: intro stable equiv}
We now relax isomorphisms to stable equivalences to obtain more dualities under this weaker notion.
Motivated by the notion of stable equivalence in $K$-theory \cite{Atiyah}, we define an analogous one for  VsAs.
\begin{definition}\label{def:stable equiv}
Let $\cC$ be non-empty category of VsAs closed under tensor product.
We say that two VsAs $V$ and $V'$ are \textit{stably equivalent over $\cC$} if there exists a pair of objects $C, C'\in \cC$ such that there is an isomorphism of VsAs
\[\phi:V \otimes C\to V'\otimes C'.\]
In this case we write $V\simeq V'$.
\end{definition}
It is easy to see that it is an equivalence relation.
The concept that two VsAs are stably equivalent (without using this name) has been observed in VsAs for $S$-duality \cite{CG, CGL} and also in the so-called Urod phenomena \cite{BFL, ACF} and we are aware of this idea thanks to these works. 

\begin{figure}[h!]
\begin{center}
\begin{tikzpicture}[thick, line cap=round, >={Stealth}]
  \gluedR{(3,1)}{-\psi^{-1}}{\psi}{(1-\psi)^{-1}}{\psi}{K}{L}{M}{N}
  \gluedF{(10,1)}{-\psi^{-1}}{\psi}{\psi}{-(1+\psi)^{-1}}{L}{N}{K}{M}

  \draw[->] (5.5,1.2) -- node[above] {$(13)(24)$} (7.7,1.2);
\end{tikzpicture}
\end{center}
\caption{The stable equivalence for $X$-algebras} \label{fig: stable equiv}
\end{figure}
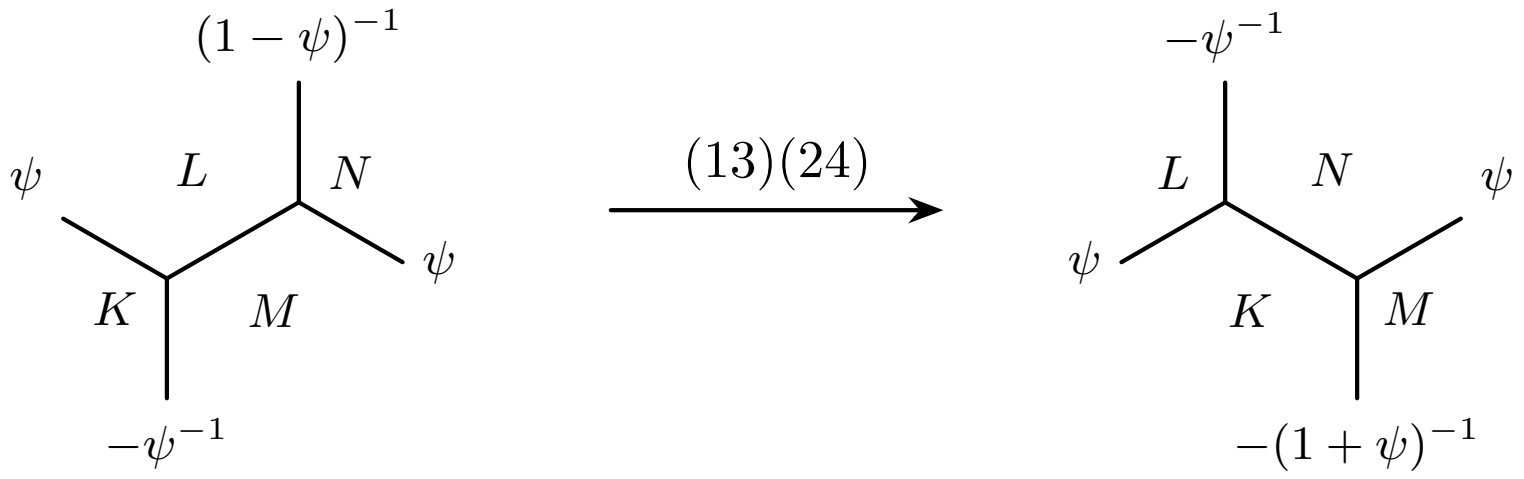

Of particular interest to us is the case when the category $\cC$ is the category of free fermion vertex operator superalgebras of finite rank $\cF:= \T{Cat}(\{\cF(n)|\ n\geq 0\})$.
\newtheorem*{thmD}{Theorem D}
\begin{thmD}[Thm. \ref{thm: flip}]\label{thm:stableequivalence}
Let $K-M-L+N=-1$, corresponding to $X$-algebras of $\rho=-\frac{1}{2}$ types.
Then we have the following stable equivalences over $\cF$ of one-parameter VsAs
\begin{equation}\label{eq:flip intro}
\begin{aligned}
X^{\psi}_{K,L,M,N}&\simeq X^{-\psi}_{L,K,N,M},&\\
\end{aligned}
\end{equation}
when the label $L$ or $M$ is zero.
\end{thmD}
 This is the flip duality of $X$-algebras conjectured in \cite{PR} for $\rho=\pm\frac{1}{2}$.
Combining the stable equivalence \eqref{eq:flip intro} with the identity \eqref{eq: X-alg identity}, we obtain $X^{\psi}_{K,L,M,N}\simeq X^{-\psi}_{M,N,K,L}$, which is summarized as the in Figure \ref{fig: stable equiv}.

\subsection{$D_4$-ality of $X$-algebras a la Gaiotto-Rap\v{c}\'ak}\label{sec:D4}

Let $\xi_1, \cdots ,\xi_4$ be four variables satisfying
\begin{equation*}
    \xi_1+\xi_2+\xi_3+\xi_4=0, \quad \psi=\frac{\xi_1+\xi_2}{\xi_1+\xi_3}
\end{equation*}
and write $X^{\psi}_{N_1,N_2,N_3,N_4}=X^{\xi_1, \xi_2,\xi_3,\xi_4}_{N_1,N_2,N_3,N_4}$.
Then, the isomorphisms in Sections \ref{sec: intro iterated} and \ref{sec: intro stable equiv} can be written uniformly as
\begin{equation}\label{D4}
X_{N_1,N_2,N_3,N_4}^{\xi_1,\xi_2,\xi_3,\xi_4}\simeq  X_{N_{\sigma(1)},N_{\sigma(2)},N_{\sigma(3)},N_{\sigma(4)}}^{\xi_{\sigma(1)},\xi_{\sigma(2)},\xi_{\sigma(3)},\xi_{\sigma(4)}},\quad \sigma \in D_4\subset S_4
\end{equation}
for $X$-algebras of type $\rho=\pm \frac{1}{2}$, where either $N_2$ or $N_3$ is zero if it is of type $\rho=-\frac{1}{2}$, and one of $N_i$'s is zero if it is of type $\rho=\frac{1}{2}$. Here, $D_4$ is the dihedral group of degree $4$ in $S_4$, generated by the identity in \eqref{eq: X-alg identity}, Feigin-Frenkel type duality in Theorem C, and $(12)(34)$ in Theorem $D$.
We expect that \eqref{D4} continues to hold for arbitrary labels $N_1,\dots,N_4$ and $\rho$.

\subsection{Application to conformal embeddings of $\cW$-algebras in $\cW$-algebras}

For vertex operator algebras $V$ and $W$, we say $W$ is an extension of $V$ if there is a conformal embedding 
$V \hookrightarrow W$. Over the last years such conformal embeddings of affine VAs into $\cW$-algebras had been of major interest \cite{AKPP17, AKPP18, AKPP20, AMP, AvEM24, AACLMFP}. A much less studied question is the general question of finding conformal embeddings of $\cW$-algebras into $\cW$-algebras and as an application, we can find such instances. 

\newtheorem*{thmE}{Theorem E}
\begin{thmE}[Thm. \ref{thm: collapsing}]\label{thm:conformalembeddings}
There is a quotient $\widetilde\cW^{1-\psi}(\fr{gl}_{n+s},f_{n,1^s})$ of $\cW^{1-\psi}(\fr{gl}_{n+s},f_{n,1^s})$ with a conformal embedding
\begin{equation}\label{eq:collapsing n=2}
\begin{split}
\phi: \widetilde\cW^{1-\psi}(\fr{gl}_{n+s},f_{n,1^s}) \hookrightarrow \cW_{\psi}(\fr{sl}_{n+1|n+s},f_{n+1|n,1^s})
\end{split}
\end{equation}
at the following levels
\begin{equation}\label{eq: s collapse}
\begin{aligned}
\psi_1 &=  - \frac{s-1}{n+2} &\psi_2 &=  - \frac{s}{n+1}& \psi_3 &=  - \frac{s-2}{n+1} &\psi_4 &=  - \frac{s}{n}.
\end{aligned}
\end{equation}
Moreover, the level $\psi_4$ is collapsing, i.e. map $\phi$ is an isomorphism.
Similarly, we have
\begin{equation}\label{eq:collapsing n=2}
\phi:\widetilde\cW^{1-\psi}(\fr{gl}_{n+r+1},f_{n+1,1^r})\otimes \cF(2)\hookrightarrow\cW_{\psi}(\fr{sl}_{n+r+1|n},f_{n+1,1^r|n})
\end{equation}
for some quotient $\widetilde\cW^{1-\psi}(\fr{gl}_{n+r+1},f_{n+1,1^r})$ of $\cW^{1-\psi}(\fr{gl}_{n+r+1},f_{n+1,1^r})$
at the following levels
\begin{equation}\label{eq: r collapse}
\begin{aligned}
\psi_1 &=  - \frac{r+1}{n+1} &\psi_2 &=  - \frac{r+2}{n}   & \psi_3 &=  - \frac{r}{n}  &\psi_4 &=  - \frac{r+2}{n-1}.
\end{aligned}
\end{equation}
Moreover, the level $\psi_3$ is collapsing, i.e., the map $\phi$ is an isomorphism.
\end{thmE}

\subsection{Application to Feigin-Frenkel type dualities}\label{subsec:diaomond}

We have one further application, namely, we can now give a much shorter proof of \cite[Theorem 1.2]{CL2} that doesn't require a tedious character computation. 
The point of this statement is that it gives a good perspective on the Feigin-Frenkel type dualities.

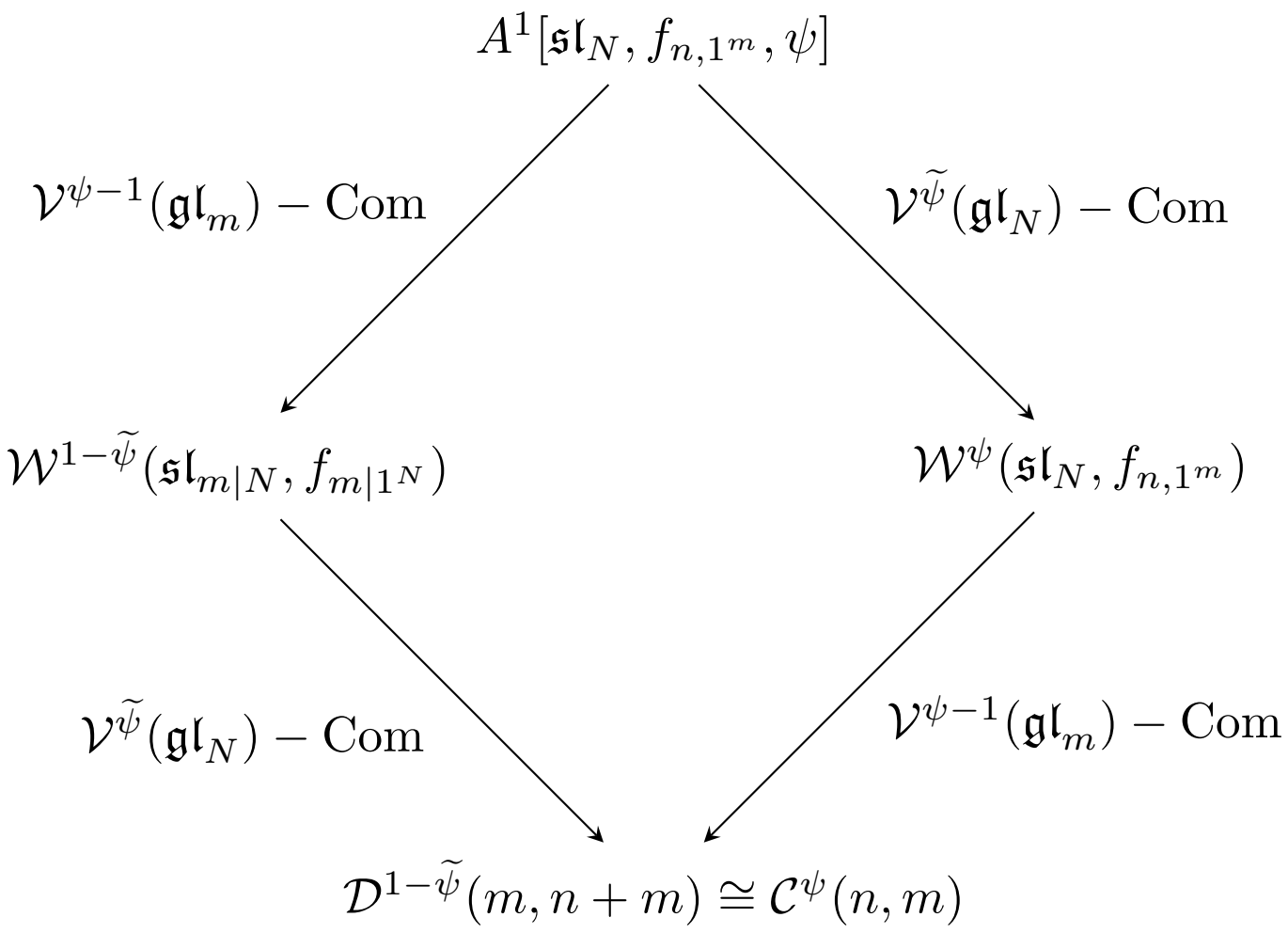
\begin{figure}[h!] 
    \centering
     \begin{tikzpicture}[>=stealth, scale=3]
      \node (T) at ( 0,  1) {$A^1[\fr{sl}_{N},f_{n,1^m},\psi] $};
      \node (L) at (-1,  0) {$ \cW^{1-\widetilde{\psi}}(\gs\gl_{m|N}, f_{m|1^{N}})$};
      \node (R) at ( 1,  0) {$ \cW^{\psi}(\gs\gl_{N}, f_{n,1^{m}})$};
      \node (B) at ( 0, -1) {$\cD^{1-\widetilde{\psi}}(m,n+m)\cong \cC^{\psi}(n,m)$};

      \draw[->] (T) -- node[above left]  {$\cV^{\psi-1}(\fr{gl}_m)-\textup{Com}$} (L);
      \draw[->] (T) -- node[above right] {$\cV^{\widetilde{\psi}}(\fr{gl}_N)-\textup{Com}$} (R);
      \draw[->] (L) -- node[below left]  {$\cV^{\widetilde{\psi}}(\fr{gl}_{N})-\textup{Com}$} (B);
      \draw[->] (R) -- node[below right] {$\cV^{\psi-1}(\fr{gl}_{m})-\textup{Com}$} (B);
    \end{tikzpicture}\qquad
    \caption{Kernel VA interpretation of the coset realization.}
    \label{fig:Yduality1}
\end{figure}

Let $N=n+m$ and let $\frac{1}{\psi}+\frac{1}{\widetilde{\psi}}=1$, where $\psi=k+N$ and $\widetilde{\psi}=l+N$. The VA $A^1[\gs\gl_{N},\psi]$ is a \textit{quantum geometric Langlands kernel VA} introduced in \cite{CG}. This algebra naturally contains the commuting pair $V^k(\gg\gl_{N})$ and $V^l(\gg\gl_N)$. For $f_{n,1^m}\in V^k(\gg\gl_N)$, one can consider the corresponding Hamiltonian reductions of the kernel VA denoted by $A^1[\gs\gl_N,f_{n,1^m},\psi]$. Thanks to \cite[Theorem 1.2]{CL2}, the affine coset of $A^1[\gs\gl_N,f_{n,1^m},\psi]$ can be identified with a hook-type $\cW$-algebra, and the Feigin-Frenkel duality in Theorem \ref{thm: triality} can be naturally obtained by the commutativity of coset functors. This is summarized in Figure \ref{fig:Yduality1}.

Now, one can combine this picture with the convolution of $\cW$-algebras \cite{CLNS}. The point is that one can use $A^1[\gs\gl_m, \psi]$ and its partner kernel VA $A^{-1}[\gs\gl_m, \psi]$ to define convolution operations. For this, let $V$ be a VA of CFT-type that contains $\cV^{-\psi}(\gs\gl_m)$ as a subalgebra, and let $\pi$ denote the rank one Heisenberg VA. Then, the kernel VAs $A^{\pm 1}[\gs\gl_m, \psi] \otimes \pi \otimes V$ have a diagonal action of $V^{-2h^\vee}(\gs\gl_m)$ as well as a diagonal action of a Heisenberg VA at level zero. Thus, one can take the corresponding relative semi-infinite Lie algebra cohomology
\[
*_{\pm 1}(V) := H^{\text{rel}}(\gg\gl_m, A^{\pm 1}[\gs\gl_m, \psi] \otimes \pi \otimes V).
\]
This is a new VsA that has an affine subVA $\cV^{-\phi}(\gs\gl_m)$ with $\phi$ being related to $\psi$ via $\frac{1}{\psi}+ \frac{1}{\phi} = \pm 1$.
The convolution Theorem in type A of \cite{CLNS} states that
\[
*_1(\cW^{\psi}(\gs\gl_N, f_{n, 1^m})) \cong \cW^{\psi^{-1}}(\gs\gl_{N|m}, f_{N, 1^m}), \qquad
*_{-1}(\cW^{\psi^{-1}}(\gs\gl_{N|m}, f_{N, 1^m})) \cong \cW^{\psi}(\gs\gl_N, f_{n, 1^m}).
\]
Thus, the convolution Theorem augments Figure \ref{fig:Yduality1} to Figure \ref{fig:Yduality2}:

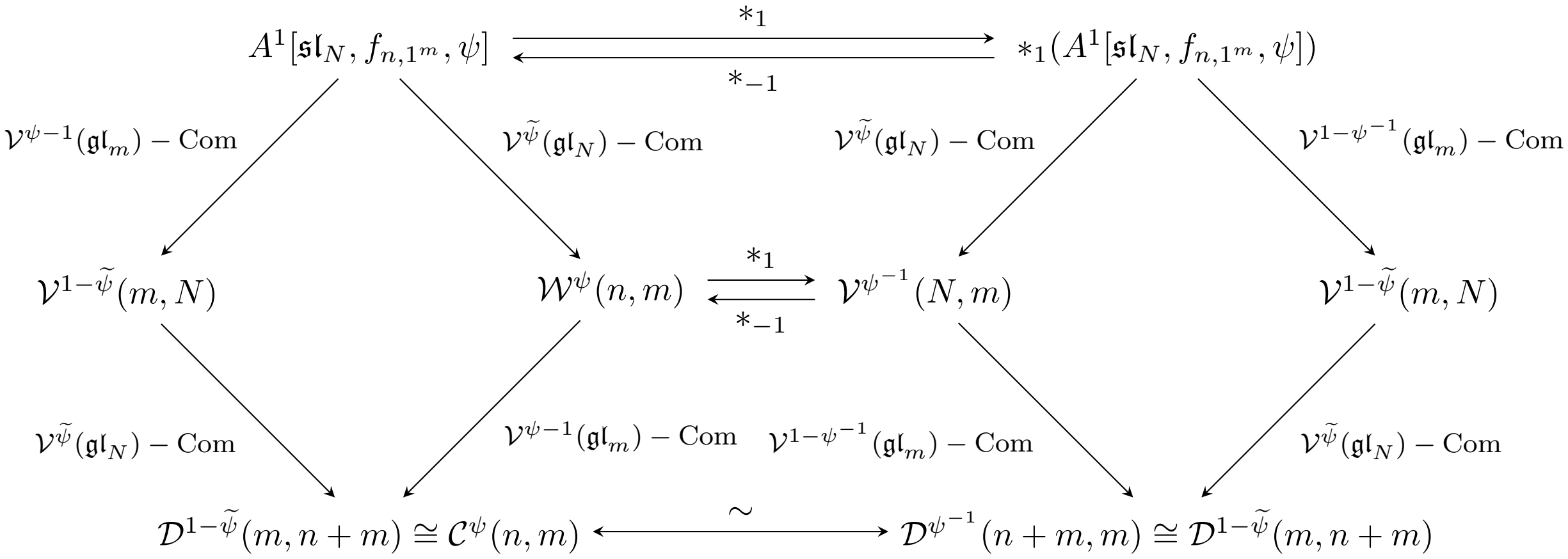
\begin{figure}[h!]
    \centering
     \begin{tikzpicture}[>=stealth, scale=2.5]

      \def\gap{3.3}

      \begin{scope}[name prefix=a-]
        \node (T) at ( 0,  1) {$A^1[\fr{sl}_{N},f_{n,1^m},\psi] $};
      \node (L) at (-1,  0) {$ \cV^{1-\widetilde{\psi}}(m,N)$};
      \node (R) at ( 1,  0) {$ \cW^{\psi}(n,m)$};
      \node (B) at ( 0, -1) {$\cD^{1-\widetilde{\psi}}(m,n+m)\cong \cC^{\psi}(n,m)$};

      \draw[->] (T) -- node[above left]  {\footnotesize{$\cV^{\psi-1}(\fr{gl}_m)-\textup{Com}$}} (L);
      \draw[->] (T) -- node[above right] {\footnotesize{$\cV^{\widetilde{\psi}}(\fr{gl}_N)-\textup{Com}$}} (R);
      \draw[->] (L) -- node[below left]  {\footnotesize{$\cV^{\widetilde{\psi}}(\fr{gl}_{N})-\textup{Com}$}} (B);
      \draw[->] (R) -- node[below right] {\footnotesize{$\cV^{\psi-1}(\fr{gl}_{m})-\textup{Com}$}} (B);
      \end{scope}

      \begin{scope}[name prefix=b-, shift={(\gap,0)}]
        \node (T) at ( 0,  1) {$*_1(A^1[\fr{sl}_{N},f_{n,1^m},\psi]) $};
        \node (L) at (-1,  0) {$ \cV^{\psi^{-1}}(N,m)$};
        \node (R) at ( 1,  0) {$\cV^{1-\widetilde{\psi}}(m,N)$};
        \node (B) at ( 0, -1) {$\cD^{\psi^{-1}}(n+m, m) \cong \cD^{1-\widetilde{\psi}}(m,n+m)$};

        \draw[->] (T) -- node[above left, pos=0.5]  {\footnotesize{$\cV^{\widetilde{\psi}}(\fr{gl}_N)-\textup{Com}$}} (L);
        \draw[->] (T) -- node[above right] {\footnotesize{$\cV^{1-\psi^{-1}}(\fr{gl}_m)-\textup{Com}$}} (R);
        \draw[->] (L) -- node[below left]  {\footnotesize{$\cV^{1-\psi^{-1}}(\fr{gl}_m)-\textup{Com}$}} (B);
        \draw[->] (R) -- node[below right] {\footnotesize{$\cV^{\widetilde{\psi}}(\fr{gl}_N)-\textup{Com}$}} (B);
      \end{scope}

      \draw[->, shorten <=3pt, shorten >=3pt]
        ($(a-T.east)+(0,0.04)$) -- node[above] {$*_1$} ($(b-T.west)+(0,0.04)$);
      \draw[->, shorten <=3pt, shorten >=3pt]
        ($(b-T.west)+(0,-0.04)$) -- node[below] {$*_{-1}$} ($(a-T.east)+(0,-0.04)$);

      \draw[->, shorten <=3pt, shorten >=3pt]
        ($(a-R.east)+(0,0.04)$) -- node[above] {$*_1$} ($(b-L.west)+(0,0.04)$);
      \draw[->, shorten <=3pt, shorten >=3pt]
        ($(b-L.west)+(0,-0.04)$) -- node[below] {$*_{-1}$} ($(a-R.east)+(0,-0.04)$);

      \draw[<->] (a-B.east) -- (b-B.west)
        node[midway, above] {$\sim$};

    \end{tikzpicture}
    \caption{Kernel VA interpretation of triality. Here $ \cW^{\psi}(A,B):=\cW^{\psi}(\fr{sl}_{A+B},f_{A,1^B})$ and $ \cV^{\psi}(A,B):=\cW^{\psi}(\fr{sl}_{A|B},f_{A|1^B})$ , and $\cC^{\psi}(A,B)$, and $\cD^{\psi}(A,B)$ denote the respective affine cosets.}
    \label{fig:Yduality2}
\end{figure}

We can apply the same argument to $A^1[\gs\gl_N,f_{n,1^m},f_{m\pm1,1^{n\mp1}},\psi]$ which is obtained by the Hamiltonian reduction of $A^1[\gs\gl_N,f_{n,1^m}]$ along $f_{m\pm1,1^{n\mp1}}\in V^l(\gg\gl_N)$. Then, by the iterated reduction, we can explain the Feigin-Frenkel type dualities for $X$-algebras in a similar way, see Figures \ref{fig:Xduality1} and \ref{fig:Xduality2}.

\subsection{Organization}
The paper is organized as follows.
In Section \ref{sec: VOAs}, we present the basics of VsAs and prove Proposition \ref{prop: splitting free fields}.
In Section \ref{sec: Ws}, we recall the definition of $\cW$-superalgebras as images of quantum Hamiltonian reduction functor, and as images of the convolution with shifted chiral differential operators. 
In Section \ref{sec: elentary properties of reduction}, we prove Lemmas \ref{lem:iterate strong generation}, \ref{lem: auto} and Corollary \ref{cor: simplicity X} that we later use to prove the main theorems.
In Section \ref{sec:N=2}, we recall the $\cN=2$ superconformal algebra, and $\cW$-algebras of $\cN=2$ type, along with key theorems of our previous work \cite{CKLSS26}. 
In Section \ref{sec:iterated}, we prove Theorem A.
In Section \ref{sec:Winf-1/2}, we prove Theorems B and C.
In Section \ref{sec:collapsing}, we prove Theorem D.
Finally, in Section \ref{sec:diaomond}, we give a new proof of Theorem \cite[Theorem 1.2]{CL2} and apply it to the kernel VAs to explain dualities for $X$-algebras.

\section{Vertex superalgebras}\label{sec: VOAs}

We assume general familiarity of the reader with the notion of vertex superalgebra (VsA) and operator product expansion (OPE) \cite{FBZ04}.
Let $V$ be a vector superspace with the parity decomposition into even $V_{\bar{0}}$ and odd $V_{\bar 1}$ subspaces so that $V=V_{\bar{0}}\oplus V_{\bar 1}$, and denote the parity function defined $p:V \rightarrow \mathbb{Z}/2\mathbb{Z}$. 
Let $R$ be a commutative ring. 
A VsA over $R$ is a VsA whose structure constants are elements of $R$ \cite{Lin21}.\footnote{In all our examples $R$ is either $\mathbb{C}$ or a localization of a polynomial ring in two variable along a finite set.}
A homomorphism of two VsAs $V$ and $W$ over $R$ is a map of $R$-modules preserving all the OPEs.
We denote by $\vac_V$ the vacuum vector of $V$; when $V$ is clear from the context, we denote the vacuum vector simply by $\vac$.
A VsA is \textit{simple over $R$} if for every nontrivial ideal $I$ the intersection $I\cap R\vac \neq \{0\}$.

For any element $A$ in a VsA, we denote the corresponding field by $A(z):=\sum_{n\in \mathbb{Z}}A_{(n)}z^{-n-1}$. 
A \textit{Virasoro field} $L(z)$ of central charge $c\in \mathbb{C}$ if it satisfies the OPE
\begin{equation}\label{OPE: viraosoro}
    L(z)L(w)\sim \frac{c}{2}{(z-w)^{-4}}+ {2L(w)}{(z-w)^{-2}}+{\partial L(w)}{(z-w)^{-1}}.
\end{equation}
When a VsA $V$ has a Virasoro field $L$, and $V$ decomposes as a direct sum of the eigenspaces of fixed half-integer conformal weight
\begin{equation} \label{eq: weight decomp}
    V=\bigoplus_{n\in \frac{1}{2}\mathbb{Z}}V[n],\quad L_{(1)}v:=\Delta(v)v=nv,\quad v\in V[n].
\end{equation}
then $V$ is called the \textit{conformal VsA}.
If $a\in V[n]$, then we say that $a$ has \textit{conformal weight} $n$. 
We say that $V$ is of \textit{CFT type} if all conformal weights $n$ in \eqref{eq: weight decomp} are nonnegative, weight spaces $V[n]$ are finite dimensional, and $V[0]=R\vac$. 

Let $V$ be a conformal VsA and $S\subset V$. 
We say that $S$ generates $V$ if $V$ is spanned by all the words $s^1_{(n_1)}\dotsb s^m_{(n_m)}\vac$ for $m\in\mathbb{Z}_{\geq0}$, $n_1,\dots,n_m \in\mathbb{Z}$ and $s\in S$;
if $n_1,\dots,n_m \leq -1$, i.e. $V$ is spanned by Poincar{\'e}-Birkhoff-Witt (PBW) monomials in $S$, then we say that $S$ \textit{strongly generates} $V$, and elements of $S$ are called \textit{strong generators}.
If $S$ consists of $n_1$ even generators of weight $e_1$, etc., and $m_1$ odd generators of weight $o_1$, etc., then we say $V$ has a \textit{strong generating type}
\begin{equation}\label{def: type}
{\cW\left(e_1^{n_1},\dots \big| o_1^{m_1},\dots\right).}
\end{equation}
We say that VsA $V$ is \textit{freely generated} by $S$ if PBW monomials in $S$ form a basis of $V$.

\subsection{Free field algebras and affine VsAs} \label{sec: FF and affine va}
Here we recall the relevant examples of VsAs. Let $U\cong \mathbb{C}^{r|2s}$ be a finite-dimensional vector superspace with an even supersymmetric non-degenerate bilinear form $B$; so the bilinear form restricts to an \textit{orthogonal} form on $\mathbb{C}^{r|0}$ and to the \textit{skew-symmetric} one on $\mathbb{C}^{0|2s}$, and $B(u,v)=0$ unless $u$ and $v$ have the same parity. The corresponding \textit{free superfermion VsA} $\cF(U)$ is a free VsA strongly generated by the $r$ odd fields $\{v_i\}_{i=1}^r$ and $2s$ even fields $\{v_i\}_{i=r+1}^{r+2s}$ with OPEs
\begin{equation*}
    v_i(z)v_j(w)\sim B(v_i,v_j)(z-w)^{-1}.
\end{equation*}
Note that if the bilinear form $B$ is nondegenerate, we have an isomorphism $\cF(U)\cong \cF(r)\otimes \cS(s)$, where $\cF(r)$ is the free fermion algebra of rank $r$ and $\cS(s)$ are the symplectic bosons of rank $s$ as in the notation of \cite{CL2}.

One of the special example of the free superfermion VsA is a \textit{charged free fermion VsA} $\cF(V\oplus V^*)$ defined for any vector superspace $V$. This is defined using the bilinear form given by
\begin{equation*}
    B(v, f)=f(v) \textup{ for } v\in V, \ f\in V^*, \quad B(V,V)=B(V^*,V^*)=0,
\end{equation*}
and extended supersymmetrically to $V\oplus V^*$. For $V\cong\CC^{m|n}$, the strong generators of $\cF(V\oplus V^*)$ are $2m$ (odd) fermions $\{\varphi^{i}, \varphi_i| \ 1\leq i \leq m\}$ and $2n$ (even) symplectic bosons $\{\beta^{i},\gamma^{i}| \ 1\leq i \leq n\}$ with the nonzero OPEs
\begin{equation}\label{OPEs: free fields}
    \varphi_i(z)\varphi^j(w) \sim \delta_{i,j}(z-w)^{-1}\sim \beta^i(z)\gamma^j(w).
\end{equation}
Note we have an isomorphism $\cF(V\oplus V^*)\cong \cF(2m)\otimes \cS(n)$. It enjoys many conformal vectors, of which we make a standard choice
\begin{equation}\label{vir: free fields}
    L^{\cF(V\oplus V^*)}:=\frac{1}{2}\sum_{i=1}^{m}:\!\partial\varphi^i\varphi_i\!:+\frac{1}{2}\sum_{i=1}^{n}(:\!\partial\beta^i\gamma^i\!:-:\!\beta^i\partial\gamma^i\!:), \quad {c=m-n}. 
\end{equation}

Denote by $\cH^k(n)$ the Heisenberg algebra of rank $n$ at level $k$; it is strongly generated by $n$ even fields $\{H^i|1\leq i \leq n\}$ with nonzero OPEs
\begin{equation}\label{OPE: heis}
H^i(z)H^i(w)\sim k(z-w)^{-2}
\end{equation}
and the usual conformal vector
\begin{equation}\label{vir: free fields}
    L^{\cH(n)}:=\frac{1}{2}\sum_{i=1}^{n}:\!H^iH^i\!:, \quad c=n. 
\end{equation}
When we wish to specify a choice of a strong generator, we will use notation $\pi^{H}:= \cH^k$, where \eqref{OPE: heis} determines level $k$. 
A well-known family obtained as extensions of Heisenberg VA are the \textit{lattice VsAs} $V_L$ associated with a lattice $L\subset \mathbb{R}^d$, see Chapter 5.2 of \cite{FBZ04} for details.
 
Let $\gg$ be a basic classical Lie superalgebra with a nondegenerate supersymmetric bilinear form $(\cdot|\cdot)$. 
Assume that $\mathfrak{g}$ is equipped with a supersymmetric invariant bilinear form $(\cdot|\cdot)$ normalized by $(\theta|\theta)=2$ for the highest root $\theta$ in the even part of $\mathfrak{g}$. 
Consider the affine Lie algebra $\hat{\gg}=\gg[t,t^{-1}]\oplus \CC D\oplus \CC K$ with Lie bracket
\begin{equation*}
    [a\otimes t^m,b\otimes t^n]=[a,b]\otimes t^{m+n}+m\, \delta_{m+n,0}K, \qquad [D,a\otimes t^n]=n\, a \otimes t^{n-1},
\end{equation*}
for $a,b\in \gg$, $m,n\in \ZZ$, and central $K$.
Let $\mathbb{C}$ be the trivial $\gg$-module.
Consider the induced $\hat{\gg}$-module by letting $D$ and $\gg\otimes t\CC[t]$ act trivially, and $K=k\, \textup{Id}$,
\begin{equation} \label{eq: affVOA}
    V^k(\gg)=U(\hat{\gg})\otimes_{U(\gg\otimes[t]\oplus\CC D\oplus\CC K)}\mathbb{C}.
\end{equation}
It is well-known that \eqref{eq: affVOA} has a structure of VsA called the \textit{universal affine VsA} $V^k(\gg)$ \textit{at level} $k\in \mathbb{C}$.

Let $\{u_{\alpha}|\alpha\in S\}$ be a basis of $\mathfrak{g}$, and let $p(\alpha)$ be the parity of $u_{\alpha}$.
The VsA $V^k(\gg)$ is freely generated by the fields $\{X_{\alpha}(z)\,|\,\alpha\in S\}$ over the ring $\mathbb{C}[k]$, with the OPE relations
\begin{equation}\label{OPEs: affine}
    X_{\alpha}(z) X_{\beta}(w)\sim {k (u_{\alpha}|u_{\beta}) }{(z-w)^{-2}}+\sum_{\gamma\in S}(u^{\gamma}|[u_{\alpha},u_{\beta}])X_{\gamma}(w){(z-w)^{-1}}.
\end{equation}
It has a conformal structure given by the Sugawara conformal vector 
\begin{equation}\label{vir: affine}
   L^{\gg}:=\frac{1}{2(k+h^{\vee})}\sum_{\alpha\in S} :\!X^{\alpha}X_{\alpha}\!:,\quad c=\frac{k \ \T{sdim}(\gg)}{k+h^{\vee}},
\end{equation}
where $X^\alpha$ is the generator corresponding to the dual basis $\{u^{\alpha}|\alpha\in S\}$ with respect to $(\cdot|\cdot)$.
In the case $\gg=\fr{gl}_{r|s}$, we use the convention that the bilinear form $(\cdot|\cdot)$ restricts to the normalized Killing form on $\fr{gl}_r \subset\gg\gl_{r|s}$.
In this paper we prefer to denote the affine VsAs as $V^{\psi}(\gg)$, where $\psi$ is the \textit{critically-shifted level} $\psi=k+h^{\vee}$. 
In the case of a Lie superalgebra $\gg\gl_{r|s}$ the dual Coxeter number is $h^{\vee}=r-s$.

\subsection{Modules} \label{sec: VA module}
Let $V$ be a VsA. 
A $V$-module $M$ is a vector superspace $M$ endowed with an action of $V$ via a map $Y_M:V\to\T{End}_S(M)[[z^{\pm1}]]$, see \cite{FHL93}. 
If $V$ is endowed with conformal vector $L$, then we may decompose $M$ as a direct sum of (generalized) eigenspaces $M[n]$ of conformal weight $n\in\mathbb{R}$.
A module $M$ is called \textit{ordinary} if $M$ is positive energy, i.e. $M[n]=0$ for $n<<0$, and subspaces $M[n]$ are finite dimensional.
We recall the \textit{contragradient module} $M' = \bigoplus_{n} M[n]^*$ is the $V$-module whose action is defined by conditions \cite{FHL93}
    \begin{equation} \label{eq: dual module}
        w(Y_{M}(u,z)v)=(Y_{M'}(e^{z{L_{(2)}}}(-z^{-2})^{{L_{(1)}}}u,z^{-1})w) (v), \quad u\in V,\quad v\in M,\quad  w\in M'.
    \end{equation}

In the case of superfermion VsA $\cF(U)$ the category formed by ordinary modules is isomorphic to that of vector spaces; there exists only one simple object, namely the VsA itself, and every other module is a finite direct sum thereof {\cite[Corollary 4.16]{LSS25}, \cite{AW22}}.
In the case of the Heisenberg algebra $\cH(n)$ the simple ordinary modules are given by \textit{Fock modules} $\pi^n_\mu$ for $\mu\in \mathbb{C}^n$ \cite{FBZ04}.

We recall $V^k(\gg)$-modules.
Note that for any $\gg$-module $M_0$, one can generalize \eqref{eq: affVOA} and induce
\begin{equation} \label{eq: induced module}
     M=U(\hat{\gg})\otimes_{U(\gg\otimes[t]\oplus\CC D\oplus\CC K)}M_0.
\end{equation}
 Since this is a restricted $\hat{\gg}$-module, one can view $M$ as a $V^k(\gg)$-module.

Let $P_+$ be the set of dominant integral weights for $\gg$, and denote by $L_{\mu}$ the simple $\gg$-module of highest weight $\mu\in P_+$. 
Take $M_0$ to be the $\gg$-module $L_\lambda$ for $\lambda\in P_+$, then the induced module $V^k_\mu$ is called the \textit{Weyl module} \textit{of} $\hat{\gg}$ \textit{at level} $k\in \CC$. 
Note that the contragredient dual module satisfies $(V^k_{\mu})'\cong V^k_{\mu'}$ for the dual weight $\mu'\in P_+$. 
The \textit{Kazhdan-Lusztig category} $\T{KL}_k(\gg)$ is the full subcategory of ordinary $V^k(\gg)$-modules. We
remark that for $k+h^{\vee}\notin \mathbb{Q}_{\geq 0}$ and $\gg$ a finite-dimensional simple Lie algebra, the category $\textup{KL}_k(\gg)$ is semisimple with the simple objects $V^k_{\mu}$ with $\mu\in P_+$ \cite{KL93}.

\begin{remark}
The word generic appears often in literature with different meanings.
In this paper, we say that a property of a VsA $V$ over $S$ is generic if it holds for a countable intersection of Zariski open subsets of $S$.
For example, in the case of $V^k(\gg)$ we have $S=\mathbb{C}[k]$, and a property is generic if it is true at all except countably many points in $\mathbb{C}$.
\end{remark}

\subsection{Splitting free fields}
Here we present Proposition \ref{prop: splitting free fields}, which plays an important role in many results of this paper. 
To state it we first set up the context.
 Suppose that $V$ is a VsA of CFT type that is $\frac{1}{2}\mathbb{Z}$-graded.
Furthermore, suppose it is of strong generating type
\begin{equation}\label{gentype}
  \cW\left(\left(\frac{1}{2}\right)^{2r},\dotsb \bigg|\left(\frac{1}{2}\right)^s,\dots \right)
\end{equation}
If $V$ is simple, then conformal weight and parity considerations imply that $2r$ bosons of conformal weight one-half generate $\cS(r)$, and $s$ fermions of conformal weight one-half generate $\cF(s)$.
Therefore $V$ contains the free field VsA $\cS(r)\otimes \cF(s)$ with $d=2r+s$ strong generators.

\begin{proposition}\label{prop: splitting free fields}
    Let $V$ be a simple VsA that of CFT type.
    Assume that $V$ has a strong generating type \eqref{gentype} with a minimal homogeneous strong generating set $SG=\{X^i|i\geq1\}$
    of conformal weights $\frac{1}{2} \leq \Delta_1 \leq \Delta_2 \leq \dots$, 
    where the number of strong generators with a fixed conformal weight is finite.
    Then we have an isomorphism of VsAs
    \[V \cong \cS(r) \otimes\cF(s) \otimes \textup{Com}(\cS(r) \otimes\cF(s), V).\] 
    Moreover, the coset $\textup{Com}(\cS(r) \otimes\cF(s), V)$ has a strong generating set $\{ Y^{i}|i> d\}$ of conformal weights $\Delta_{+1}\leq \Delta_{d+2}\leq \dots$, where $d=2r+s$.
\end{proposition}
\begin{proof}
Let $1 \leq i, j \leq d$. Then the OPE of $X^i$ with $X^j$ can only contain the vacuum
\[
X^i(z) X^j(w) \sim {a_{i, j}}(z-w)^{-1}, \quad a_{i, j} \in \mathbb C.
\]
Since $V$ is simple matrix $(a_{i,j})_{i,j=1}^d$ needs to be non-degenerate and hence these fields must generate a free field algebra $\cS(r) \otimes \cF(s)$.
{Since the category of ordinary modules of $\cS(r) \otimes \cF(s)$ is semisimple with the single simple object $\cS(r) \otimes \cF(s)$ it follows that}
\begin{equation}\label{factor free fields}
    V \cong \cS(r) \otimes \cF(s) \otimes \text{Com}(\cS(r) \otimes \cF(s), V).
\end{equation}
We prove the claim on the strong generators via induction for $n$. 
Let $\vac_F$ denote the vacuum of the free field algebra. 
According to the decomposition \eqref{factor free fields}, strong generator $X^{d+1}$ is of the form
\begin{equation}\label{eq: free field corrections}
    X^{d+1} = {|\, 0 \, \rangle_F} \otimes Y^{d+1}  + \sum_{a} F_a \otimes C_a, \quad \Delta(F_a)>0,
\end{equation}
for $F_a\in\cS(r) \otimes \cF(s)$ and $C_a\in\text{Com}(\cS(r) \otimes \cF(s), V)$, and such that $\Delta(F_a) + \Delta(C_a) = \Delta_{d+1}$. 
As $X^{d+1}$ is the strong generator of lowest conformal weight that is not  in $\cS(r) \otimes \cF(s)$ every element of $V$ of weight less than $\Delta_{d+1}$ is necessarily in $\cS(r) \otimes \cF(s)$. 
Hence $C_a$ can only be the vacuum of $\text{Com}(\cS(r) \otimes \cF(s), V)$ and so the strong generator $X^{d+1}$ can be replaced by $\vac_F \otimes  Y^{d+1}$. 
Inductively, assume that $X^{d+1}, \dots, X^m$ can be replaced by $|\, 0 \, \rangle_F \otimes Y^{d+1}, \dots, |\, 0 \, \rangle_F \otimes Y^m$ as desired. Then as before 
\[
X^{m+1} = \vac_F \otimes Y^{m+1}  + \sum_{a} F_a \otimes C_a, \quad \Delta(F_a)>0,
\]
for certain elements $F_a\in\cS(r) \otimes \cF(s)$ and $C_a\in\text{Com}(\cS(r) \otimes \cF(s), V)$, and such that $\Delta(F_a) + \Delta(C_a) = \Delta_{m+1}$. 
As the conformal weight of each $C_a$ is then less than $\Delta_{m+1}$ by induction hypothesis we can express them as normally ordered polynomials in the modes of the $Y^{d+1}, \dots, Y^m$ and so $X^{m+1}$ can be replaced by $\vac_F \otimes Y^{m+1}$.
\end{proof}

\section{$\cW$-algebras}\label{sec: Ws}
We recall the definition and basic properties of $\cW$-superalgebras. 
Throughout the section, denote by $\mathfrak{g}$ a basic classical Lie superalgebra with the nondegenerate supersymmetric invariant bilinear form $(\cdot|\cdot)$ normalized so that $(\theta|\theta)=2$ as before.
Fix any nilpotent element $f\in\mathfrak{g}_{\bar 0}$ and let $\Gamma$ be a \textit{good grading} on $\gg$ \cite{Hoyt12}, i.e., we have a decomposition 
\begin{equation} \label{eq: h eigenspace}
   \Gamma: \gg=\bigoplus_{n\in\frac{1}{2}\mathbb{Z}} \gg_{n},\quad [\gg_n,\gg_m]\subset\gg_{n+m},\quad f\in\gg_{-1},  \quad \T{ad} (f):\begin{cases}
       \gg_n \hookrightarrow\gg_{n-1} & n\geq -\frac{1}{2},\\
       \gg_n \twoheadrightarrow\gg_{n-1}& n\leq -\frac{1}{2},
   \end{cases}
\end{equation}
and $\gg^f:=\ker(\textup{ad}f)\subset \gg_{\leq 0}$ for $\gg_{\leq 0}=\bigoplus_{n\leq 0}\gg_n$. We assume that the grading $\Gamma$ is given by the adjoint action of an even element $x\in \gg_0$ and call such $(x,f)$ a \textit{good pair}. Note that the $\gs\gl_2$-triple $\{e,h,f\}$ in $\gg$ gives us a good pair $(x=\frac{h}{2},f)$, which in turn induces the Dynkin grading on $\gg$ via the eigenspace decomposition of $\textup{ad}x$. This provides an example of a good grading. A good grading $\Gamma$ is said to be \textit{even} if $\gg_{n}=\{0\}$ for $n\in \frac{1}{2}+\mathbb{Z}$.

Recall the basis $\{u_{\alpha}\,|\,\alpha\in S\}$ of $\mathfrak{g}$, where we now assume that each $u_{\alpha}$ is homogeneous with respect to the parity and good grading $\Gamma$.
Denote the subspaces by
\begin{equation*}
    {\mathfrak{n}}=\bigoplus_{n>0}\gg_n, \qquad \mathfrak{n}_-=\bigoplus_{n<0}\gg_n,
\end{equation*}
and let $\{u_{\alpha}\,|\,\alpha\in S_+\}$ be a basis of $\mathfrak{n}$. Note that using the bilinear form, one can take $\{u^{\alpha}\,|\,\alpha\in S\}$ as a basis of $\gg$, where $(u^{\alpha}|u_{\beta})=\delta_{\alpha,\beta}$.
In particular, $\{u^{\alpha}\,|\,\alpha\in S_+\}$ becomes a basis for $\mathfrak{n}_-$, so that $\fr{n}_-\cong \fr{n}^*$ as vector superspaces. 
For later, we further let $\{u_{\alpha}\,|\,\alpha\in S_{\frac{1}{2}}\}$ be a basis of $\gg_{\frac{1}{2}}$.

\subsection{$\cW$-algebras via quantum Hamiltonian reduction} \label{sec: W-alg as Hamiltonian}
We recall the Hamiltonian reduction associated with $f$ following \cite{KRW04,KW} in this section. 
The BRST complex for $\cW$-superalgebra $\cW^{\psi}(\gg,f;\Gamma)$ of level $k\in \mathbb{C}$ and good grading $\Gamma$ is given by
\begin{equation}\label{eq: complex}
    C^k(\gg,f;\Gamma)=V^k(\gg)\otimes \mathcal{F}(\fr{n}\oplus \fr{n}^*)\otimes \Phi({\gg_{\frac{1}{2}}}),
\end{equation}
where each tensor factor is the VsA:
\begin{enumerate}[$\bullet$]
    \item $V^k(\gg)$ is the universal affine VsA with level $k$ introduced in Section \ref{sec: FF and affine va}; it is freely generated by $\{X_{\alpha}\ |\ \alpha\in S\}$ whose parities \textit{coincide} with those of $u_{\alpha}$, and OPE relations \eqref{OPEs: affine}.
    \item $\mathcal{F}(\fr{n}\oplus \fr{n}^*)$ is the charged free fermion VsA associated with the vector space $\mathfrak{n}$ with the natural pairing
    ; we denote its generators by $\{\varphi^{\alpha},\varphi_{\alpha}\,|\,\alpha\in S_+\}$ whose parities are \textit{opposite} to those of $u_{\alpha}$, with OPE relations \eqref{OPEs: free fields}.
    \item $\Phi({\gg_{\frac{1}{2}}})$ is the neutral free fermion VsA associated with the vector superspace $\gg_{\frac{1}{2}}$; it is freely generated by $\{\Phi_{\alpha}\,|\,\alpha\in S_{\frac{1}{2}}\}$ whose parities \textit{coincide} with those of $u_{\alpha}$, with OPE relations
    \begin{equation*}
        \Phi_{\alpha}(z)\Phi_{\beta}(w)\sim (f|[u_{\alpha},u_{\beta}])(z-w)^{-1}.
    \end{equation*}
\end{enumerate}
Consider the following odd element in $C^k(\gg,f)$:
\begin{equation}\label{eq: d}
        d=\sum_{\alpha\in S_+}(-1)^{p(\alpha)}:\!\big(u_{\alpha}+(f|u_{\alpha})\big)\varphi^{\alpha}\!:-\frac{1}{2}\sum_{\alpha,\beta,\gamma\in S_+}(-1)^{p(\alpha)p(\gamma)}(u^\gamma|[u_\alpha,u_\beta]) :\!\varphi_{\gamma}\varphi^{\alpha}\varphi^{\beta}\!:+\sum_{\alpha\in S_{\frac{1}{2}}}:\!\varphi^{\alpha}\Phi_{\alpha}\!:,
\end{equation}
where $p(\alpha)$ is the parity of $u_{\alpha}$.
Then, the universal $\cW$-algebra of level $k\in \mathbb{C}$ is defined as the homology
\begin{equation*}
    \cW^\psi(\gg,f;\Gamma)=H(C^k(\gg,f;\Gamma),d_{(0)}),
\end{equation*}
where $\psi=k+h^{\vee}$ for the dual Coxeter number $h^{\vee}$ of $\gg$.
Set the generator
\begin{equation*}
    J_{a}=a+\sum_{\alpha,\beta\in S}(-1)^{p({\alpha})}(u^{\alpha}|[a,u_{\beta}]):\!\varphi_{\alpha}\varphi^{\beta}\!:,\quad a\in \gg.
\end{equation*}
Let $J_{\gg_{\leq 0}}=\textup{Span}_{\mathbb{C}}\{J_{a}\,|\,a\in \gg_{\leq 0}\}$ generate a universal affine VsA $V^{\tau_k}(\gg_{\leq 0})$ at the level $$\tau_k(u|v)=k(u|v)+\frac{1}{2}\kappa_{\gg}(u|v)-\frac{1}{2}\kappa_{\gg_0}(u|v),\quad u,v\in \gg_{\leq 0}.$$
Let $\varphi^{\gg_-}=\textup{Span}_{\mathbb{C}}\{\varphi^{\alpha}\,|\,\alpha\in \gg_{-}\}$ and let $\widetilde{C}^k(\gg,f;\Gamma)$ be the subcomplex generated by $J_{\gg_{\leq 0}}\oplus \varphi^{\gg_-}\oplus \Phi(\gg_{\frac{1}{2}})$.
Then, using the Künneth formula, one can show that
\begin{equation} \label{eq: W-algebra defined by building blocks}
    \cW^\psi(\gg,f;\Gamma)\simeq H(\widetilde{C}^k(\gg,f;\Gamma),d_{(0)}).
\end{equation}

Now, let $\mathbf{d}_0$ and $\mathbf{d}_2$ be the odd endomorphisms on $\widetilde{C}^k(\gg,f;\Gamma)$ commuting with $\partial$ and
\begin{equation} \label{eq: differentials for spectral}
    \mathbf{d}_0(J_a)=\sum_{\beta\in S_+}([f,a]|u_{\beta})\varphi^{\beta}, \quad \mathbf{d}_0(\varphi^{\alpha})=0, \quad \mathbf{d}_0(\Phi_{\alpha})=\varphi^{\alpha}, \quad \mathbf{d}_0(|0\rangle)=0,
\end{equation}
and $d_{(0)}=\mathbf{d}_0+\mathbf{d}_2$. Thanks to \cite[Lemma 4.1]{KW}, it follows that $\mathbf{d}_0$ and $\mathbf{d}_2$ are supercommuting differentials on $\widetilde{C}^k(\gg,f;\Gamma)$. Assign the $\ZZ\times \ZZ$ bidegree for elements in $\widetilde{C}^k(\gg,f;\Gamma)$:
\begin{equation} \label{eq: bigrading in BRST}
    \begin{aligned}
    \textup{deg}(J_{a})&=(-2j,2j), \quad a\in\gg_{j}, \\
    \textup{deg}(\varphi^{\alpha})&=(2j_{\alpha}-2,-2j_{\alpha}+1), \quad u_{\alpha}\in \gg_{j_{\alpha}}, \\
    \textup{deg}(\Phi_{a})&=(-1,1), \quad a\in\gg_{\frac{1}{2}}, \\
    \textup{deg}(\vac)&=(0,0), \quad \textup{deg}(\partial A)=\textup{deg}(A),\\
    \textup{deg}(:\!AB\!:)&=\textup{deg}(A)+\textup{deg}(B),
    \end{aligned}
\end{equation}
and let $\widetilde{C}^k_{p,q}$ be the subspace spanned by the elements of bidegree $(p,q)$. Note that the summations $p+q$ of the bidegree \eqref{eq: bigrading in BRST} are equal to their charges with the opposite sign. The bidegree of the differentials are
\begin{equation} \label{eq: degrees of differentials}
    \textup{deg}(\mathbf{d}_0)=(0,-1), \quad \textup{deg}(\mathbf{d}_2)=(-2,1).
\end{equation}
Combining \eqref{eq: degrees of differentials} with the spectral sequence argument, one obtains the following lemma.

\begin{lemma} \label{lem: tictactoe}
    Recall the odd endomorphisms $\mathbf{d}_0$ and $\mathbf{d}_2$ introduced in \eqref{eq: differentials for spectral}. Let $\mathbf{d}_1=0$ and $\mathbf{d}_l:=0$ for $l\geq 3$. Then for any $a\in \gg^f\cap \gg_{-m}$, there exists $X^a_{p}\in \widetilde{C}^k_{p,*}$ for $1\leq p \leq 2m$ such that
    \begin{equation} \label{eq: spectral relation}
        \mathbf{d}_i(J_a)=\sum_{j=0}^{i-1}\mathbf{d}_j(X^a_{2m-i+j})
    \end{equation}
    for all $i=1,2, \cdots, 2m$. Moreover, the fields $X^a_{p}$ are linear combinations of normally ordered products of $J_{x}, \Phi_{\alpha}$, and their derivatives.
\end{lemma}
\begin{proof}
    Applying \cite[Proposition 2.8]{KW}, one obtains the existence of such $X^a_p$'s. Next, we compare the total degree $p+q$ in \eqref{eq: spectral relation}, which equals to the charge of the field. Since the $\mathcal{W}$-algebra is concentrated on the charge $0$ space, each $X^a_p$ should have total degree $0$. It implies that $X^a_p$ does not involve the fields $\varphi^{\alpha}$'s.
\end{proof}

\begin{proposition}{\cite{KW,KRW04}}\label{prop:corrections}
Let $m$ be a nonnegative half-integer. 
Then the following holds:
    \begin{enumerate}
\item Let $a\in \gg^f\cap \gg_{-m}$. Then the $\cW$-superalgebra $\cW^\psi(\gg,f;\Gamma)$ is freely generated by the elements  \begin{equation}\label{eq:corrected generator}
    \omega(a)=J_a-\sum_{j=1}^{2m}X^a_{j}, \quad a\in \gg^f,
\end{equation} 
where the fields $X^a_{p}$ are the ones appearing in Lemma \ref{lem: tictactoe}. 
\item The $\cW$-superalgebra $\cW^\psi(\gg,f;\Gamma)$ has a Virasoro field $L$ of central charge
\begin{equation} \label{eq: cc of W-algebra}
    \frac{k\, \textup{sdim}\gg}{k+h^{\vee}}-12k(x|x)-\sum_{\alpha\in S_+}(-1)^{p(\alpha)}(12m_{\alpha}^2-12m_{\alpha}+2)-\frac{1}{2}\,\textup{sdim}\gg_{\frac{1}{2}},
\end{equation}
where $u_\alpha\in \gg_{m_\alpha}$ for a basis $\{u_{\alpha}\,|\,\alpha\in S_+\}$ of $\gn$. With respect to $L$, all strong generators $\omega(a)$ are homogeneous of conformal weight $1+m$ for $a\in \gg^f\cap \gg_{-m}$.
    \end{enumerate}
\end{proposition}

In the rest of the paper, we simply write $\cW^\psi(\gg,f)=\cW^\psi(\gg,f;\Gamma)$ for the Dynkin grading $\Gamma$ on $\gg$, when $\gg$ is a Lie superalgebra. For a Lie algebra $\gg$, we denote the $\cW$-algebra by $\cW^\psi(\gg,f)$ regardless of the grading, since one already has a grading invariance \cite{GJ2}.

\subsection{Quantum Hamiltonian reduction of modules} \label{sec: reduction of modules}
We recall the Hamiltonian reduction of a $\hat{\gg}$-module $M$ following \cite[Section 6]{KW}. Let $\gg$ be a basic classical Lie superalgebra with a nilpotent element $f$ in the even part of $\gg$. Assume that $\gg$ has a good grading $\Gamma$ given by the good pair $(x,f)$, and let $M_0$ be a $\gg$-module such that the $\gg$-action preserves the parity, $U(\gn)$ acts locally finitely on $M_0$, and
\begin{equation} \label{eq: grading on M}
    M_0=\bigoplus_{j\in \ZZ/2}(M_0)_j, \qquad x\cdot m=j\, m \ \textup{ for }\  m\in (M_0)_j
    \end{equation}
with each space $(M_0)_j$ finite dimensional. Consider the $\hat{\gg}$-module $M$ induced from $M_0$ \eqref{eq: induced module}. Then, one can consider the Hamiltonian reduction of $M$
\begin{equation*}
    H_f(M;\Gamma)=H(M \otimes \mathcal{F}(\gn\oplus \gn^*)\otimes \Phi(\gg_{\frac{1}{2}}),d^M_{(0)})
\end{equation*}
by taking the residue $d^M_{(0)}=\textup{Res}_{z}d(z)$ of the action of $d$ in \eqref{eq: d}. Then, using the Künneth formula as in \eqref{eq: W-algebra defined by building blocks}, one can show that the corresponding cohomology is isomorphic to
\begin{equation}
    H_f(M;\Gamma)\cong H(\widetilde{C}^k(\gg,f)\otimes M_0,d^M_{(0)}).
\end{equation}
Define the bigrading on $M_0$ by
\begin{equation} \label{eq: bigrading top space}
    \textup{deg}(m)=(-2j,2j), \qquad \textup{if}\quad m\in (M_0)_j
\end{equation}
and combine this with the bigrading \eqref{eq: bigrading in BRST}. Then, one can proceed with the spectral sequence argument again to obtain Theorem \ref{thm: KW}. In this paper, we focus on the case where $M_0=L_{\mu}$ is the simple $\gg$-module, and $M=V^k_{\mu}$ is the Weyl module for $\hat{\gg}$ of level $k$.

\begin{theorem} \label{thm: KW}
Let $f\in \gg$ be a nilpotent element of $\gg$.
Then the following holds:
\begin{enumerate}
     \item The cohomology $H_f(M;\Gamma)$ is concentrated on degree $0$. Moreover, as a vector space, the reduced module $H_f(M;\Gamma)$ has a basis corresponding to
     \begin{equation}
         \{\partial^{n_1}J_{a_{i_1}}\cdots \partial^{n_t}J_{a_{i_t}}m_j\,|\ i_1\leq \cdots \leq i_t,\  n_s\geq 0,n_s<n_{s+1} \textup{ if }i_s=i_{s+1}, \  m_j\in M_0\},
         \end{equation}
    where $\{a_i\}$ is a basis of $\ker(\textup{ad}f)\subset \gg$ and $\{m_j\}$ is a basis of $M_0$. In other words, $H_f(M)$ is spanned by the PBW monomials in $\cW^{\psi}(\gg,f)$ acting as a negative mode on $M_0$.
    \item Let $w\in (M_0)_{\mu} $ have a conformal weight $\Delta$, then there exists a correction of $w$
    \begin{equation}\label{eq: deform module}
        H_f(w)=w+\sum_{v<w}C^{w}_{\mu,v} v,
    \end{equation}
     that gives rise to a non-zero cohomology class of conformal weight $\Delta - \mu$. In \eqref{eq: deform module}, $v<w$ means $p(v)<p(w)$, where $p$ picks up the first component of the bigrading \eqref{eq: bigrading in BRST} and \eqref{eq: bigrading top space} by $\textup{deg}(v)=(-p(v),-q(v))$.
\end{enumerate}
\end{theorem}
\begin{proof}
See \cite{Ar15, FG10} for the first statement.
For the second statement, one can use the argument in \cite[Theorem 6.2]{KW} using the spectral sequence.
On the complex $\widetilde{C}^k(\gg,f)\otimes M_0$, the action of the differential is
\begin{equation*}
\begin{aligned}
    d^M_{(0)}(a\otimes m)=&(d_{(0)}a)\otimes m +(-1)^{p(a)} \Big(\sum_{\substack{\alpha\in S_+\\ n\in \ZZ_{\geq 0}}}(-1)^{p(\alpha)}a_{(-1)} \varphi^{\alpha}_{(-n-1)}\vac \otimes {u_{\alpha}}_{(n)} m\Big)\\
    =&(d_{(0)}a)\otimes m +\sum_{\alpha\in S_+} (-1)^{p(a)+p(\alpha)}:\!a\varphi^{\alpha}\!:\otimes (u_{\alpha}\cdot m)
\end{aligned}
\end{equation*}
for $a\in \widetilde{C}^k(\gg,f)$ and $m\in M_0$. For the differentials $\mathbf{d}_0$ and $\mathbf{d}_2$ in \eqref{eq: differentials for spectral}, let
\begin{equation*}
    \mathbf{d}^M_0=\mathbf{d}_0\otimes 1, \quad \mathbf{d}^M_2=d^M_{(0)}-\mathbf{d}^M_0.
\end{equation*}
Then, the bidegree of the differentials are the same as \eqref{eq: degrees of differentials}, so that one can apply Lemma \ref{lem: tictactoe} to obtain the statement. The conformal weight of the element $H_f(w)$ is derived from the explicit formula of a conformal vector of $\cW^{\psi}(\gg,f;\Gamma)$ \cite{KRW04}.
\end{proof}

For a $V^k(\gg)$-module $M$ as in this section, we call $M_0$ its top space and denote it by $(M)^{\textup{top}}=M_0$. In this paper, we focus on the case where $M_0=L_{\mu}$ is the simple $\gg$-module and $M=V^k_{\mu}$ is the Weyl module for $\hat{\gg}$ of level $k$, when $\mu\in P_+$. As for $\cW$-algebras, we omit the good grading and denote by $H_f(M)=H_f(M;\Gamma)$ when $\Gamma$ is a Dynkin grading on $\gg$.

We are thankful to Thibault Juillard for explaining to us that the proof of \cite[Theorem 4.4.6]{GJ2} continues to hold when $V^k(\gg)$ is replaced by an arbitrary Weyl module $M$.
\begin{theorem}[{\cite[Theorem 4.4.6]{GJ2}}] \label{thm: grading invariance}
Let $\gg$ be a finite dimensional simple Lie algebra, and $M$ a Weyl module for $V^k(\gg)$. 
Then reduction functor is independent of the choice of $\Gamma$, and we have an isomorphism of $\cW^{\psi}(\gg,f)$-modules,
\[H_{f}(M;\Gamma)\cong H_{f}(M;\Gamma').\]
Consequently, for generic level $k$, the equivalence continues to hold for any $M\in KL_k(\gg)$.
\end{theorem}

\subsection{{$\cW$-algebras via convolution with kernel VAs}}
Assume that $\gg$ has an even grading, and consider the complex \eqref{eq: complex} $C^k(\gg,0)\cong V^k(\gg) \otimes\mathcal{F}(\gg\oplus \gg^*)$. In this case, the differential \eqref{eq: d} is given by $Q_{(0)}$ where
\begin{equation} \label{eq: semi-inf diff}
Q(z)=\sum_{\alpha\in S} (-1)^{p(\alpha)}:u_{\alpha}(z)\varphi^{\alpha}(z):-\frac{1}{2}\sum_{\alpha,\beta,\gamma\in S} (-1)^{p(\alpha)p(\gamma)}(u^{\gamma}|[u_{\alpha},u_\beta]):\varphi_{\gamma}(z)\varphi^{\alpha}(z)\varphi^\beta(z):.
\end{equation}
We have a homomorphism of VsAs
\[X_{\alpha}(z)\in V^{2h^{\vee}}(\gg)\mapsto \sum_{\beta,\gamma\in S}(-1)^{p(\beta)}(u^{\gamma}|[u_{\alpha},u_{\beta}]):\!\varphi_{\gamma}\varphi^{\beta}\!: \in \mathcal{F}(\fr{g}\oplus \fr{g}^*)\]
so that $\mathcal{F}(\gg\oplus \gg^*)$ is an object in $KL_{2h^{\vee}}(\gg)$. For any $M\in KL_{-2h^{\vee}}(\gg)$, consider
\[C^{\frac{\infty}{2}+\bullet}(\gg,M):=M\otimes \mathcal{F}(\fr{g}\oplus \fr{g}^*),\]
on which $V^0(\gg)$ acts via diagonal action. Via the odd field $Q$ in \eqref{eq: semi-inf diff}, one can define the cohomology $H^{\frac{\infty}{2}+\bullet}(\gg,M)=H(C^{\frac{\infty}{2}+\bullet}(\gg,M),Q_{(0)})$ called the semi-infinite cohomology of $\hat{\gg}$ with coefficients in $M$.

We also consider the relative cohomology of $\gg$ with coefficients in $M$, denoted $H_{\T{rel}}^{\frac{\infty}{2}+\bullet}(\gg,M)$, the cohomology of the $\gg$-invariant subcomplex
\[C_{\T{rel}}^{\frac{\infty}{2}+\bullet}(\gg,M)=\left(M\otimes \bigwedge \! {}^{\frac{\infty}{2}+\bullet}_{\T{rel}} (\gg)\right)^{\gg},\]
where $\bigwedge \! {}^{\frac{\infty}{2}+\bullet}_{\T{rel}} (\gg)$ is the subalgebra generated by $\{\partial \varphi^\alpha(z),\varphi_\alpha(z)\}_{\alpha\in S}$.

\begin{definition}\label{def:rel semi inf coho}

Let $\cA^k$ and $\cB^{\ell}$ be two one-parameter VsAs admitting embeddings of universal affine VsAs $V^{k}(\gg)$ and $V^{\ell}(\gg)$, respectively. Assume that $\cA^k\in KL_{k}(\gg)$ and $\cB^{\ell}\in KL_{l}(\gg)$ with respect to the adjoint action, and $k + \ell = -2 h^\vee$.
Then the convolution product of $\cA^k$ and $\cB^{\ell}$ is defined as a relative semi-infinite cohomology
\begin{equation}
    \cA^{k}\circ \cB^{\ell}:=H_{\textup{rel}}^{\frac{\infty}{2}+0}(\gg,\cA^k \otimes \cB^{\ell}).
\end{equation}
\end{definition}
In our paper, we only consider the case where the relative semi-infinite cohomology is concentrated on degree $0$ so that the convolution product coincides with the relative cohomology itself.

\begin{theorem}[{\cite{CFL}},\cite{FGZ},\cite{CLNS}]\label{def:rel semi inf coho}
Let $\gg$ be a finite-dimensional simple Lie algebras or $\gg = \go\gs\gp_{1|2n}$ and $\mu,\nu \in P_+$.
Then the following convolution identity holds for $k \notin \mathbb Q$
\begin{equation}\label{eq:convolution affine}
    V^k_{\mu}\circ V^{\ell}_{\nu} = \delta_{\mu,\nu'} \mathbb{C}.\textup{sTr}|_{\mu},\quad k+\ell = -2h^{\vee},
\end{equation}
where $\textup{Tr}|_{\lambda}$ is the trace form restricted to the top spaces.
\end{theorem}
We note that the Theorem still holds when replacing $\gg$ by a direct sum of reductive Lie algebras and copies of $\go\gs\gp_{1|2n}$.

Next, we recall the VA of chiral differential operators \cite{AG02,GMS00,GMS01}.
This is an algebra defined as the induced module
\begin{equation}\label{def:CDO}
    \cD^k(\gg)= \T{Ind}_{\gg[[t]]\oplus \mathbb{C}K}^{\hat\gg} \mathbb{C}[\cJ_{\infty}G]
\end{equation}
for the infinite jet scheme $\cJ_{\infty}G$ of the Lie group $G$ corresponding to $\gg$. As a VA, $\cD^k(\gg)$ is generated by fields $X(z)$ for $X\in \gg$, and $f(w)$ for $f\in \mathbb{C}[G]$ with OPE relations
\[X(z)f(w) \sim (Xf)(w)(z-w)^{-1}.\]
Clearly, $\cD^k(\gg)$ contains a subVA $V^k(\gg)$.
In addition, there is a second commuting copy of $V^{\ell}(\gg)$ chiralizing the action of right-invariant vector fields on $G$,
where levels are related by 
\[k+\ell = -2h^{\vee}.\]
As a $V^k(\gg)\otimes V^{\ell}(\gg)$-module, the chiral differential operators on $G$ admit the decomposition
\begin{equation}\label{eq:PeterWeyl}
\cD^k(\gg) \cong \bigoplus_{\mu \in P_+} V^k_{\mu}\otimes V^{\ell}_{\mu'},
\end{equation}
where $\mu'$ is the dual weight of $\mu$ defined in Section \ref{sec: VA module}.
For a nilpotent element $f\in\gg_{\bar 0}$, consider the quantum Hamiltonian reduction
\begin{equation}
    \cD^{k}(\gg,f) := H_f(\cD^{k}(\gg)),
\end{equation}
where we chose to reduce along the first tensor factor $V^k(\gg)$.
This reduction respects the decomposition \eqref{eq:PeterWeyl}, and we have an isomorphism of $\cW^\psi(\gg,{f})\otimes V^{\ell}(\gg)$-modules
\begin{equation}\label{eq:PeterWeylreduced}
     \cD^{k}(\gg,f) \cong \bigoplus_{\mu \in P_+} H_f(V^k_\mu)\otimes V^{\ell}_{\mu'}
\end{equation}
and $\cD^k(\gg,f)\in KL_{\ell}(\gg)$.

\begin{theorem}[{\cite[Theorem 6.8]{ArMT}}] \label{thm: hamiltonian via convolution}
    Let $\gg$ be a finite-dimensional simple Lie algebra and let $M\in \textup{KL}_{k}(\gg)$. Let $(x,f)$ be a good pair in $\gg$ such that the associated good grading $\Gamma$ is even. Then, we have the isomorphism of $\cW^{\psi}(\gg,f;\Gamma)$-modules
        \begin{equation*}
            H^{\bullet}_{f}(M;\Gamma)\cong H^{\frac{\infty}{2}+\bullet}_{\textup{rel}}(\gg,\mathcal{D}^{k}(\gg,f)\otimes M).
        \end{equation*}
          If $M$ is a VA object in $\textup{KL}_{k}(\gg)$, then this is an isomorphism of VAs. 
         In particular, we have the following isomorphism of VAs,
            \begin{equation}
            \cW^{\psi}(\gg,{f};\Gamma) \cong \cD^{k}(\gg,f)\circ V^k(\gg).
        \end{equation}
\end{theorem}

\section{Elementary properties of the iterated reduction}\label{sec: elentary properties of reduction}
 We consider the case where a basic classical Lie superalgebra $\gg$ has a nilpotent element $f\in\gg_{\bar 0}$, where $f=f_1+\dotsb+f_r$ so that the completed $\fr{sl}_2$ triples $\fr{sl}^{(i)}_2=\textup{Span}_{\mathbb{C}}\{e^i,h^i,f^i\}$ pairwise commute. Then, we observe the properties of iterated reduction $H_{f_r} \dotsb H_{f_1}V^k(\gg)$.
 
 Note that we only apply the iterated reduction when it makes sense, i.e., we assume that the $(j-1)$-step reduction has the properties in Section \ref{sec: reduction of modules} with respect to $\textup{ker}(\gs\gl_2^{(j-1)})$, when we apply the $j$-step iterated reduction. For example, the $2$-step iterated reduction can be applied when the hypothesis of \cite[Lemma 3.1]{CL2} is satisfied, as is the case for the object of interest in our paper.
 
\subsection{Strong generation at generic levels}
Let $\cA^k$ be a one-parameter VsA containing universal affine subVsA $V^k(\gg)$, so we have a decomposition of $\cA$ as $V^k(\gg)\otimes \T{Com}(V^k(\gg),\cA^k)$-module
\begin{equation}\label{eq:g decomposition}
    \cA^k \cong \bigoplus_{\mu \in P_+}V^k_{\mu}\otimes C^k_{\mu}.
\end{equation}

Let $S$ denote a strong generating set for $\cA^k$. Assume that we can decompose $S=S_{\gg}\cup S_M$ where elements in $S_{\gg}$ represent strong generators of $V^k(\gg)$, and elements in $S_M$ transforms as projective modules for $V^k(\gg)$ action.
By assumption of strong generation, $\cA^k$ is spanned by PBW words arising from the elements in $S$. Every word $W(S)=W(S_{\gg}\cup S_M)$ has a form
\begin{equation}
    W(S)=\,:\!\partial^{\mu(a_1)} J^{a_1}\dotsb \partial^{\mu(a_d)} J^{a_d} \partial^{\pi(m_1)}P^{m_1} \dotsb \partial^{\pi(m_n)}P^{m_n} \!:, \quad \mu(a_i),\pi(m_i)\in \mathbb{Y},
\end{equation}
where $\mathbb{Y}$ denotes the set of partitions, and
\[\partial ^{\mu} X =:\!\partial^{\mu_1}X\partial^{\mu_2}X\dotsb\partial^{\mu_n}X\!:,\quad \mu = \mu_1\geq \mu_2\geq\dotsb \geq\mu_n\geq 0.\]
Fix a nilpotent element $f\in\gg_{\bar 0}$ and consider the quantum Hamiltonian reduction functor $H_{f}$.

\begin{lemma}\label{lem:iterate strong generation}
Let $\cA^k$ be a one-parameter VsA strongly generated by $S=S_{\gg}\cup S_M$, where $S_{\gg}$ strongly generates $V^k(\gg)$. 
Then $H_f(\cA^k)$ is strongly generated by $\cW^{\psi}(\gg,f)$ together with $H_f(S_M)$.
Moreover, if $\cA^k$ is freely generated, then so is $H_f(\cA^k)$.
\end{lemma}

\begin{proof}
We consider the action of the reduction functor to each summand $V^k_{\mu} \otimes C_{\mu}^k$
appearing in the decomposition \eqref{eq:g decomposition}.
Note that $C^k_{\mu}$ are unaffected by reduction.
Firstly, the reduction of $V^k_0=V^k(\gg)$
clearly corresponds to $\cW^{\psi}(\gg,f)$, while $C^k_0$ simply records the multiplicity of $\cW^{\psi}(\gg,f)$.

Next, we analyze the remaining modules. 
Thanks to Theorem \ref{thm: KW}, it is enough to show that top spaces
$\bigoplus_{\mu \in P_+\setminus\{0\}} \left(H_f(V^k_{\mu})\otimes C_{\mu}^k\right)^{\T{top}}$ are strongly generated by $H_f(S_M)$.
Note that for $\mu\neq 0$, the top spaces in $\cA^k$ are spanned by PBW monomials involving the generators only in $S_M$, otherwise it contradicts the simplicity of $V^k_{\mu}$ at generic level $k$.
Now, by applying Theorem \ref{thm: KW} (1), one can say that the PBW words in $\cW^{\psi}(\gg,f)$ and $H_f(S_M)$ generate the reduced space $H_f(\cA^k)$.
Moreover, we have the following trivial relation in the complex
\begin{equation}\label{eq:formula trivial w}
    H_f(W(S))= W(H_f(S)) +O, \quad O < W(S)
\end{equation}
by applying Theorem \ref{thm: KW} (2), where $<$ respects $p$ for the bidegree $(-p,-q)$ in \eqref{eq: bigrading top space}. Note that in \eqref{eq:formula trivial w}, the leading term is expressed as the same form of words $W(H_f(S))$.
Therefore, the reduced set $H_f(S_M)$ strongly generates the reduced top spaces $\bigoplus_{\mu \in P_+\setminus\{0\}}\left(H_f(V_{\mu}^{k})\otimes C_{\mu}^k\right)^\T{top}$.

Lastly, we argue free generation.
Note that $\cW^\psi(\gg,f)$ is freely generated by Proposition \ref{prop:corrections}, so it remains to see that no nontrivial relations arise from $H_f(S_M)$.
This follows also from formula \eqref{eq:formula trivial w}, since any nontrivial linear combination of PBW words in $H_f(S_M)$ gives rise to the same linear combination of the associated leading terms, which contradicts free generation of $\cA^k$.
\end{proof}

\subsection{Automorphisms}
We inherit assumptions and notations from Section \ref{sec: Ws}. Additionally, assume that $f\in \gg$ is completed to an $\fr{sl}_2$ triple $\{e,h,f\}$, and the decomposition $\Gamma$ is given by the $\textup{ad}\frac{h}{2}$-action. 
Recall that every automorphism of $\fr{sl}_2$ is inner. 
This means that if we have an automorphism that preserves the $\fr{sl}_2$ as a subspace, then we can compose it with an inner automorphism of $\fr{sl}_2$, so that the resulting automorphism fixes the $\fr{sl}_2$ identically.
For later use, we introduce $\tau$, the inner automorphism of $\fr{sl}_2$ given by
\begin{equation}\label{eq:innersl2}
    \tau(A) = \begin{pmatrix}
        0&1\\
        -1&0\\
    \end{pmatrix}A\begin{pmatrix}
        0&-1\\
        1&0\\
    \end{pmatrix}, \quad \tau:e\mapsto f, \quad h\mapsto -h,\quad f\mapsto e.
\end{equation}

Let $\sigma$ be an automorphism on $\gg$, which fixes the $\fr{sl}_2$ subalgebra identically. 
Clearly, $\sigma$ preserves the weight space decomposition $\Gamma:\bigoplus_{j \in\frac{1}{2}\mathbb{Z}}\gg_{j}$ and the subspaces $\gg^f$, and $\gg^f_{0}:=\gg^f\cap \gg_0$. 
The map $\sigma$ lifts to an automorphism of complex \eqref{eq: complex} via
\begin{equation}\label{eq:sigmaComplex}
\varphi^{\alpha}\mapsto \varphi^{\sigma(\alpha)}, \quad \varphi_{\alpha}\mapsto \varphi_{\sigma(\alpha)},\quad \Phi_{\alpha}\mapsto \Phi_{\sigma(\alpha)},
\end{equation}
and fixes the differential \eqref{eq: d}. 
In particular, $\sigma$ descends to the cohomology $\cW^{\psi}(\gg,f)$.

Since the strong generators of $\cW^{\psi}(\gg,f)$ admit the form
$X_{\alpha} = J_{\alpha} + \dotsb$,
the action of $\sigma$ has a form 
\begin{equation}\label{eq: W auto}
    \sigma(X_{\alpha})= J_{\sigma(\alpha)}+\dotsb,
\end{equation}
where the omitted terms indicate normally ordered polynomials in derivatives of $\{J_\beta, \Phi_\gamma|\Delta(\beta) < \Delta(\alpha)\}$.
In particular, if $\sigma$ is nontrivial on $\gg^f$, then it descends to a nontrivial automorphism on the $\cW$-algebra.

This discussion extends to the setting of $r$-step iterated reductions. 
\begin{lemma}\label{lem: auto}
Let $f$ be a nilpotent element in $\fr{g}_{\bar 0}$, which is completed to an $\fr{sl}_2$ triple $\{e,h,f\}$.
Assume $f=f_1+\dotsb+f_r$, so that the completed triples $\fr{sl}^{(i)}_2=\textup{Span}_{\mathbb{C}}\{e^i,h^i,f^i\}$ pairwise commute. 
Let $\sigma$ be an automorphism of $\gg$, such that $\sigma$ fixes each $\fr{sl}_2$-triple pointwise. 
Then $\sigma$ extends to an automorphism of the iterated reduction
$H_{f_r}\dotsb H_{f_1} V^k(\gg)$.
\end{lemma}

\begin{proof}
    The case of first reduction follows from prior discussion in this section. Consider the case $H_{f_2}H_{f_1}(V^k(\gg))$.
    Let $\sigma$ be the induced automorphism on $\cW^{\psi}(\gg,f_1)$, and consider the second reduction at $f_2\in \gg^{(2)}$. Recall the complex of the iterate has the form 
    \[{\cW^{\psi}(\gg,f_1)\otimes \cF(\gn^{(2)}\oplus (\gn^{(2)})^*) \otimes \Phi(\gg_{1/2}^{(2)})},\]
    and $\sigma$ can be lifted to the complex again using \eqref{eq:sigmaComplex}. As before, $\sigma$ preserves the differential associated with the nilpotent $f_2$. Thus, $\sigma$ extends to an automorphism on $H_{f_2}H_{f_1}(V^k(\gg))$. The statement for general $r>2$ follows inductively.
\end{proof}

Note that the $\sigma$-action on the generators of the iterated reduction $H_{f_r}\dotsb H_{f_1}(V^k(\gg))$ can be described similarly to \eqref{eq: W auto}.

\subsection{Simplicity}
Let $\mathcal{A}^k$ be a one-parameter VsA containing  $V^k(\gg)$ as subVsA. Recall the decomposition of $\mathcal{A}^k$ as $V^k(\gg)\otimes \textup{Com}(V^k(\gg),\mathcal{A}^k)$-module
\begin{equation}
    \mathcal{A}^k\simeq \bigoplus_{\mu\in I}V^k_{\mu}\otimes C^k_{\mu},
\end{equation}
where $I \subset P_+$. Assume that the algebra $\cA^k$ satisfies the following:
\begin{enumerate}
    \item[(A1)] the affine coset $C^k_0$ is a $\frac{1}{2}\mathbb{Z}_{\geq 0}$-graded VA of CFT type,
    \item[(A2)] $C^k_{\mu}$ are all positive energy representations of $C^k_0$,
    \item[(A3)] $(\mathcal{A}^k)'\cong \mathcal{A}^k$, where we recall that $(\mathcal{A}^k)'$ is the contragredient dual of $\mathcal{A}^k$.
\end{enumerate}
Note that for each $\mu\in P_+$, we have $(V^k_{\mu})'\simeq V^k_{\lambda^{\textup{t}}}$ for some $\mu'\in P_+$. 
Therefore, the condition implies that $\lambda^{\textup{t}}\in I$ and $(C^k_{\mu})'\simeq C^k_{\mu'}$ for each $\mu\in I$. 
Now, consider the lowest conformal weight subspace $(C^k_{\mu})^{\textup{top}}\subset C^k_{\mu}$ via (A2). 
Define a bilinear form $\langle \cdot |\cdot \rangle_{\lambda}$ on $\mathcal{A}^k$
\begin{equation} \label{eq: bilinear form}
\langle \cdot |\cdot \rangle_{\lambda}:\big((V^k_{\mu})^{\textup{top}}\otimes (C^k_{\mu})^{\textup{top}}\big) \otimes \big((V^k_{\mu'})^{\textup{top}}\otimes (C^k_{\mu'})^{\textup{top}}\big) \rightarrow \mathbb{C}|0\rangle, \quad \langle u |v  \rangle_{\mu}=\textup{pr}_0(u_{(N)}v)
\end{equation}
for appropriately chosen $N$ depending on the conformal weights of $u$ and $v$, where $\textup{pr}_{0}: \mathcal{A}^k \rightarrow \mathcal{A}^k_{0}:=V^k_{0}\otimes C^k_{0}$ is the projection map. 

\begin{lemma} \label{lem: simplicity implies nondeg}
Let $\mathcal{A}^k$ be a $1$-parameter VsA satisfying (A1)--(A3). If $\mathcal{A}^k$ is simple, then the bilinear forms $\langle \cdot |\cdot\rangle_{\mu}$ in \eqref{eq: bilinear form} are nondegenerate for all $\mu\in I$.
\end{lemma}
\begin{proof}
    Following the proof in \cite{L94}, one can show that the simplicity of $\mathcal{A}^k$ implies the nondegeneracy of the bilinear form $(\cdot |\cdot)$ on $\mathcal{A}^k$ given by
    \begin{equation} \label{eq: Li bilinear}
        (u|v)=\textup{Res}_{z}z^{-1} \textup{pr}_0\big(Y(e^{z{L_{(2)}}}(-z^{-2})^{{L_{(1)}}}u,z^{-1})v\big)
    \end{equation}
    for any $u,v\in \mathcal{A}^k$.\footnote{The definition (3.1) of the bilinear form in \cite{L94} is dependent on the linear functional $f$ on the subspace of $\mathcal{A}^k$ of conformal weight $0$. In our definition \eqref{eq: Li bilinear}, we let $f$ to be the dual of the vacuum vector. Under this choice of $f$, one can still show the equivalence between nondegeneracy of the bilinear form and the simplicity.} In \eqref{eq: W-algebra defined by building blocks}, $L$ is the Virasoro field given by the summation of the conformal vectors of $V^k_0$ and $C^k_0$. Note that \eqref{eq: Li bilinear} vanishes unless the conformal weights of $u$ and $v$ coincide. We claim that the bilinear form \eqref{eq: bilinear form} is the restriction of \eqref{eq: Li bilinear} up to sign. Consider $u\in (V^k_{\mu})^{\textup{top}}\otimes(C^k_{\mu})^{\textup{top}}$ and $v\in (V^k_{\mu'})^{\textup{top}}\otimes(C^k_{\mu'})^{\textup{top}}$ with the same conformal weight $m\geq 0$. By definition, we have
    \begin{equation*}
        (u|v)=(-1)^m\sum_{j=0}^m \frac{1}{j!}\textup{pr}_0\big(({L_{(2)}}^j u)_{(2m-j-1)}v\big).
    \end{equation*}
    Since the top space has the lowest conformal weight, ${L_{(2)}}^j u=0$ for any positive $j$. Hence, we have $(u|v)=(-1)^m u_{(2m-1)}v$, whose projection is equal to \eqref{eq: bilinear form} up to sign.
    Finally, we get nondegeneracy of the bilinear forms \eqref{eq: bilinear form}, since one can get the vacuum vector contribution only by pairing with the contragredient dual.
\end{proof}

Let $\mathcal{B}^{\ell}$ also be a $1$-parameter VsA containing a subVsA $V^{\ell}(\gg)$. We further assume that as $V^{\ell}(\gg)\otimes \textup{Com}(V^{\ell}(\gg),\mathcal{B}^{\ell})$-module, $\mathcal{B}^{\ell}$ decomposes as
\[\mathcal{B}^{\ell}\simeq \bigoplus_{\mu\in I}V^{\ell}_{\mu}\otimes D^{\ell}_{\mu}\]
and satisfies the properties (A1)--(A3). Now, let $\gg$ be a simple Lie algebra or $\gg = \go\gs\gp_{1|2n}$.
By Theorem \ref{def:rel semi inf coho}, one obtains the decomposition of the convolution product
\begin{equation} \label{eq: ABconvolution}
    \mathcal{A}^k \circ \mathcal{B}^{\ell} \simeq \bigoplus_{\mu\in I} C^k_{\mu}\otimes D^{\ell}_{\mu'}, \quad k+{\ell}=-2h^{\vee},
\end{equation}
and get a bilinear form
\begin{equation} \label{eq: induced bilinear on convolution}
    \langle \cdot|\cdot \rangle_{\mu}:\big((C^k_{\mu})^{\textup{top}}\otimes (D^{\ell}_{\mu'})^{\textup{top}}\big)\otimes \big((C^k_{\mu})^{\textup{top}}\otimes (D^{\ell}_{\mu'})^{\textup{top}}\big) \rightarrow \mathbb{C}.
\end{equation}

\begin{proposition}\label{prop:simple}
Let $\gg$ be a finite-dimensional simple Lie algebras or $\gg = \go\gs\gp_{1|2n}$.
    Let $\mathcal{A}^k$ and $\mathcal{B}^{\ell}$ be simple $1$-parameter VsAs satisfying (A1)--(A3). We further assume that $C^k_{\mu}$ is simple as $C^k_0$-module, and $D^{\ell}_{\mu}$ is simple as $D^{\ell}_0$-module. Let $k+{\ell}=-2h^{\vee}$. 
    Then, the bilinear form \eqref{eq: induced bilinear on convolution} is non-degenerate, and it implies that $\mathcal{A}^k \circ \mathcal{B}^{\ell}$ is simple.
\end{proposition}
\begin{proof}
    By Lemma \ref{lem: simplicity implies nondeg}, one has nondegenerate bilinear forms $\langle \cdot |\cdot\rangle_{\mu}^{\mathcal{A}}$ and $\langle\cdot |\cdot \rangle_{\mu}^{\mathcal{B}}$ for $\mathcal{A}^k$ and $\mathcal{B}^{\ell}$, respectively. Following the proof of \cite[Corollary 3.6]{CLNS}, we get a non-degeneracy of the bilinear form \eqref{eq: induced bilinear on convolution}.

    To prove the simplicity, one only need to show that there is no singular vector in the top spaces $(C^k_{\mu})^{\textup{top}}\otimes (D^{\ell}_{\mu'})^{\textup{top}}$ inside \eqref{eq: ABconvolution}. Assume that there is a singular vector $v\in (C^k_{\mu})^{\textup{top}}\otimes (D^{\ell}_{\mu'})^{\textup{top}}$ for some $\mu\in I$. 
    Then, $v$ generates a proper VA ideal
    \begin{equation*}
        \cJ=\bigoplus_{\mu\in J}C^k_{\mu}\otimes D^{\ell}_{\mu'}, \quad \mu\in J\subsetneq I.
    \end{equation*}
    By the non-degeneracy of the bilinear form \eqref{eq: induced bilinear on convolution}, one can claim that $0\in J$, in other words, $\vac\in \cJ$. It contradicts to that $\cJ$ is proper.
\end{proof}

We remark that the Proposition \ref{prop:simple} still holds when replacing $\gg$ by a direct sum of reductive Lie algebras and copies of $\go\gs\gp_{1|2n}$. Recall the $X$-algebras in Definition \ref{def:X}, which are defined as iterated reductions for $\rho<0$. As a corollary, we obtain the simplicity of $X$-algebras.

\begin{corollary} \label{cor: simplicity X}
    For $\rho<0$, the $X$-algebra $X^{\psi}_{K,L,M,N}$ is simple if $L$ or $M$ is zero.
\end{corollary}
\begin{proof}
    Assume that $M$ is zero, since $L=0$ case can be treated in the same way. Under the condition, the second Hamiltonian reduction in $X^\psi_{K,L,0,N}$ is given by the hook type nilpotent $f=f_{L-N,1^N}$ inside $\gg\gl_L$. Take an even grading $\Gamma$ on $\gg\gl_L$ and consider the reduction $H_f(H_{K|1^L}\cV^{\psi}(\gg\gl_{K|L});\Gamma)$, which can be proved to be simple using Theorem \ref{thm: hamiltonian via convolution} and Proposition \ref{prop:simple}. Finally, we obtain the simplicity of the iterate $H_{L-N,1^N}H_{K|1^L}\cV^{\psi}(\gg\gl_{K|L})$ via Theorem \ref{thm: grading invariance}. The simplicity of the affine coset follows from \cite[Theorem 8.1]{CL1}.
\end{proof}

\section{$Y$-algebras and $\cW_{\infty}$}
Let $\T{Vir}^c$ denote the Virasoro VA of central charge $c$, which is well-known to be realized as the $\cW$-algebra $\cW^\psi(\fr{sl}_{2},f_{2})$.
A great generalization thereof is formed by $\cW$-algebras of \textit{hook-type}
\begin{equation}\label{eq: def W hook}
    \cW^{\psi}(n,r|s):=\begin{cases}
    \cW^{\psi}(\fr{gl}_{n+r|s},f_{n,1^r|1^s}),& n+r\neq s,\\
        \cW^{\psi}(\fr{psl}_{n+r|n+r},f_{n,1^r|1^{n+r}})^{U(1)},& n+r=s
    \end{cases}
\end{equation}
for $n>0$, and
\begin{equation}\label{eq: def W hook2}
    \cW^{\psi}(0,r|s):=\begin{cases}
    \cV^{\psi}(\fr{sl}_{r|s})\otimes \cF(2r)\otimes \cS(s),& n+r\neq s,\\
        \cV^{\psi}(\fr{psl}_{r|r})\otimes \cF(2r)\otimes \cS(r),& n+r=s.
    \end{cases}
\end{equation}
A central role is played by the affine cosets
\begin{equation}\label{eq: def C}
    \cC^{\psi}(n,r|s):=\T{Com}\left(\cV^{\psi-1}(\fr{gl}_{r|s}),\cW^{\psi}(n,r|s)\right),
\end{equation}
which coincide with the $Y$-algebras in \eqref{eq: def Y-alg} after tensoring with one free boson.

\subsection{$\cW_{\infty}$}
VAs $\cC^{\psi}(n,r|s)$ have a common generating type, suggesting that these arise as quotients of a VA of strong generating type  
\begin{equation}\label{eq: sgt Winf}
    \cW\left(2, 3, 4, \dots\right).
\end{equation}
The following establishes existence of such a VA.
\begin{theorem}[{\cite[Thm. 5.1 and Cor. 5.1]{Lin21}}]\label{thm: W inf}
 $\cW_{\infty}$ is the unique freely generated VA defined over polynomial ring $\mathbb{C}[c,\lambda]$ of strong generating type \eqref{eq: sgt Winf}
 with respect to the following properties:
 	\begin{enumerate}[$(\B{\textup{Y}}1)$]\label{list:features of WN2}
	\item $\Winf$ has a subVA isomorphic to $\textup{Vir}^c$ generated by weight two strong generator $L$.
         \item There exists an automorphism of order two
        \begin{equation}\label{eq:aut W inf}
            \sigma:  L\mapsto L,\quad W^{N}\mapsto (-1)^N W^{N},\quad N\geq3.
        \end{equation}
         \item $\Winf$ is weakly generated by the first two fields $L$ and $W^3$. 
         Specifically,
        \begin{equation}\label{eq:raise}
            W^{3}_{(1)}W^{N}=W^{N+1}, \quad N\geq 3.
        \end{equation}
        \end{enumerate}
\end{theorem}
The parameter $c$ arises from the Virasoro subVA, while the parameter $\lambda$ arises in the OPEs, e.g.,
  \begin{equation}\label{def:lambda}
        \begin{split}
        L_{}(z)W^5_{}(w)\sim& (185-80\lambda_{}(c_{}+2))W^3_{}(w)(z-w)^{-4}+(55-16\lambda_{}(c_{}+2))\partial W^3_{}(z-w)^{-3},\\
        &+5W^5_{}(w)(z-w)^{-2}+\partial W^5_{}(w)(z-w)^{-1}.
        \end{split}
    \end{equation}

The following shows that $\Winf$ has an $\mathbb{N}\times \mathbb{N}\times\mathbb{N}$ family of one-parameter quotients \eqref{eq: def C}.
\begin{theorem}[{\cite[Thm. 6.1 and Thm. 7.1]{CL2}}]\label{thm: Y}
The affine cosets $\cC^{\psi}(n,r|s)$ arise as one-parameter quotients of $\cW_{\infty}$ when parameters satisfy the truncation relation 
    \begin{equation}\label{eq: truncations}
    \begin{split}
        c=&-\frac{(\delta +n \psi -n-1) (\delta +n \psi -n-\psi +1) (\delta +n \psi -n+\psi )}{(\psi
   -1) \psi },\\
   \lambda=&-\frac{(\psi -1) \psi }{(\delta +n \psi -n-2 \psi +2) (\delta +n \psi -\psi -2) (\delta
   +n \psi -n+2 \psi )},
   \end{split}
    \end{equation}
    where $\delta=s-r$.
\end{theorem}

Finally, we have the \textit{Reconstruction Theorem} of hook-type $\cW$-superalgebras.
 \begin{theorem}[{\cite[Thm. 9.1 and Thm. 9.5]{CL2}}]\label{thm: reconstruction} 
 Let $n\geq 0$ and $r+s >0$, and let $\cA^{\psi}(n,r|s)$ be a simple one-parameter VsA with the following properties:
\begin{enumerate}
    \item 
    $\cA^{\psi}(n,r|s)$ is a conformal extension of $\cW\otimes \cV^{\psi-1}(\ga)$, where 
			$ \ga \cong 
 \begin{cases}
\gg\gl_{r|s}, & n+s \neq r,\\
\gs\gl_{r|s}, & n+s = r,
 \end{cases}$
and $\cW$ is some one-parameter quotient of $\cW_{\infty}$.
			\item The extension is generated by even fields $\{P^{i}|\ i = 1,\dots, r+s\}$ and $\{Q^{i,}|\ i = 1,\dots, r+s\}$ in weight $\frac{n+1}{2}$ which transform under $\ga$ as $\mathbb{C}^{r|s}$ and $(\mathbb{C}^{r|s})^*$.
			\item The extension fields are primary for the Virasoro subVA and primary for $\cV^{\psi-1}(\ga)$.
			\item $\cA^{\psi}(n,r|s)$ is strongly generated by these fields, together with the generators of  $\cW\otimes \cV^{\psi-1}(\ga)$.
			\item The restriction of the Shapovalov form to the extension fields is nondegenerate.
		\end{enumerate}
		Then we have isomorphisms of one-parameter VsAs 
		\begin{equation}\label{eq:reconsio} \cA^{\psi}(n,r|s) \cong 
 \begin{cases}
 \cW^{\psi}(\gs\gl_{n+r|s}, f_{n,1^r|1^s}), & n\geq 1,\  n+r \neq s,\\
 \cW^{\psi}(\gp\gs\gl_{n+r|r}, f_{n,1^r|1^r}), & n\geq 1,\  r\geq 1,\  n+r = s,\\
\cV^{\psi}(\gs\gl_{r|s}) \otimes \cF(2r) \otimes \cS(s), & n = 0,\  n+r \neq s,\\
 \cV^{\psi}(\gp\gs\gl_{r|r}) \otimes \cF(2r) \otimes \cS(r), & n = 0,\  n+r = s.
 \end{cases}
\end{equation}
\end{theorem}

\begin{remark}
In \cite{CL2} Theorems 6.1 and 9.1 (which correspond to the case $s=0$ where $\cC^{\psi}(n,r|0) = \cC^{\psi}(n,r)$ and $\cW^{\psi}(n,r|0) = \cW^{\psi}(n,s)$) and Theorem 7.1 and 9.5 (which correspond to the case $r=0$, where $\cC^{\psi}(n,0|s) = \cD^{\psi}(n,s)$ and $\cW^{\psi}(n,0|s) = \cV^{\psi}(n,s)$), hold more generally.
There, the authors were interested in the simple quotients of $\Winf$, however their proof works without adjustments to the unified family $\cC^{\psi}(n,r|s)$ and $\cW^{\psi}(n,r|s)$.
\end{remark}

\section{Algebras of $\cN=2$ hook type and $\WNtwo$}\label{sec:N=2}
The previous section admits an $\cN=2$ superconformal generalization, which we present below.

Let $\T{Vir}^c_{\mathcal{N}=2}$ denote the $\cN=2$ superconformal algebra of central charge $c$, which is isomorphic to $\cW^\psi(\fr{sl}_{2|1},f_{2|1})$ where $c=-3(2k+1)$.
Recall the OPEs of the universal $\cN=2$ superconformal algebra at central charge $c$; it is strongly generated by Virasoro field $L$ and a primary Heisenberg field $H$ of conformal weight one, and two odd fields of weights three-halves $G^{+}$ and $G^-$, satisfying OPE relations
\begin{equation}\label{eq:N=2 OPEs}
    \begin{gathered}
        H(z)H(w) \sim \frac{c}{3}(z-w)^{-2}, \quad L(z)L(w) \sim \frac{c}{2}(z-w)^{-4} + 2L(w)(z-w)^{-2} + \partial L(w)(z-w)^{-1}\\
L(z)H(w) \sim H(w)(z-w)^{-2} + \partial H(w)(z-w)^{-1}, \\
   H(z)G^{\pm}(w) \sim \pm G^{\pm}(w)(z-w)^{-1}, \ 
L(z)G^{\pm}(w) \sim \tfrac{3}{2} G^{\pm}(w)(z-w)^{-2} + \partial G^{\pm}(w)(z-w)^{-1}\\
G^+(z)G^-(w)\sim \frac{c}{3}(z-w)^{-3}+H(w)(z-w)^{-2}+\left(L+\frac{1}{2}\partial H\right)(w)(z-w)^{-1}
    \end{gathered}
\end{equation} 

The VsA $\T{Vir}^c_{\cN=2}$ has the automorphism group $\text{O}_2$.
The subgroup $\text{SO}_2\cong \mathbb{C}^\times$ acts by scaling
\begin{equation} \label{eq:N=2 automorphism constant}
G^{+}\mapsto \mu G^+,\quad G^{-}\mapsto \mu^{-1} G^-, \quad \mu\in\mathbb{C}\setminus\{0\},
\end{equation}
and the outer involution $\sigma\in \text{O}_2$ is given by
\begin{equation}\label{eq: N=2 automorphism}
    \sigma: H\mapsto -H,\quad G^{\mp}\mapsto G^{\pm}, \quad L\mapsto L.
\end{equation}

We call a conformal VsA $V$ to be $\cN=2$ \textit{superconformal} if it is a conformal extension of the $\cN=2$ superconformal algebra, i.e., we have a conformal embedding 
\[\T{Vir}^c_{\cN=2} \hookrightarrow V,\]
where the Virasoro field $L\in \T{Vir}^c_{\cN=2}$ makes $V$ conformal.
In this case, we call the field $H\in V$ the $\cN=2$ \textit{superconformal vector}.

\subsection{$\cN=2$ diamonds}

Let $M$ be a $\text{Vir}^c_{\mathcal{N}=2}$-module.
Let $v\in M$ be a homogeneous vector with conformal weight $\Delta(v)=\Delta$ and Heisenberg charge $h(v)=h$, i.e. we have relations
\begin{equation}\label{eq:N=2 label}
    L_{(1)} v= \Delta v,\quad  H_{(0)}v=h v.
\end{equation}
We define the $\cN=2$ \textit{diamond} of weight $(\Delta,h)$ generated by $v$ to be the vector space spanned by the elements 
\begin{equation}\label{eq:N=2 diamond}
v^{\bot}:=v,\quad v^\pm := \mp G^\pm_{(0)}v, \qquad v^{\top} := \pm G^{\pm}_{(0)}G^{\mp}_{(0)}v\mp \frac{1}{2}\partial v,
\end{equation}
and denote it by $v_{\cN=2}^{(\Delta,h)}$.

If $h\neq 0$, a degeneration can occur in \eqref{eq:N=2 diamond}, where we have an additional relation
\begin{equation}\label{eq:N=2 degenerate diamond}
    G^{+}_{(0)}v^{\bot}= 0.
\end{equation}
In this case, the $\cN=2$ diamond is spanned by two\footnote{In fact, $v^{\top}=\pm \partial v^{\bot}$ in this case, however since $\partial v^{\bot}$ is not a new strong generator, we do not consider it as an element of the degenerate diamond.} elements $v^{\bot},v^{-}$.
We call their span the $\cN=2$ \textit{degenerate diamond} generated by $v$, and continue to denote it by  $v^{(\Delta,h)}_{\cN=2}$.
The primary $\cN=2$ degenerate diamond is defined similarly. 
For explicit OPE relations see Section 4 of \cite{CKLSS26}.

Let $V$ be a VsA containing $\T{Vir}^{c}_{\cN=2}$ as a subVsA, and let $S$ be a strong generating set for $V$.
We say that $S$ has \textit{$\cN=2$ diamond structure} if there exists a subset of elements $S^{\bot} \subset S$, so that all the $\cN=2$ diamonds generated by elements $S^{\bot}$ are nondegenerate, and they span the same vector space as $S$.
We recall the following lemma for later use.
\begin{lemma}[\cite{CKLSS26}, Prop. A.4]\label{lem:diamonds}
Suppose that $\cA^c$ is $1$-parameter VsA with the following properties:
\begin{enumerate}
\item $\cA^c$ has a strong generating type \eqref{eq: n=2 inf}.
\item The strong generating fields $H, G^{\pm}, L$ of weights $1, \frac{3}{2}, 2$ generate $\textup{Vir}^c_{\mathcal{N}=2}$ as in \eqref{eq:N=2 OPEs}.
\item All even strong generators have Heisenberg weight zero.
\item For each half-integer conformal weight, the two odd generators have Heisenberg weights one and minus one.
\end{enumerate}
Then, $\cA^c$ has $\cN=2$ diamond structure.
\end{lemma}

\subsection{ $\WNtwo$ VsA and its one-parameter quotients}

A $\cW$-algebra of $\cN=2$ type is defined as
\begin{equation}\label{eq: def W n=2}
    \cW^{\cN=2,\psi}(n,r|s):=\begin{cases}
      \cW^{\psi}(\fr{sl}_{n+r+1|n+s},f_{n+1,1^r|n,1^s}),&s\neq r+1,\\
      \cW^{\psi}(\fr{psl}_{n+r+1|n+r+1},f_{n+1,1^{r}|n,1^{r+1}})^{U(1)}, &s=r+1,
    \end{cases}
\end{equation}
for $n>0$, and
\begin{equation}\label{eq: def W n=22}
    \cW^{\cN=2,\psi}(0,r|s):=\begin{cases}
      \cV^{\psi}(\fr{sl}_{r+1|s})\otimes \cF(2r)\otimes \cS(s),&s\neq r+1,\\
      \cV^{\psi}(\fr{psl}_{r+1|r+1})\otimes \cF(2r)\otimes \cS(r+1), &s=r+1,
    \end{cases}
\end{equation}
where $\psi=k+r-s+1$. We define the affine cosets
\begin{equation}\label{eq: def C n=2}
    \cC^{\cN=2,\psi}(n,r|s):=\T{Com}\left(\cV^{\psi}(\fr{gl}_{r|s}),\cW^{\cN=2,\psi}(n,r|s)\right).
\end{equation}

We recall some of the key theorems of \cite{CKLSS26}, which are the $\cN=2$ analogue of Theorems \ref{thm: Y}, \ref{thm: W inf}, and \ref{thm: reconstruction}.
\begin{theorem}\label{thm:N=2 W inf}
 $\WNtwo$ is the unique freely generated VsA defined over a localization of polynomial ring $\mathbb{C}[c,\lambda]$ along the set 
 $\{c,c-1,c-3\}$
 with respect to the following properties:
 	\begin{enumerate}[$(\B{\textup{U}}1)$]\label{list:features of WN2}
    \item  It is of strong generating type 
        \begin{equation} \label{eq: n=2 inf} \cW\bigg(1, 2^2, 3^2, 4^2, \dots;\Big(\frac{3}{2}\Big)^2,\Big(\frac{5}{2}\Big)^2,\Big(\frac{7}{2}\Big)^2,\dots\bigg). \end{equation}
	\item\label{list:U1} $\WNtwo$ is $\cN=2$ superconformal, that is, it has a subalgebra we denote by
        $W^1=\textup{Span}_{\mathbb{C}}\{H,G^{\pm},L\}$, so that the OPE \eqref{eq:N=2 OPEs} hold.
     \item There exists a strong generating set with $\cN=2$ diamond structure.
        We denote the diamonds by
      \begin{equation}\label{LCA:generators}
        W^N:=W_{\cN=2}^{(N,0)}=\textup{Span}_{\mathbb{C}}\{W^{N,\bot},W^{N,\pm},W^{N,\top}\},
    \end{equation}
    consistent with the notation \eqref{eq:N=2 diamond}.
         \item There exists an automorphism of order two
        \begin{equation}\label{eq:aut}
            \sigma: W^{N,\bot}\mapsto (-1)^N W^{N,\bot},\quad W^{N,\pm} \mapsto(-1)^{N+1} W^{N,\mp},\quad W^{N,\top}\mapsto (-1)^{N+1} W^{N,\top}.
        \end{equation}
         \item $\WNtwo$ is weakly generated by the first two diamonds $W^1$ and $W^2$. 
         Specifically, we make the following weak generation hypothesis
        \begin{equation}\label{eq:raise}
            W^{2,\top}_{(1)}W^{N,\bot}=W^{N+1,\bot}, \quad N\geq 2.
        \end{equation}
        \end{enumerate}
\end{theorem}
The parameter $c$ arises from the OPEs of the $\cN=2$ subVsA \eqref{eq:N=2 OPEs}, while the $\lambda$ parameter arises in the OPEs 
\begin{equation}\label{lambda}
    W^{2,\bot}(z)W^{2,\bot}(w)\sim \omega(z-w)^{-4}+\dotsb+(\lambda W^{2,\bot}+\dotsb)(z-w)^{-2}+\dotsb,
\end{equation}
where the undetermined structure constant $\omega$ corresponds to the freedom of rescaling the diamond $W^{2,\bot}$.\footnote{The reader may always set it to one if so pleases.} Note that the quantity $\frac{\lambda^2}{\omega}$ is invariant under the rescaling of the generator $W^{2,\bot}$, and hence of the whole $W^2$.
The next theorem shows that $\WNtwo$ has an $\mathbb{N}\times \mathbb{N}\times\mathbb{N}$ family of one-parameter quotients \eqref{eq: def C n=2}.
\begin{theorem}\label{thm: Y N=2} 
The affine cosets $\cC^{\cN=2,\psi}(n,r|s)$ arise as one-parameter quotients of $\cW^{\cN=2}_{\infty}$ when parameters satisfy the truncation relation 

    \begin{equation}\label{eq: N=2 truncations}
    \begin{split}
        c=&-\frac{3 (\delta -n \psi ) (\delta -(n+1) \psi +1)}{\psi },\\
   \frac{\lambda^2}{\omega}=& \frac{8 \psi  (\delta -n \psi +1)^2 (\delta -(n+1) \psi)^2 (2 \delta -(2 n+1)\psi -1)^2}{(\delta -n \psi -1) (\delta -n \psi ) (\delta -n \psi +\psi )
   (\delta -(n+1) \psi +1) (\delta -(n+1) \psi +2) (\delta -(n+2) \psi +1)Q(\psi)},\
    \end{split}
    \end{equation}
    where $ Q(\psi)=3 \delta  (\delta +1)+\psi  (1-3 \delta-3 n -6 \delta  n)+3 n (n+1) \psi ^2$ and $\delta=r-s$.
\end{theorem}

Finally, we have the following analogue of the Reconstruction Theorem.
 
 \begin{theorem}\label{thm:N=2 reconstruction} Let $n\geq 0$ and $r+s >0$, and let $\cA^{\psi}(n,r|s)$ be a simple one-parameter VsA with the following properties:
\begin{enumerate}
			\item 
			$\cA^{\psi}(n,r|s)$ is a conformal extension of $\cW\otimes \cV^{\psi}(\ga)$, where 
			$ \ga \cong 
 \begin{cases}
\gg\gl_{r|s}, & s \neq r+1,\\
\gs\gl_{r|s}, & s = r+1,
 \end{cases}$
and $\cW$ is some one-parameter quotient of $\cW^{\cN=2}_{\infty}$.
		
			\item The extension is generated by even fields $\{P^{i,\bot}|\ i = 1,\dots, r+s\}$ and $\{Q^{i,\bot}|\ i = 1,\dots, r+s\}$ in weight $\frac{n+1}{2}$ which transform under $\ga$ as $\mathbb{C}^{r|s}$ and $(\mathbb{C}^{r|s})^*$, and odd fields $\{P^{i,-}|\ i = i,\dots, r+s\}$ and $\{Q^{i,-}|\ i = 1,\dots, r+s\}$ in weight $\frac{n+2}{2}$ which transform under $\ga$ as $\mathbb{C}^{r|s}$ and $(\mathbb{C}^{r|s})^*$.
			
			\item The extension fields are primary for the $\mathcal{N}=2$ superconformal algebra and primary for $\cV^{\psi}(\ga)$.
						
			\item $\cA^{\psi}(n,r|s)$ is strongly generated by these fields, together with the generators of  $\cW\otimes \cV^{\psi}(\ga)$.
			\item The restriction of the Shapovalov form to the extension fields is nondegenerate.
		\end{enumerate}
		Then we have isomorphisms of one-parameter VsAs 
		\begin{equation}\label{eq:reconsio} \cA^{\psi}(n,r|s) \cong 
 \begin{cases}
 \cW^{\psi}(\gs\gl_{n+r+1|n+s}, f_{n+1,1^r|n,1^s}), & n\geq 1,\  s \neq r+1,\\
 \cW^{\psi}(\gp\gs\gl_{n+r+1|n+r+1}, f_{n+1,1^r|n,1^r}), & n\geq 1,\  r\geq 1,\  s = r+1,\\
\cV^{\psi}(\gs\gl_{r+1|s}) \otimes \cF(2r) \otimes \cS(s), & n = 0,\  s \neq r+1,\\
 \cV^{\psi}(\gp\gs\gl_{r+1|r+1}) \otimes \cF(2r) \otimes \cS(r+1), & n = 0,\  s = r+1.
 \end{cases}
\end{equation}
\end{theorem}

\section{Iterated reduction}\label{sec:iterated}

The main result of this section is Theorem \ref{thm: iterated}, stating that iterated reduction holds for $\cW$-superalgebras of $\cN=2$ type. 
Throughout this section, we let $\gg=\gg^{\cN=2}(n,r|s)$ and suppress $r|s$ indices, where
\begin{equation}
    \gg^{\cN=2}(n,r|s)=\left\{\begin{array}{ll}
        \fr{sl}_{n+r+1|n+s} & \textup{if }s\neq r+1,\\
        \fr{psl}_{n+r+1|n+r+1}  & \textup{if }s=r+1.
    \end{array}\right.
\end{equation}

First, consider the two commuting $\fr{sl}_2$-triples inside $\gg$,
\begin{equation}\label{eq: f1}
\begin{split}
   \fr{sl}_2^{(n+1)}: \quad  f_{n+1}&=\sum_{i=1}^{n}e_{i+1,i}, \quad h_{n+1}=\sum_{i=1}^{n+1}{\left(n+2-2i\right)}e_{i,i}, \quad e_{n+1}=\sum_{i=1}^{n}i(n+1-i)e_{i,i+1},\\
   \fr{sl}_2^{(n)}:\quad  f_{n}=&\sum_{i=1}^{n-1}e_{i+n+1,i+n}, \quad h_{n}=\sum_{i=1}^{n}{\left(n+1-2i\right)}e_{n+i,n+i}, \quad e_{n}=\sum_{i=1}^{n-1}i(n-i)e_{i+n,i+n+1}.\\
\end{split}
 \end{equation}
 The Cartan elements $h_{n+1}$ and $h_{n}$ give rise to two gradings of $\gg$, and we denote the weight of an homogeneous element $v$ to be $[h_{i},v]=\mu_{i}(v)v$ for $i\in \{n,n+1\}$. Also, we let $h^{\vee}_{\gg}=r-s+1$ and $\psi=k+r-s+1$.
 
For brevity we denote the universal $\cW$-superalgebras of hook-type at level $k$, reduced at $f_{n+1}$ and $f_n$ as
\begin{equation}
    \cW_{n+1}^\psi:=\cW^\psi(\gg,f_{n+1}), \quad \cW_{n}^\psi:=\cW^\psi(\gg,f_{n}),
\end{equation}
of respective generating types 
\begin{equation}\label{eq: types Wn}
\begin{split}
     \cW_{n+1}^\psi&:\cW\left(1^{n^2+r^2+s^2},2,\dotsb,n+1, \left(\frac{n}{2}+1\right)^{2r}\bigg{|}1^{2r(n+s)}, \left(\frac{n}{2}+1\right)^{2n+2s}\right),\\
    \cW_{n}^\psi&:\cW\left(1^{(n+1)^2+r^2+s^2},2,\dotsb,n, \left(\frac{n}{2}+\frac{1}{2}\right)^{2s}\bigg{|}1^{2s(n+r+1)}, \left(\frac{n}{2}+\frac{1}{2}\right)^{2n+2r+2}\right).\\
\end{split}
\end{equation}
These admit embeddings of affine subalgebras
\begin{equation}\label{eq:affines first}
    \cV^{\psi-1}(\fr{gl}_{r|n+s}) \hookrightarrow \cW_{n+1}^\psi,\quad   \cV^{\psi-1}(\fr{gl}_{n+1+r|s}) \hookrightarrow \cW_{n}^\psi,
\end{equation}
allowing us to consider the respective iterate reductions at $f_{n}$ and $f_{n+1}$,
\begin{equation}\label{eq:defW}
        \cW_{n|n+1}^\psi:=H_{f_{n}}H_{f_{n+1}}\cV^{\psi}(\fr{g}),\quad \cW_{n+1|n}^\psi:=H_{f_{n+1}}H_{f_{n}}V^{\psi}(\fr{g}).
\end{equation}
with generating types determined as in Lemma \ref{lem:iterate strong generation}.
By Proposition \ref{prop: splitting free fields}, we have VsA embeddings
\[\cV^{\psi}(\fr{gl}_{r|s}) \hookrightarrow \cW_{n|n+1}^\psi,\quad \cV^{\psi}(\fr{gl}_{r|s})\otimes \cF(2) \hookrightarrow \cW_{n+1|n}^\psi,\]
allowing to consider the cosets
\begin{equation}\label{eq:defA}
\cC_{n|n+1}^\psi:=\T{Com}(\cV^{\psi}(\fr{gl}_{r|s}),\cW_{n|n+1}^\psi),\quad \cC_{n+1|n}^\psi:=\T{Com}(\cV^{\psi}(\fr{gl}_{r|s})\otimes \cF(2),\cW_{n+1|n}^\psi).
\end{equation}
Note that we are using \eqref{eq: affine level shifted} to denote the level, e.g., $\cV^{\psi-1}(\fr{gl}_{r|n+s})=V^{\psi-1-h^{\vee}_{\fr{gl}_{rn+s}}}(\fr{gl}_{r|n+s})=V^{k-n}(\fr{gl}_{r|n+s})$.

The main step in the proof Theorem \ref{thm: iterated} is verifying that $\cC_{n|n+1}^{\psi}$ and $\cC_{n+1|n}^{\psi}$ are one-parameter quotients of $\WNtwo$, i.e., that properties (\text{U1})--(\text{U5}) of Theorem \ref{thm:N=2 W inf} hold.
Specifically, that these algebras:
\begin{itemize}
    \item[$(a)$] have the desired generating type, see Lemma \ref{lem:N=2 gen type}.
    \item[$(b)$] are a conformal extension of $\cN=2$ superconformal algebra, see Lemma \ref{lem:N=2 N=2}.
    \item[$(c)$] admit a choice of strong generators satisfying the diamond property, see Lemma \ref{lem:N=2 diamond property}.
    \item[$(d)$] have an automorphism \eqref{eq:aut}, see Lemma \ref{lem:N=2 auto}.
    \item[$(e)$] are weakly generated by fields of weights at most two (in the sense of \eqref{eq:raise}).
\end{itemize}
Unfortunately, we are unable to directly answer the weak generation. However, we do not need to, thanks to the Reconstruction Theorem.
As a corollary of properties $(a)-(d)$ above we obtain the following.
\begin{corollary}\label{cor:N=2 Atilde}
Let $\widetilde\cC_{n|n+1}^\psi\subset \cC_{n|n+1}^\psi $ and $\widetilde\cC_{n+1|n}^\psi\subset \cC_{n+1|n}^\psi$ be subalgebras weakly generated by fields of weights at most two as in property (U4) in Theorem \ref{thm:N=2 W inf}.
Then, they are one-parameter quotients of $\WNtwo$.
\end{corollary}

In the following, we prove one of our main theorems under the assumption that $(a)$--$(d)$ of $\cC^{\psi}_{n|n+1}$ and $\cC^{\psi}_{n+1|n}$ are already verified.

\begin{theorem}\label{thm: iterated}
Let nilpotents $f_{n+1},f_n$ be as in \eqref{eq: f1}.
Then we have an isomorphism of one-parameter VsAs
\begin{equation}\label{eq: A}
\begin{aligned}
    H_{n,1^s}H_{n+1|1^{n+s}}V^k(\fr{sl}_{n+1|n+s})&\cong H_{n+1|n,1^s}V^k(\fr{sl}_{n+1|n+s}),\\
    H_{n+1,1^r}H_{1^{n+r+1}|n}V^k(\fr{sl}_{n+r+1|n})&\cong H_{n+1,1^r|n}V^k(\fr{sl}_{n+r+1|n})\otimes \cF(2).
\end{aligned}
\end{equation} 
\end{theorem}

\begin{proof}
First, we prove the first isomorphism in \eqref{eq: A}. 
By Lemma \ref{lem: simplicity implies nondeg}, $\cW_{n|n+1}^{\psi}$ is simple and by Corollary \ref{cor:N=2 Atilde}, it is an extension of a one-parameter quotient of $\WNtwo$ by fields with properties as in Theorem \ref{thm:N=2 reconstruction}. Therefore, we have an isomorphism $$ \cW_{n|n+1}^{\psi} \cong\cW^{\cN=2,\psi}(n,0|s).$$
The proof of the second isomorphism follows similarly, where first the Proposition \ref{prop: splitting free fields} is used to obtain an isomorphism 
\[\cW_{n+1|n}^{\psi}\cong\T{Com}(\cF(2),\cW_{n+1|n}^{\psi})\otimes \cF(2),\]
and then followed by the same argument as in $\cW_{n|n+1}^{\psi}$ case.
\end{proof}

\begin{remark}
As a corollary of Theorem \ref{thm: iterated} it follows that principal $\cW$-superalgebras of $\cN=2$ type are extensions of two commuting one-parameter quotients of $\cW_{\infty}$, providing an alternative to the proof to \cite{CKLSS26}[Thm. 8.11].
\end{remark}

\subsection{Proofs of properties (a), (b), (c), and (d)}
Recall that we have defined $\cW_{n|n+1}^{\psi}$ and $\cW_{n+1|n}^{\psi}$ as iterates \eqref{eq:defW}, and $\cC_{n|n+1}^\psi$ and $\cC_{n+1|n}^\psi$ as the respective cosets \eqref{eq:defA}.
\begin{lemma}\label{lem:N=2 gen type}
    Iterate algebra $\cW_{n|n+1}^\psi$ of \eqref{eq:defW} has a strong generating type 
    \begin{equation*}
         \cW\left(1^{r^2+s^2},2^2,\dotsb, n^2,n+1, \left(\frac{n}{2}\right)^{2r},\left(\frac{n}{2}+\frac{1}{2}\right)^{2s} \bigg{|} 1^{2rs},\left(\frac{3}{2}\right)^2,\left(\frac{5}{2}\right)^2,\dotsb, \left(n+\frac{1}{2}\right)^2,\left(\frac{n}{2}\right)^{2s},\left(\frac{n}{2}+\frac{1}{2}\right)^{2r}\right),
    \end{equation*}
    and $\cW_{n+1|n}^\psi$ has two additional odd strong generators of weights one-half.
    Moreover, the generating types of the cosets \eqref{eq:defA} are those of \eqref{eq: n=2 inf}, not necessarily minimal. 
\end{lemma}

\begin{proof}
We perform iterated reduction as in \eqref{eq:defW}.
We discuss in detail only the first the case of $\cW_{n|n+1}^\psi$, since the case of $\cW_{n+1|n}^\psi$ is similar. 
The first reduction yields hook-type algebra $\cW_{n+1}^\psi$ as in \eqref{eq: types Wn}, with affine an subalgebra $\cV^{\psi-1}(\fr{gl}_{r|n+s})$ as in \eqref{eq:affines first}.
We denote by $L_{n+1}$ the Kac-Roan-Wakimoto conformal vector in $\cW^{\psi}_{n+1}$ and $L^{\fr{gl}_{r|n+s}}$ the Sugawara conformal vector in $\cV^{\psi-1}(\fr{gl}_{r|n+s})$. Then, in $\cW^{\psi}_{n+1}$, we have a weight $2$ generator 
\begin{equation} \label{eq: proof of generating type1}
    T_{n+1}:=L_{n+1}+L^{\fr{gl}_{r|n+s}}, \quad   L_{n+1}(z)L^{\fr{gl}_{r|n+s}}(w)\sim 0.
\end{equation}
The remaining strong generators can be chosen so that they are primary for the affine subVsAs, where
\begin{enumerate}
    \item $\{L_{n+1}\}\cup \{W^{j}_{n+1}|\ 3 \leq j\leq {n+1}\}$ with $\Delta_{n+1}(L_{n+1})=2$, $\Delta_{n+1}(W^{j}_{n+1})=j$, transforming as trivial $\fr{gl}_{r|n+s}$-module,
    \item $\{W^{\frac{n+1}{2},j}_{\pm}|\ 1\leq j\leq {n+r+s+1}\}$ of weight $\frac{n+1}{2}$ transforming as $\mathbb{C}^{n|r+s}_{\pm}$ $\fr{gl}_{r|n+s}$-modules.
\end{enumerate}

Next, we reduce at $f_n$.
Since the strong generators $W^{j}_{n+1}$ were chosen to commute with affine subVA, they remain fixed in the second reduction.
The affine subVA again yields a hook type algebra
\begin{equation}
\begin{split}
\cW^{\psi-1}(\fr{gl}_{r|n+s},f_{n})&:  \cW\left(1^{r^2+s^2+1},2,\dotsb,n, \left(\frac{n}{2}\right)^{2s},\left(\frac{n}{2}+\frac{1}{2}\right)^{2r}\bigg{|}1^{2rs}, \left(\frac{n}{2}\right)^{2r},\left(\frac{n}{2}+\frac{1}{2}\right)^{2s}\right).\\
\end{split}
\end{equation}
Further, it admits embeddings of affine algebras 
\begin{equation}
   \cH\otimes \cV^{\psi}(\fr{gl}_{r|s}) \hookrightarrow \cW^{\psi-1}(\fr{gl}_{r|n+s},f_{n}),
\end{equation}
with the Kac-Roan-Wakimoto conformal vector $L_n$. Similarly to \eqref{eq: proof of generating type1}, one can take the weight $2$ generator in $\cW^{\psi-1}(\fr{gl}_{r|n+s},f_n)$
\begin{equation}
    T_{n}:=L_{n}+L^{\cH}+L^{\fr{gl}_{r|s}}, \quad   L_{n}(z)L^{\fr{gl}_{r|s}}(w)\sim 0,\quad L_{n}(z)L^{\cH}(w)\sim 0,\quad \quad L^{\cH}(z)L^{\fr{gl}_{r|s}}(w)\sim 0.
\end{equation}
As before, the remaining strong generators can be chosen so that they are primary for the affine subVAs, where
\begin{enumerate}
    \item $\{H\}\cup\{L_{n}\}\cup\{W^{j}_{n}|\ 3\leq j\leq n\}$ with $\Delta_{n}(H)=1$, $\Delta_{n}(L_n)=2$, $\Delta_{n}(W^{j}_{n})=j$, transforming as a trivial $\fr{gl}_{r|s}$-modules,
    \item $\{\widetilde{W}^{\frac{n}{2},j}_{\pm}| \ 1\leq j \leq r+s\}$ of weight $\frac{n}{2}$, transforming as $\mathbb{C}^{r|s}_{\pm}$ $\fr{gl}_{r|s}$-modules.
\end{enumerate}
Finally, there are generators $\{W^{\frac{n+1}{2},j}_{\pm}| \ 1\leq j \leq r+s\}$ that do not commute with $f_{n}$.
Since they form the top space modules for $\fr{gl}_{r|n+s}$, by Theorem \ref{thm: KW} they admit deformations $\widetilde W^{\frac{n+1}{2},j}_{\pm}$.
The conformal weights are shifted according to the {$h_{n}$-weight} $\mu_{n}\left(\widetilde W^{\frac{n+1}{2},j}_{\pm}\right)$
so that the conformal total weight $\Delta_{n+1|n}$ with respect to the Virasoro element 
\begin{equation}\label{eq: n+1 n virasoro}
T_{n+1|n}:=L_{n+1}+L_{n}+L^{\cH}+L^{\fr{gl}_{r|s}}, \quad L_{n+1}(z)L_{n}(w)\sim 0,\quad L_{n+1}(z)L^{\cH}(w)\sim 0.
\end{equation}
is shifted as
\[\Delta_{n+1|n}\left(\widetilde{W}^{\frac{n+1}{2},j}_{\pm}\right) = \frac{n+1}{2}\pm \mu_n\left(\widetilde{W}^{\frac{n+1}{2},j}_{\pm}\right),\]
giving rise to two towers of odd fields now denoted 
\[G^{\pm}:=\widetilde{W}^{\frac{n+1}{2},1}_{\pm},\quad \widetilde W^{i}_{\pm}:=\widetilde{W}^{\frac{n+1}{2},i}_{\pm}, \quad \Delta_{n+1|n}(\widetilde W^{i}_{\pm})=i+\frac{1}{2},\quad 2\leq i\leq n.\]

By Lemma \ref{lem:iterate strong generation}, the elements $\{L_{n+1},L_n,H,G^{+},G^-\}$ together with higher conformal weight generators
\begin{equation}\label{eq:n=2 normalfields}
\begin{split}
\{\widetilde W^{j}_{n+1}| \ 3\leq j\leq n+1\}\cup\{\widetilde W^{j}_{n}| \ 3\leq j\leq n\}\cup\{\widetilde W^{j}_{\pm}| \ 2\leq j\leq n\}\cup\{\widetilde{W}^{\frac{n}{2},j}_{\pm},\widetilde{W}^{\frac{n+1}{2},j}_{\pm}| \ 1\leq j \leq r+s\}
\end{split}
\end{equation}
strongly and freely generate the iterated reduction $\cW_{n+1|n}^\psi$.
This establishes the strong generation property of the iterate \eqref{eq:defW}.
The proof for the case of $\cW_{n|n+1}^\psi$ differs in the second reduction.
Specifically, instead of \eqref{eq: n+1 n virasoro}, one has to consider the Virasoro field in $\cF(2)$
\begin{equation}
\begin{gathered}
 T_{n|n+1}= L_n+L_{n+1}+L^{\cH}+L^{\fr{gl}_{r|s}} +L^{\cF(2)},\\
 L^{\cF(2)}(z)L^{\cH}(w)\sim 0,\quad L^{\cF(2)}(z)L^{\fr{gl}_{r|s}}(w)\sim 0, \quad L^{\cF(2)}(z)L_{n+1}(w)\sim 0.
\end{gathered}
\end{equation}
Also, the weight of the odd strong generators arising from the off-diagonal blocks starts with weight one-half fields 
\[\phi^{\pm}:=\widetilde{W}^{\frac{n+1}{2},1}_{\pm},\quad G^{\pm}:=\widetilde{W}^{\frac{n+1}{2},2}_{\pm},\quad \widetilde W^{i}_{\pm}:=\widetilde{W}^{\frac{n+1}{2},i}_{\pm}, \quad \Delta_{n+1|n}(\widetilde W^{i}_{\pm})=i+\frac{1}{2},\quad 3\leq i\leq n.\]
giving rise to the strong generating set consisting of $\{L_n,L_{n+1},H,G^{+},G^-,\phi^+,\phi^-\}$ together with
\begin{equation}\label{eq:n=2 normalfields 2}
\begin{split}
\{\widetilde W^{j}_{n+1}| \ 3\leq j\leq n+1\}\cup\{\widetilde W^{j}_{n}| \ 3\leq j\leq n\}\cup\{\widetilde W^{j}_{\pm}| \ 3\leq j\leq n\}\cup\{\widetilde{W}^{\frac{n}{2},j}_{\pm},\widetilde{W}^{\frac{n+1}{2},j}_{\pm}| \ 1\leq j \leq r+s\}.
\end{split}
\end{equation}

Finally, by the same invariant theory argument as in \cite{CKLSS26}, the affine coset $\cC_{n|n+1}^{\psi}$ has the desired generating type \eqref{eq: n=2 inf}, albeit not minimal.
For readers convenience, we recall that new generators arise as pairing between standard and dual standard representations, suggestively denoted
\begin{equation}\label{eq:N=2 pairings}
    \begin{split}
        \widetilde W^{n+d+1,\top} &= \sum_{j=1}^{m} :\!\partial^d\widetilde W^{\frac{n+1}{2},j}_+\widetilde W^{\frac{n+1}{2},j}_-\!:+\dotsb,\quad \widetilde W^{n+d+1,\bot} = \sum_{j=1}^{m} :\!\partial^d\widetilde W^{\frac{n}{2},j}_+\widetilde W^{\frac{n}{2},j}_-\!:+\dotsb,\\
        \widetilde W^{n+d+1,-} &= \sum_{j=1}^{m} :\!\widetilde \partial^d W^{\frac{n}{2},j}_+\widetilde W^{\frac{n+1}{2},j}_-\!:+\dotsb,\quad \widetilde W^{n+d+1,+} = \sum_{j=1}^{m} :\!\partial^d\widetilde W^{\frac{n+1}{2},j}_+\widetilde W^{\frac{n}{2},j}_-\!:+\dotsb.
    \end{split}
\end{equation}
\end{proof}

Next, the uniqueness lemma is used to show that $\cC_{n|n+1}^{\psi}$ is $\cN=2$ superconformal, i.e., it is a conformal extension of an $\cN=2$ superconformal algebra.
The proof for the case of $\cC_{n+1|n}^{\psi}$ is identical since this family is defined as an affine coset including $\cF(2)$.
\begin{lemma}\label{lem:N=2 N=2}
Let $\cA^k$ be a strongly generated one-parameter VsA with properties similar to the cosets \eqref{eq:defA}. 
Specifically, assume that $\cA^k$ is an extension of $\cH^k\otimes \textup{Vir}^{c_{\textup{I}}}\otimes \textup{Vir}^{c_{\textup{II}}}$ with higher conformal weight fields,
where
\begin{enumerate}[(E1)]
\item Weight one field $H \in \cA$ satisfies $H(z) H(w) \sim k (z-w)^{-2}, \quad k\neq 0.$
\item Odd weight three-halves fields $G^{\pm}$ satisfy $H(z) G^{\pm}(w) \sim \pm G^{\pm}(w)(z-w)^{-1}$.
\item Odd weight three-halves fields $G^{\pm}$ pair nontrivially, i.e., OPEs $G^{\pm}(z)G^{\mp}(w)$ are nontrivial.
\item $\cA^k$ has two odd weight five-halves strong generators $W^{2,\pm}$ of Heisenberg charge $\pm 1$.
\end{enumerate}
Here, the conformal weights are given by the total Virasoro field in $\cH^k\otimes \textup{Vir}^{c_{\textup{I}}}\otimes \textup{Vir}^{c_{\textup{II}}}$. Then, one of the following possibilities holds:
\begin{enumerate}[(P1)]
    \item We have an extension \[\textup{Vir}^{\cN=2,c_{\textup{I}}+c_{\textup{II}}+1}\hookrightarrow \cA^{\frac{1}{3}(c_{\textup{I}}+c_{\textup{II}}+1)},\]
    where fields $\{H, G^{\pm}, L\}$ generate $\text{Vir}^{\cN=2,c_{\textup{I}}+c_{\textup{II}}+1}$, and $L=L_{\textup I}+L_{\textup{II}}+\frac{1}{2k}:\!HH\!:$.
    Furthermore, there exists unique (up to scaling) vector that is primary for the total Virasoro field
    \begin{equation}\label{eq:bottom of 2nd diamond}
    W^{2,\bot}:=c_{\textup{II}}L_{\textup{I}}-c_{\textup{I}}L_{\textup{II}}, \quad L(z)W^{2,\bot}(w)\sim 2W^{2,\bot}(w)(z-w)^{-2}+\partial W^{2,\bot}(w)(z-w)^{-1}.
    \end{equation}
    \item We have extensions \[\textup{Vir}^{\cN=2,c_{\textup{I}}+1}\otimes\textup{Vir}^{c_{\textup{II}}} \hookrightarrow \cA^{\frac{1}{3}(c_{\textup I}+1)} \quad \textup{or}\quad  \textup{Vir}^{c_{\textup{I}}}\otimes \textup{Vir}^{\cN=2,c_{\textup{II}}+1} \hookrightarrow \cA^{\frac{1}{3}(c_{\textup{II}}+1)},\]
    where fields $\{H, G^{\pm}, L_{\textup{I}}+\frac{1}{2k}:\!HH\!:\}$ generated a copy of $\text{Vir}^{N=2,c_{\textup{I}}+1}$, and similarly for 
    the second possibility.
\end{enumerate}
\end{lemma}

\begin{proof}
We begin by writing down the ansatz for OPEs $L_{\textup{I}}(z) G^{\pm}(w)$, compatible with Heisenberg symmetry,
\begin{equation} 
\begin{split}
L_{\textup{I}}(z) G^{\pm}(w)   \sim& \left( w^{L_{\textup{I}},G^{+}}_{\partial G^+}   \partial G^+ \pm w^{L_{\textup{I}},G^{+}}_{:HG^+:} :H G^{\pm}: \pm w^{L_{\textup{I}},G^{+}}_{W^{2,+}} W^{2,\pm}\right)(w)(z-w)^{-1}\\
& +w^{L_{\textup{I}},G^{+}}_{G^+} G^{\pm}(w)(z-w)^{-2}.
\end{split} 
\end{equation}
Since $L = L_{\textup{I}} + L_{\textup{II}}+ \frac{1}{2k}:\!HH:$ is a conformal vector for $\cA^k$, this forces
\begin{equation}
\begin{split}
   L_{\textup{II}}(z) G^{\pm}(w)  \sim&\left( (1-w^{L_{\textup{I}},G^{+}}_{\partial G^+} )  \partial G^{\pm}-\left(\frac{1}{k}+ w^{L_{\textup{I}},G^{+}}_{:HG^+:}\right) :H G^{\pm}: \mp w^{L_{\textup{I}},G^{+}}_{W^{2,+}} W^{2,\pm}\right)(w)(z-w)^{-1}\\
   &+\left(\frac{3}{2}-\frac{1}{2k}- w^{L^+,G^{+}}_{G^+}\right) G^{\pm}(w)(z-w)^{-2}.
\end{split}
\end{equation}

Now, we write down the general ansatz for OPE $G^+(z) G^-(w)$, consistent with Heisenberg charge condition,
\begin{equation}
\begin{split}
G^+(z) G^-(w) \sim&  \big(w^{G^+,G^-}_{L_{\textup{I}}} L_{\textup{I}} +w^{G^+,G^-}_{L_{\textup{II}}}L_{\textup{II}} + w^{G^+,G^-}_{:HH:} :\!HH: + w^{G^+,G^-}_{\partial H} \partial H\big)(w)(z-w)^{-1}\\&+ w^{G^+,G^-}_{H} H(w)(z-w)^{-2} + w^{G^+,G^-}_{\B{1}} (z-w)^{-3}.
\end{split}
\end{equation} 
Only nonlinearity arises in coefficient of $W^{\pm}$ in the Jacobi identity $J(G^{\pm},G^{\pm},G^{\mp})$, which is of the form 
$$2w^{L_{\textup{I}},G^{+}}_{W^{2,+}} (w^{G^+,G^{-}}_{L_{\textup{I}}} - w^{G^+,G^{-}}_{L_{\textup{II}}}) =0.$$
Assume that $w^{L_{\textup{I}},G^{+}}_{W^{2,+}}\neq 0$. Then we must have $$w^{G^+,G^{-}}_{L_{\textup{I}}} = w^{G^+,G^{-}}_{L_{\textup{II}}}.$$
By considering further Jacobi relations $J(L_{\textup{I}}+L_{\textup{II}},G^{+},G^-)$, we find the unique solution
\begin{equation}
\begin{split}
G^+(z) G^-(w) \sim&  \left(\frac{w^{G^+,G^-}_{\B{1}}}{k} L_{\textup{I}} +\frac{w^{G^+,G^-}_{\B{1}}}{k} L_{\textup{II}} + \frac{w^{G^+,G^-}_{\B{1}}}{2 k^2} :\!HH\!: +\frac{w^{G^+,G^-}_{\B{1}}}{2k}\partial H\right)(w)(z-w)^{-1}\\&+ \frac{w^{G^+,G^-}_{\B{1}}}{k} H(w)(z-w)^{-2} + w^{G^+,G^-}_{\B{1}}\B{1} (z-w)^{-3},\qquad k=\frac{1}{3}(c_{\textup{I}}+c_{\textup{II}}+1).
\end{split}
\end{equation} 
The existence of \eqref{eq:bottom of 2nd diamond} follows by a direct computation, which establishes (P1).
If $w^{L_{\textup{I}},G^{+}}_{W^{2,+}}=0$, then $W^{2,\pm}$ does not appear in OPEs, so we may impose more Jacobi identities. 
Exhaustive computation implies (P2).
\end{proof}

\begin{corollary}\label{cor:N=2 N=2}
The algebras $\cC_{n|n+1}^\psi$ and $\cC_{n+1|n}^\psi$ in \eqref{eq:defA} are $\cN=2$ superconformal.
\end{corollary}

\begin{proof}
Note that $\cC_{n|n+1}^\psi$ satisfies all features of Lemma \ref{lem:N=2 N=2} except possibly $(E3)$.
Thanks to Lemma \ref{lem: simplicity implies nondeg}, if OPEs $G^{\pm}(z)G^{\mp}(w)$ are zero, then Shapovalov degenerates on the conformal weight subspace of weight three-halves, thus violating simplicity of the iterate ensured by Corollary \ref{cor: simplicity X}.
\end{proof}

Now that we have established the $\cN=2$ superconformality of $\cC_{n|n+1}^{\psi}$ and $\cC_{n+1|n}^{\psi}$, we show that these algebras have $\cN=2$ diamond property (U3). 
\begin{lemma}\label{lem:N=2 diamond property}
The algebras $\cC_{n|n+1}^\psi$ and $\cC_{n+1|n}^\psi$ in \eqref{eq:defA} have $\cN=2$ diamond property.
\end{lemma}

\begin{proof}
 This is a consequence of Lemma \ref{lem:diamonds}.
\end{proof}

Lastly, we establish the automorphism property (U4).

\begin{lemma}\label{lem:N=2 auto}
The algebras $\cC^\psi_{n|n+1}$ and $\cC^\psi_{n+1|n}$ have an order two automorphism 
\[\widetilde\sigma: \widetilde W^{N,\bot}\mapsto (-1)^N\widetilde W^{N,\bot},\quad \widetilde W^{N,\pm} \mapsto(-1)^{N+1} \widetilde W^{N,\mp},\quad \widetilde W^{N,\top}\mapsto (-1)^{N+1} \widetilde W^{N,\top}.\]
\end{lemma}

\begin{proof}
Consider the automorphism $\tau$ defined in \eqref{eq:innersl2}.
Next, consider the composition of the Chevalley automorphism of Lie superalgebras with $\tau$ to obtain
\begin{equation}\label{eq:auto}
\sigma(x) = -(x)^{\T{sT}}\circ\tau,\quad 
    \begin{bmatrix}
A & B \\
C & D\
\end{bmatrix}^{\T{sT}}
=
\begin{bmatrix}
A^{\T{T}} & C^{\T{T}} \\
-B^{\T{T}} & D^{\T{T}} \\
\end{bmatrix}.
\end{equation}
This is an automorphism of the Lie superalgebra $\gg$, which fixes the $\fr{sl}_2$-triple identically, and clearly fixing $f_{n+1}$, and $f_{n}$.
Therefore, by Lemma \ref{lem: auto}, it descends to the iterates $\cW_{n+1|n}^\psi$ and $\cW_{n|n+1}^\psi$. 
Next, since it preserves the affine subVsA of type $\fr{gl}_{r|s}$ (and $\cF(2)$ in the case of $\cW_{n+1|n}^\psi$), it follows that it descends to the cosets $\cC_{n|n+1}^\psi$, and $\cC_{n+1|n}^\psi$ as well.
Note that this automorphism is of order four on fields $\{\widetilde{W}^{\frac{n}{2},j},\widetilde{W}^{\frac{n+1}{2},j} | \ 1\leq j\leq r+s\}$, while it is of order two on the remaining generators in \eqref{eq:n=2 normalfields}.
By an argument similar to the one used in the proof of \cite{CKLSS26}[Thm. 6.1], the automorphism $\widetilde\sigma$ has the desired form \eqref{eq:aut}, via the \eqref{eq:N=2 pairings}. 
\end{proof}

\section{Equivalence of $\cW^{1/2}_{1|1\times \infty}$ and $\cW^{-1/2}_{1|1\times \infty}$, and $D_4$-symmetry}\label{sec:Winf-1/2}
Recall from Definition \ref{def:X} the $X$-algebras $X^{\psi}_{K,L,M,N}$ as one parameter VsAs.
Then these algebra can be realized as an extension 
\begin{equation}\label{eq: extension}
    X_{K,L,M,N}^{\psi} \hookleftarrow Y^{\psi}_{L,M,K}\otimes Y^{-\psi+1}_{M,N,L}.
\end{equation}
by two sets of odd strong generators $W^{\rho+i,\pm}$ for $1\leq i\leq L-N$ of conformal weights $\rho+i$, where $\rho$ is as in \eqref{def: rho}.
In particular, we note that the generating type of the $X$-algebras with fixed $\rho$ can be described in a uniform way for $K,L,M,$ and $N$. This suggests the following conjecture of Proch\'azka and Rap\v{c}\'ak.
\begin{conjecture}[Sect. 6.1 and 6.3, \cite{PR}]\label{conj: WXinf}
The following claims hold:
\begin{enumerate}
    \item There exists a universal two-parameter freely generated VsA $\cW^{\rho}_{1|1\times\infty}$ giving rise to all $X$-algebras with fixed $\rho$ as one-parameter quotients.
    \item These algebras come in pairs of stably equivalent partners; 
algebra $\cW^{\rho}_{1|1\times\infty}$ and $\cW^{-\rho}_{1|1\times\infty}$ are stably equivalent, to be explicit, 
\[\cW^{-\rho}_{1|1\times\infty}\cong \cW^{\rho}_{1|1\times\infty}\otimes\cF(4\rho).\]
\end{enumerate}
\end{conjecture}
The $\cW_{\infty}^{\cN=2}$ algebra is the case where two infinite tower of odd extension fields begin in weights $\frac{3}{2}$, namely the $G^+$ and $G^-$ fields of the $\cN=2$ superconformal algebra, so we identify
$\cW_{1|1\times\infty}^{1/2}=\cW^{\cN=2}_{\infty}$.
In this section, we establish $\rho=-\frac{1}{2}$ case of Conjecture \ref{conj: WXinf}, and study further properties of $\cW^{-1/2}_{1|1\times \infty}$.

\subsection{Algebra $\cW_{1|1\times \infty}^{-1/2}$}
Our aim here is to extend the structure of the $X$-algebras with $\rho=-\frac{1}{2}$ to the universal freely generated two-parameter VsA defined as
    \begin{equation}\label{eq: inf stable equiv}
    \cW_{1|1\times \infty}^{-1/2} := \WNtwo\otimes \cF(2).
    \end{equation}
It is immediate that the structure constants are rational functions belonging to the localized ring $S^{-1}\mathbb{C}[c,\lambda]$ where $S=\{c,c-1,c+3\}$, $\lambda$ denotes the same constant as in \eqref{lambda}, and $c$ is the central charge of the $\cN=2$ subalgebra, and is of the strong generating type
        \begin{equation} \label{eq: n=2 inf} \cW\bigg(1, 2^2, 3^2, 4^2, \dots\Bigg| \ \Big(\frac{1}{2}\Big)^2,\Big(\frac{3}{2}\Big)^2,\Big(\frac{5}{2}\Big)^2,\Big(\frac{7}{2}\Big)^2,\dots\bigg).\end{equation}
        
\begin{proposition}\label{prop: W inf -1/2}
 $\cW_{1|1\times \infty}^{-1/2}$ classifies the quotients $X_{K,L,M,N}^{\psi}$  with $\rho=-\frac{1}{2}$ and $M$ or $L$ zero. 
    That is, for each algebra $X_{K,L,M,N}^{\psi}$, there exists a VsA ideal $I_{K,L,M,N}\subset \cW_{1|1\times \infty}^{-1/2}$ generated by the truncation curve $\xi_{K,L,M,N}\in \mathbb{C}(c,\lambda)$ such that 
    \begin{equation}\label{fermi truncation}
       \cW_{1|1\times \infty}^{-1/2}/I_{K,L,M,N} \cong X_{K,L,M,N}^{\psi}
    \end{equation} 
    after an appropriate localization.
\end{proposition}

\begin{proof}
Recall that the structure constants are rational functions of $c$ and $\lambda$ localized along a finite set $S$. 
Now consider any one-parameter quotient of $\cW^{\cN=2}_{\infty}$ along some truncation $\xi_{K,L,M,N}(c,\lambda)$ with at least one of the labels $M$ or $L$ being zero.
Then Theorem \ref{thm: iterated} applies, and we have an isomorphism of one-parameter VsA, localized along some finite subset corresponding to the truncation relations \eqref{eq: N=2 truncations}.
\end{proof}

Now, we show the key feature of the algebra \eqref{eq: inf stable equiv}, namely, that it is an extension of a tensor product of $\cW_{\infty}$ algebras.
Let $\omega$ be the scaling constant of second diamond $W^2$ as in \eqref{lambda}, and denote by $D$ the positive root of the quadratic irrational satisfying
\begin{equation}
    D^2=(c-9)^2 (c-1)^2 c^2 \lambda ^2+32 (c-1) c (c+3)^3 \omega.
\end{equation}
Denote the quantities
\begin{equation}
\begin{aligned}\label{def: c and lambda}
   c_{D}:=\frac{(c-1)^2 c^2 \lambda }{2 D }+\frac{c}{2},\quad  \lambda_D:=   \frac{2 D  \left(D -3 (c-1)^2 c \lambda \right)}{(c-1) (D -(c-9) (c-1) c
   \lambda ) \left(5 D+3 c (c-1)^2 \lambda \right)}.
\end{aligned}
\end{equation}

\begin{theorem}\label{thm:W-1/2 extension}
The VsA $\cW_{1|1\times \infty}^{-1/2}$ is a conformal extension of Heisenberg algebra and two commuting copies of $\cW_{\infty}$ algebras
\begin{equation}
    \cW_{1|1\times \infty}^{-1/2}\hookleftarrow \cH^{1+\frac{c}{3}}\otimes\cW_{\infty}(c_{D},\lambda_{D})\otimes \cW_{\infty}(c_{-D},\lambda_{-D}),
\end{equation}
for 
\[c\neq 1, \quad c\neq -3, \quad D\neq0, \quad D\neq (c-9)(c-1)c\lambda, \quad D\neq\frac{3}{5}c(c-1)^2\lambda.\]
Moreover, the Galois automorphism $D\mapsto -D$ of the base ring $S^{-1}\mathbb{C}[c,\lambda][D]$ exchanges two $\cW_{\infty}$ type subalgebras.
In terms of the shifted levels, we have the following relations
\begin{equation}
    \begin{aligned}
        \lambda_-=&\frac{\psi  (\psi +1)}{(\delta -(n-1) \psi) (\delta -(n+1) \psi +2) (\delta -(n+3)
   \psi -2)} &c_-= \frac{(\delta -n \psi ) (\delta -(n+1) \psi +1) (\delta -(n+2) \psi -1)}{\psi  (\psi +1)}\\
    \lambda_+=&\frac{\psi  (\psi +1)}{(\delta -(n-2) \psi +3) (\delta -n \psi -1) (\delta -(n+2) \psi
   +1)}&c_+=-\frac{(\delta -n \psi ) (\delta -(n-1) \psi +2) (\delta -(n+1) \psi +1)}{\psi  (\psi
   +1)}
    \end{aligned}
\end{equation}
\end{theorem}

\begin{proof}

Recall that algebra $\cW_{1|1\times \infty}^{-1/2}$ is a defined over a localized polynomial ring $S^{-1}\mathbb{C}[c,\lambda]$.
We make an ansatz on fields $W^2_{\pm}$ and $W^3_{\pm}$ of weights two, and three, in the universal two-parameter algebra $\cW_{1|1\times \infty}^{-1/2}$
\[W^{2}_{\pm} =\sum_{\Delta(\Omega)=2}C_{\Omega,\pm}\Omega ,\quad W^{3}_{\pm} = \sum_{\Delta(\Omega)=3}C_{\Omega,\pm}\Omega, \qquad C_{\Omega,\pm} \in S^{-1}\mathbb{C}[c,\lambda].\]
The remaining strong generators are determined recursively as in $\cW_{\infty}$,
\[W^{N+1}_{\pm}:=(W^3_{\pm})_{(1)}W^{N}_{\pm}.\]
Impose the following constraints:
\begin{enumerate}
    \item OPE relations of $W^i_{\pm}(z)W^j_{\pm}(w)$ satisfy those of $\cW_{\infty}(c_{\pm},\lambda_{\pm})$ for $i+j\leq 7$.
    \item there is no nontrivial Jacobiator of conformal weight less than 9.
    \item generators $W^i_{\pm}$ and $W^j_{\pm}$ commute for $i+j\leq 7$.
     \item generators $W^2_{\pm},W^3_{\pm}$ commute with Heisenberg generator $H+:\!bc\!:$.
\end{enumerate}
The conditions (1-4) form a finite system of algebraic equations in $C_{\Omega,\pm}$.
We can solve this system explicitly, and among several solutions we find the desired generators with parameters \eqref{def: c and lambda}, see Appendix \ref{appW} for explicit formulas.
The universality of $\cW_{\infty}$ allows us to identify two commuting homomorphic images $\cW_{\pm,\infty}$ of $\cW_{\infty}$ inside $\cW_{1|1\times \infty}^{-1/2}$ via maps
\begin{equation}
    \iota_{\pm}:\cW_{\infty}(c_{\pm D},\lambda_{\pm D})\to \cW_{\pm,\infty} \subset \cW_{1|1\times \infty}^{-1/2}.
\end{equation}

It remains to see that maps $\iota_{\pm}$ are isomorphisms. 
Consider algebras $X^{\psi}_{N+r,N+1+s,r,s}$ enjoying the factorization
\[X^{\psi}_{N+r,N+1+s,r,s} \hookleftarrow \pi\otimes Y^{\psi}_{N+1+s,r,N+r}\otimes Y^{-\psi+1}_{r,s,N+1+s},\quad r=0 \quad \text{or}\quad s=0,\]
for the rank $1$ Heisenberg VA $\pi$.
Since for every integer $N\geq 9$ the lowest conformal weight singular vector appears in some conformal weights exceeding $N$, subalgebras $\cW_{\pm,\infty}$ are freely generated.
Since $c,\lambda$ do not satisfy any relations, neither do $c_{D},\lambda_D$ as is readily seen from the explicit forms \eqref{def: c and lambda}.
Therefore, we conclude the desired claim $\cW_{\infty}(c_{\pm D},\lambda_{\pm D}) \cong\cW_{\pm,\infty}$.
\end{proof}

\subsection{Dualities and equivalences}
Recall the affine cosets $\cC^{\cN=2,\psi}(n,r|s)$ in \eqref{eq: def C n=2}. As in \cite{CKLSS26}, we use special notations to denote the \textit{simple} algebras of the $\cN=2$ family by 
\begin{equation}
\begin{aligned}
\cD^{\psi}_{1/2}(n,s)&:=\cC^{\cN=2,\psi}(n,0|s+1)=\textup{Com}(\pi,X^{\psi}_{n+1,n+s+1,0,s+1}),\\
\cE^{\psi}_{1/2}(n,r)&:=\cC^{\cN=2,\psi}(n,r|0)=\textup{Com}(\pi,X^{\psi}_{n+r+1,n,r,0}),
\end{aligned}
\end{equation}
 where the subscript $1/2$  is used to denote the $\rho=\frac{1}{2}$ family.
\begin{theorem}{\cite[Thm. 9.2]{CKLSS26}}\label{thm: FF N=2}
There are Feigin-Frenkel type dualities enjoyed by the simple one-parameter quotients of the two-parameter algebra $\WNtwo$,
\begin{equation}\label{eq:FF}
    \cD^{\psi}_{1/2}(n,m)\cong  \cD^{\psi^{-1}}_{1/2}(m,n),\quad \cE^{\psi}_{1/2}(n,m)\cong  \cE^{\psi^{-1}}_{1/2}(m,n).
\end{equation}
\end{theorem}
We can similarly denote the analogous algebras of the $\rho=-\frac{1}{2}$ family
\[   \cD^{\psi}_{-1/2}(n,s):=\textup{Com}(\pi,X^{\psi}_{n+s+1,n+1,s+1,0}), \quad \cE^{\psi}_{-1/2}(n,r):=\textup{Com}(\pi,X^{\psi}_{n,n+r+1,0,r}),\]
but only the family $\cE^{\psi}_{-1/2}(n,r)$ appears in the Corollary \ref{cor: simplicity X}. As a corollary, we obtain the following.
\begin{theorem}\label{thm: FF-1/2}
There are Feigin-Frenkel type dualities enjoyed by the algebra $\cW_{1|1\times \infty}^{-1/2}$.
\begin{equation}\label{eq:FF2}
    \cE^{\psi}_{-1/2}(n,m)\cong  \cE^{\psi^{-1}}_{-1/2}(m,n).
\end{equation}
\end{theorem}
\begin{proof}
    This follows from combining Theorems \ref{thm: iterated} with \ref{thm: FF N=2}.
\end{proof}

Recall the stable equivalences from Definition \ref{def:stable equiv}.
As a corollary of Propositions \ref{prop: W inf -1/2} 
we obtain the following.
\begin{theorem}\label{thm: flip}
There are dualities enjoyed by the algebra $\cW_{1|1\times \infty}^{-1/2}$
\begin{equation}\label{eq:flip}
    \cE^{\psi}_{-1/2}(n,m)\cong \cE^{-\psi}_{1/2}(n,m)\otimes \cF(2),
\end{equation}
showing that the two algebras are stably equivalent over $\cF$.
\end{theorem}
Dualities \eqref{eq:FF}, \eqref{eq:FF2}, \eqref{eq:flip} can be considered in terms the $X$-diagrams discussed in the introduction.
We finish this section by noting the following.
\begin{proposition}
The two dualities \eqref{eq:FF}, \eqref{eq:FF2}, and the flip transition \eqref{eq:flip} generate the $D_4$ group. 
\end{proposition}
\begin{proof}
Follows by a straightforward group theory computation.
\end{proof}

\section{Application to collapsing levels}\label{sec:collapsing}

For $\cW$-algebras $\cW^{\psi}(\gg,f)$ with $\psi=k+h^{\vee}$, we denote its simple quotient by $\cW_{\psi}(\gg,f)$. Then for $\gg^{\natural}=\gg^f_0$, we have embeddings of affine VAs $V^{k^{\natural}}(\gg^{\natural})\hookrightarrow \cW^{\psi}(\gg,f)$ for some level $k^{\natural}$.
We say the level $k$ is $f$-\textit{conformal} if there is a conformal embedding
\begin{equation} \label{eq: collapsing}
   L^{k^{\natural}}(\gg^{\natural})\hookrightarrow \cW_{\psi}(\gg,f),
\end{equation}
where $L^{k^{\natural}}(\gg^{\natural})$ is the simple quotient of the affine VA. 
If moreover the inclusion \eqref{eq: collapsing} is an isomorphism, the level $k$ is called \textit{collapsing}. In this section, we apply Theorem \ref{thm: iterated} to $\cW$-algebras $\cW^{\cN=2}(n,r|0)$ and $\cW^{\cN=2}(n,0|s)$ in \eqref{eq: def W n=2} at collapsing levels to obtain conformal extensions of $\cW$-algebras to $\cW$-algebras of different types. In particular, we use the results in \cite{AACLMFP}, which studies the conformal extensions of affine VAs to $\cW$-algebras.

For convenience, we inherit all the notation from Section \ref{sec:iterated}. Moreover, for $\cW$-algebras $\cW^{\psi}_{n+1}, \cW^{\psi}_{n|n+1}, \cdots$, we denote their simple quotients by $\cW_{n+1,\psi}, \cW_{n|n+1,\psi}, \cdots$.
We recall partition $\mathcal{P}$ of the Proposition 4.1 of \cite{AACLMFP}.

\begin{proposition}[{\cite[Proposition 4.2]{AACLMFP}}] \label{prop:collapsing}
The conformal levels for $\cW^\psi(\fr{sl}_{N|M+R},f)$, for nilpotent elements f attached to partitions $\mathcal{P}$, with respect to half the supertrace form on $\fr{sl}_{n|m}, m \neq n$ are given by
    \begin{equation}
    \begin{aligned}
        k_1 =&-h^{\vee}+\frac{h^{\vee}}{q+1}, &k_2 =-h^{\vee}+\frac{h^{\vee}-1}{q},\quad k_3 =&-h^{\vee}+\frac{h^{\vee}+1}{q}, &k_4 =-h^{\vee}+\frac{h^{\vee}-g}{q-1},
    \end{aligned}
\end{equation}
where $g=\mu_1-\nu_1$.
For $\fr{psl}_{m|m}$, the conformal levels are $k_2,k_3,k_4$.
\end{proposition}

Note that the dual Coxeter number of $\fr{sl}_{n+1|n+s}$ is $h^{\vee}=1-s$ and that of $\fr{sl}_{n+r+1|n}$ is $h^{\vee}=r+1$.

\begin{theorem}\label{thm: collapsing}
There is a quotient $\widetilde\cW^{1-\psi}(\fr{gl}_{n+s},f_{n,1^s})$ of $\cW^{1-\psi}(\fr{gl}_{n+s},f_{n,1^s})$ with conformal embedding
\begin{equation}\label{eq:collapsing n=2}
\begin{split}
\phi: \widetilde\cW^{1-\psi}(\fr{gl}_{n+s},f_{n,1^s}) \hookrightarrow \cW_{\psi}(\fr{sl}_{n+1|n+s},f_{n+1|n,1^s})
\end{split}
\end{equation}
at the following levels
\begin{equation}\label{eq: s collapse}
\begin{aligned}
\psi_1 &=  - \frac{s-1}{n+2} &\psi_2 &=  - \frac{s}{n+1}& \psi_3 &=  - \frac{s-2}{n+1} &\psi_4 &=  - \frac{s}{n}.
\end{aligned}
\end{equation}
Moreover, the level $\psi_4$ is collapsing, i.e., the map $\phi$ is an isomorphism.
Similarly, we have
\begin{equation}\label{eq:collapsing n=2}
\phi:\widetilde\cW^{1-\psi}(\fr{gl}_{n+r+1},f_{n+1,1^r})\otimes \cF(2)\hookrightarrow\cW_{\psi}(\fr{sl}_{n+r+1|n},f_{n+1,1^r|n})
\end{equation}
for some quotient $\widetilde\cW^{1-\psi}(\fr{gl}_{n+r+1},f_{n+1,1^r})$ of $\cW^{1-\psi}(\fr{gl}_{n+r+1},f_{n+1,1^r})$
at the following levels
\begin{equation}\label{eq: r collapse}
\begin{aligned}
\psi_1 &=  - \frac{r+1}{n+1} &\psi_2 &=  - \frac{r+2}{n}   & \psi_3 &=  - \frac{r}{n}  &\psi_4 &=  - \frac{r+2}{n-1}.
\end{aligned}
\end{equation}
Moreover, level $\psi_3$ is collapsing, i.e., the map $\phi$ is an isomorphism.
\end{theorem}

\begin{proof}
First, we consider the algebra $\cW_{n|n+1}^{\psi}$.
Assume that level $k$ is $f_{n+1}$-conformal so that Proposition \ref{prop:collapsing} applies; 
specifically, that we have a conformal embedding of an affine VA into a simple hook-type $\cW$-algebra
 \[\iota:V^{k'}(\fr{gl}_{n+s})\hookrightarrow\cW_{n+1,\psi}, \quad k\in\{k_1,k_2,k_3,k_4\}, \quad k'=-k-n.\]
Let $I_{\psi}$ denote the universal VA ideal of the hook-type algebra $\cW^{\psi}_{n+1}$, so that $V^{k'}(\gg\gl_{n+s})\subset I_{\psi}$. For the simple quotient $\cW_{n+1,\psi}$, we have the obvious exact sequence
\[0 \to I_\psi \hookrightarrow \cW^\psi_{n+1}\twoheadrightarrow \cW_{n+1,\psi}\to 0.\]
Thanks to the exactness of $H_{f_{n}}$ on the category $KL_k(\fr{gl}_{n+s})$ ensured by \cite[Theorem 4.5.9]{Ar15}, the second reduction $H_{f_{n}}$ yields again an exact sequence
\[0 \to H_{f_{n}}I_{\psi} \hookrightarrow \cW_{n|n+1}^{\psi}\twoheadrightarrow H_{f_n}\cW_{n+1,{\psi}}\to 0,\]
where the iterate of the simple algebra $H_{f_n}\cW_{n+1,\psi}$ surjects onto the simple quotient $\cW_{n|n+1,\psi}$. 
Thus, we find a conformal embedding
\[H_{f_n}\circ\iota:\cW^{\psi'}(\fr{gl}_{n+s},f_{n})\hookrightarrow\cW_{n|n+1,\psi} \]
for $\psi'=k'+n+s$.
Finally, Theorem \ref{thm: iterated} implies that we have a conformal embedding of $\cW$-algebras
\[H_{f_n}\circ \iota:\cW^{\psi'}(\fr{gl}_{n+r+1},f_{n+1})\hookrightarrow\cW_{\psi}(\fr{sl}_{n+r+1|n},f_{n+1|n}),\]
at the levels specified in \eqref{eq: s collapse}.
Furthermore, since the admissible level $k_2$ is known to be collapsing \cite{AvEM24}, the above map is in fact an isomorphism.

Lastly, we consider the case of $\cW_{n+1|n}^\psi$, where we assume $k$ to be $f_{n}$-collapsing, $r=0$ as before in Proposition \ref{prop:collapsing}.
The values of levels appearing in \eqref{eq:collapsing n=2} are again quoted from Proposition \ref{prop:collapsing}.
Then the argument is identical, where difference arises after the second reduction via appearance of two fermions $\cF(2)$.
\end{proof}

\section{Duality via kernel vertex algebras}\label{sec:diaomond}

As an application, we can consider the duality $\cD^\psi(n, m) \cong \cD^{\psi^{-1}}(m, n)$ from the viewpoint of the kernel VAs of $S$-duality \cite{CG}.

Let $N=n+m$ and consider $f_{n,1^m}$ and $f_{m,1^n}$, let $\psi = k+N$ and define $\ell$ by $\frac{1}{k+N}+\frac{1}{\ell+N} =1$, and let $P^+$ be the weight lattice of $\fr{sl}_N$.
Define $\iota: P^+ \rightarrow \mathbb Z/N \mathbb Z$ by $\iota(\lambda) = r$ if $\lambda - \omega_r \in Q$, where $\omega_r$ is the $r$-th fundamental weight and with the convention that $\omega_0 =0$, and $Q$ is the root lattice. 
Set
\begin{equation}
\begin{split}
    A^1[\fr{sl}_{n+m}, \psi] &= \bigoplus_{\mu \in P^+} V_{\mu}^k\otimes V^{\ell}_{\mu'}\otimes V_{\sqrt{N}\mathbb{Z}+\frac{\iota(\mu)}{\sqrt{N}}}, \\
    A^1[\fr{sl}_{n+m},f_{n,1^m},\psi ] &= \bigoplus_{\mu \in P^+}H_{f_{n,1^m}}(V_{\mu}^k)\otimes V^{\ell}_{\mu'}\otimes V_{\sqrt{N}\mathbb{Z}+\frac{\iota(\mu)}{\sqrt{N}}}, \\
    A^1[\fr{sl}_{n+m},f_{m,1^n}, \psi] &= \bigoplus_{\mu \in P^+} V_{\mu}^k\otimes H_{f_{m,1^n}}(V^{\ell}_{\mu'})\otimes V_{\sqrt{N}\mathbb{Z}+\frac{\iota(\mu)}{\sqrt{N}}}, \\
    A^1[\fr{sl}_{n+m},f_{n,1^m},f_{m,1^n}, \psi] &= \bigoplus_{\mu \in P^+}H_{f_{n,1^m}}(V_{\mu}^k)\otimes H_{f_{m,1^n}}(V^{\ell}_{\mu'})\otimes V_{\sqrt{N}\mathbb{Z}+\frac{\iota(\mu)}{\sqrt{N}}}.
    \end{split}
\end{equation}
The first object is called a \textit{quantum geometric Langlands kernel VA} \cite{CG}. For generic $\psi$, it can be given the structure of a simple VsA \cite{Mor}. The even and odd part of this VsA are also described in \cite{Mor}. In particular, the top levels corresponding to the standard representation and its conjugate are both odd and of conformal weight $\frac{N}{2}$. The simple VsA structure is true for the other three objects; this is conjectured \cite[Conj.1.1]{CL2} and it follows now from Proposition \ref{prop:simple} together with Theorem \ref{thm: hamiltonian via convolution}.
Note that Theorem 1.2 of \cite{CL2} is stated under the assumption that this simplicity conjecture is true. Thus, it is now an unconditional theorem as follows.

Let $J$ be the Heisenberg field of $\cW^\psi(\mathfrak{sl}_{n+m}, f_{n,1^m})$ normalized in the usual way, i.e. such that $\cW^\psi(\mathfrak{sl}_{n+m}, f_{n,1^m})$ is integer graded by Heisenberg weight. 
Denote by $\gamma$ the Heisenberg field of $V_{\sqrt{N}\mathbb{Z}}$. 
 We normalize $\gamma$ so that it has level $N$, ensuring that $V_{\sqrt{N}\mathbb{Z}}$ is integer graded by Heisenberg weight as well.
 Set
\begin{equation}\label{eq:HeisenbergVOAs}
 H = \frac{N}{m}J -\gamma. 
\end{equation}
\begin{theorem}[{\cite[Theorem 1.2]{CL2}}] \label{thm:dualityconjecture}
    Let $\pi^H$ be described as in \eqref{eq:HeisenbergVOAs}. For generic $\psi=k+m+n$ and $\widetilde{\psi}=l+m+n$ satisfying $(1-\psi)(1-\widetilde{\psi})=1$, we have
        \begin{equation}
\begin{split}
\textup{Com}\big(\cV^{\psi-1}(\fr{sl}_m) \otimes \pi^H, A^1[\fr{sl}_{n+m},f_{n,1^m},\psi ]\big) &\cong \cW^{1-\widetilde{\psi}}(\gs\gl_{m|n+m}, f_{m|1^{n+m}}), \\
\textup{Com}\big(\cV^{\widetilde{\psi}-1}(\fr{sl}_n) \otimes \pi^{H_2}, A^1[\fr{sl}_{n+m},f_{m,1^n},\psi ]\big) &\cong \cW^{1-\psi}(\gs\gl_{n|n+m}, f_{n|1^{n+m}}).
\end{split}
\end{equation}
Here, the second statement is equivalent to the first one by swapping the roles of $n, m$ and $k, \ell$, where $H_2$ is  constructed in the same way as $H$. 
\end{theorem}
The argument of \cite{CL2} is a character argument of 8 pages and thanks to new ideas a shorter proof is now possible. First a preparational proposition. 
The proof of the next proposition is similar to the one of Proposition 5.4 of \cite{CGN}.
\begin{proposition}\label{prop:simplicity_coefficients}
    Let $V$ be a VsA that is an extension of a mutually commuting pair of sub VsAs $W, C$, such that $W$ is simple and acts completely reducibly, and hence
    \[
    V = \bigoplus_{i \in I} W_i \otimes C_i
    \]
    for some index set $I$ and the $W_i$ are inequivalent simple $W = W_0$ modules. Let $M$ be a simple $V$-module that contains $W$ as a direct summand. Then 
    \[
    M = \bigoplus_{i \in I} W_i \otimes M_i
    \]
    with each $M_i$ a possibly zero $C$-module and $M_0$ is simple as a $C$-module.
\end{proposition}
\begin{proof}
   Let $M_0$ be the multiplicity space of $W_0$ in $M$, that is $M_0 = \text{Hom}_{W-\text{mod}}(W_0, M)$. Since $M$ is simple, it is generated by $W_0 \otimes M_0$. Also, since an intertwiner of type ${X}\choose{W_0 \ W_i}$ can only have $W_i$ as image, the only possibility is that 
   \[
    M = \bigoplus_{i \in I} W_i \otimes M_i,
    \]
    where the multiplicity spaces $M_i=\textup{Hom}_{W\textup{-mod}}(W_i,M)$ have to be $C$-modules, but they can also be empty. Let $N_0$ be a nonzero $C$-submodule of $M_0$ and let $N$ be the $V$-module generated by $| \, 0 \, \rangle_W \otimes N_0$ with the vacuum $| \, 0 \, \rangle_W$ of $W$, that is, 
\[
N = \text{span}_{\mathbb C}\{ v_{(n)} u \,|\, v \in V,\, u \in | \, 0 \, \rangle_W \otimes N_0,\, n \in \mathbb Z \}. 
\]
Since $v_{(n)} u \in W_i \otimes M_i$ if $v \in W_i \otimes C_i$, it follows that
\[
N \cap (W_0 \otimes M_0) = \text{span}_{\mathbb C}\{ v_{(n)} u | v \in W \otimes C, u \in | \, 0 \, \rangle_W \otimes N_0, n \in \mathbb Z \}
= W_0 \otimes N_0 .
\]
Since $M$ is simple, we have $N = M$. Hence,
$W_0 \otimes M_0 = M \cap (W_0 \otimes M_0) = W_0 \otimes N_0$, that is, $N_0=M_0$, i.e., $M_0$ is simple.
 \end{proof}
 \subsection*{A new proof of Theorem \ref{thm:dualityconjecture}}
\begin{proof}
We only prove the first statement. Set $B^\ell := \text{Com}\left(V^{k+n-1}(\fr{sl}_m) \otimes \pi^H, A^1[\fr{sl}_{n+m},f_{n,1^m},\psi ]\right)$, and we show the isomorphism by comparing the decomposition of $B^{\ell}$ and $\cW$-algebra.

First, to observe $B^{\ell}$, we decompose $A^1[\gs\gl_{n+m},f_{n,1^m},\psi]$. The $\cW$-algebra $\cW^\psi(\gs\gl_{n+m}, f_{n,1^m})$ has as affine subVA $V^{k+n-1}(\fr{gl}_m) \cong V^{k+n-1}(\fr{sl}_m) \otimes \pi^J$ with $\pi^J$ a rank one Heisenberg VA with generator $J$ of level $-\frac{m(m+n-n\psi)}{n+m}$. With this normalization $\cW^\psi(\gs\gl_{n+m}, f_{n,1^m})$ is integer graded by Heisenberg weight. Recall that $\psi = k+n+m$ and for generic $k+n-1$, the category of ordinary weight modules (the Kazhdan-Lusztig category) of $\gs\gl_m$ is completely reducible. 
Hence, for every $\mu \in P^+_{n+m}$ 
\[
H_{f_{n,1^m}}(V^k_\mu) \cong \bigoplus_{\substack {\nu \in P^+_m \\ r \in \frac{1}{n+m}\mathbb Z}} V^{k+n-1}_\nu \otimes \pi^J_r \otimes C^\psi_{(\nu, r), \mu},
\]
for certain (possibly zero) multiplicity spaces $C^\psi_{(\nu, r), \mu}$, which are modules for the coset $$\cC^\psi(n, m) = \text{Com}(\cV^{\psi-1}(\gg\gl_m), \cW^{\psi}(\gs\gl_{n+m}, f_{n,1^m})).$$ 

\noindent {\bf Step 1:} The $C^\psi_{(0, r), \lambda}$ are either zero or simple:

By Theorem 4.1 of \cite{ACK}, the coset $\text{Com}(\cV^{\psi-1}(\gs\gl_m), \cW^{\psi}(\gs\gl_{n+m}, f_{n,1^m}))$ is a simple VA. $H_{f_{n,1^m}}(V^k_\mu)$ is simple for all irrational $k$ \cite[Theorem 5.1]{CDN}. Hence, the multiplicity spaces
\[
\bigoplus_{ r \in \frac{1}{n+m}\mathbb Z}  \pi^J_r \otimes C^\psi_{(0, r), \mu}
\]
are simple as $\text{Com}(\cV^{\psi-1}(\gs\gl_m), \cW^\psi (\gs\gl_{n+m}, f_{n,1^m}))$-modules by Proposition \ref{prop:simplicity_coefficients}. Thus, by \cite[Proposition 2.6]{CKLR}, the $C^\psi_{(0, r), \lambda}$ are simple modules for $\cC^\psi(n, m)$ if non-zero. 

\noindent {\bf Step 2:} Obtain a decomposition of $B^\ell$ from that of $A^1[\gs\gl_{n+m},f_{n,1^m}, \psi]$:

 Denote by $\gamma$ the Heisenberg field of $V_{\sqrt{N}\mathbb{Z}}$ inside $A^1[\gs\gl_{n+m},f_{n,1^m},\psi]$. 
 We normalize $\gamma$ so that it has level $N$, ensuring that $V_{\sqrt{N}\mathbb{Z}}$ is also integer graded by Heisenberg weight.
 We denote the Fock modules of weight $r, s$ by $\pi^J_r, \pi^\gamma$. 
 Let 
\begin{equation}\label{eq:HeisenbergVOAs}
 H = \frac{N}{m}J -\gamma \qquad \text{and} \qquad  
\phi = (J-\gamma) + \frac{n\psi}{N}\gamma . 
\end{equation}
Then $H, \phi$ are orthogonal and chosen such that $\pi^J_{\frac{m}{N}} \otimes \pi^\gamma_1 \cong \pi^H_0 \otimes \pi^\phi_{\frac{n(\psi-1)}{N}}$. 
Thus we get the decomposition
\begin{equation}
    \begin{split}
A^1[\fr{sl}_{n+m},f_{n,1^m},\psi ] &= \bigoplus_{\mu \in P^+_{n+m}}H_{f_{n,1^m}}(V_{\mu}^k)\otimes V^{\ell}_{\mu'}\otimes V_{\sqrt{N}\mathbb{Z}+\frac{i(\mu)}{\sqrt{N}}} \\
&= \bigoplus_{\mu \in P^+_{n+m}}  \bigoplus_{\substack {\nu \in P^+_m \\ r \in \frac{1}{n+m}\mathbb Z}} \bigoplus_{s \in \mathbb Z} V^{k+n-1}_\nu  \otimes C^\psi_{(\nu, r), \mu} \otimes V^{\ell}_{\mu'}\otimes \pi^J_r \otimes \pi^\gamma_s \\
&= \bigoplus_{\mu \in P^+_{n+m}}  \bigoplus_{\substack {\nu \in P^+_m \\ r \in \frac{1}{n+m}\mathbb Z}} \bigoplus_{s \in \mathbb Z} V^{k+n-1}_\nu \otimes C^\psi_{(\nu, r), \mu} \otimes V^{\ell}_{\mu'}\otimes \pi^H_{\frac{N}{m}r-s} \otimes \pi^\phi_{\frac{n\psi}{N}s + (r-s)} \\
    \end{split}
\end{equation}

 It follows immediately that
\[
B^\ell = \bigoplus_{\mu \in P^+_{n+m}}  \bigoplus_{s \in \mathbb Z} C^\psi_{(0, s\frac{m}{N}{}), \mu} \otimes V^{\ell}_{\mu'} \otimes \pi^\phi_{\frac{(\psi -1) n}{N}s }
\]

\noindent {\bf Step 3:} Conformal weight considerations for the simplicity of $B^{\ell}$:

The conformal weight of the top level of $V_{\lambda}^k\otimes V^{\ell}_{\lambda'}\otimes V_{\sqrt{N}\mathbb{Z}+\frac{i(\lambda)}{\sqrt{N}}}$ is 
\[
\frac{\lambda(\lambda+2\rho)}{2(k+N)} + \frac{\lambda'(\lambda'+2\rho)}{2(\ell +N)} + \frac{\iota(\lambda)^2}{2N} = 
\frac{\lambda^2}{2} +\rho\lambda + \frac{\iota(\lambda)^2}{2N}. 
\]
Quantum Hamiltonian reduction reduces this weight by $\lambda x$ where in our case $x$ is the sum of the first $n-1$ fundamental weights of $\gs\gl_{n+m}$, that is the conformal weight of the top level of $H_{f_{n,1^m}}(V_{\lambda}^k)\otimes V^{\ell}_{\lambda'}\otimes V_{\sqrt{N}\mathbb{Z}+\frac{i(\lambda)}{\sqrt{N}}}$ is 
\[
 \frac{\lambda^2}{2} + (\rho-x)\lambda + \frac{\iota(\lambda)^2}{2N}. 
\]
This is zero for $\lambda =0$, it is equal to $\frac{N}{2} - \frac{n-1}{2} = \frac{m+1}{2}$ for $\lambda \in  \{\omega_1, \omega_{n+m-1}\}$ and strictly greater than $\frac{m+1}{2}$ otherwise. These considerations ensure that Theorem 4.1 of \cite{ACK} applies and hence $B^\ell$ is a simple VA for generic $\psi$.

\noindent{\bf Step 4:} Check level of the Heisenberg field in $B^{\ell}$:

The field $\phi$ in \eqref{eq:HeisenbergVOAs} is contained in $B^{\ell}$ and has level $-\frac{(N-n\psi) n(\psi-1)}{N}$. Rescale it by $\frac{n(\psi-1)}{N}$ so that the rescaled field has level
\[
-\frac{N(N-n\psi)}{n(\psi-1)} = \frac{m'}{n'}(n'\psi' +m'-n')
\]
with $m'=N, n'=m$ and $\psi'$ related to $\psi$ via $\psi + \frac{1}{\psi'} =1$. We note that this is precisely the formula for the level of the normalized Heisenberg field of $\cW^{-\ell - m + 1}(\gs\gl_{m|n+m}, f_{m|1^N})$, see \cite[Lemma 3.6]{CL2}. 

\noindent{\bf Step 5:} Invoke the reconstruction Theorem \cite[Theorem 9.5]{CL2}:

 As the top level of $H_{f_{n,1^m}}(V^k_\lambda) \otimes \pi^\gamma_r$ for  $\lambda \in  \{\omega_1, \omega_{n+m-1}\}$ is one-dimensional it must be a vacuum vector for $V^{k+n-1}(\gs\gl_m)$. $H$ is precisely chosen in such a way that this top level is also a vacuum vector for $\pi^H$. Thus $C^\psi_{(0, \frac{m}{N}), \omega_1}, C^\psi_{(0, -\frac{m}{N}), \omega_{n+m-1}}$ are non-zero.

Thus, $B^\ell$ is a conformal extension of $\cC^\psi(n, m) \otimes V^\ell(\gg\gl_{n+m})$ by fields in the standard representation and its conjugate of conformal weight $\frac{m+1}{2}$. The extension fields are odd, see \cite{Mor}. Note that by the triality \cite[Theorem 1.1]{CL2}, we have
\[
\cC^\psi(n, m) \cong  \text{Com}(V^{\ell}(\gg\gl_{n+m}), \cW^{-\ell - m + 1}(\gs\gl_{m|n+m}, f_{m|1^{N}})). 
\]
Therefore, combining this with Step 4, one can apply the reconstruction Theorem \cite[Theorem 9.5]{CL2} to conclude that $B^\ell$ contains a homomorphic image of $\cW^{-\ell - m + 1}(\gs\gl_{m|n+m}, f_{m|1^N})$ as a subalgebra. Since $\cW^{-\ell - m + 1}(\gs\gl_{m|n+m}, f_{m|1^N})$ is simple for generic $\ell$ \cite[Theorem 3.6]{CL2}, it follows that $B^{\ell}$ contains the $\cW$-algebra itself as a subVA.
However, Theorem 4.11 of \cite{CL2} tells us that for generic levels 
\[
\cW^{-\ell - m + 1}(\gs\gl_{m|n+m}, f_{m|1^N}) \cong \bigoplus_{\lambda\in P^+_{n+m}}\bigoplus_{s \in \mathbb Z} D^\psi_{s, \lambda} \otimes V^{\ell}_{\lambda'} \otimes \pi^\phi_{s }
\]
and each $D^\psi_{s, \lambda}$ is a simple non-zero module for $\cC^\psi(n, m)$. 
Thus, the only possibility is that $C^\psi_{(0, s\frac{m}{N}), \lambda} \cong D^\psi_{s, \lambda}$ and  $\cW^{-\ell - m + 1}(\gs\gl_{m|n+m}, f_{m|1^N}) \cong B^\ell$.

\end{proof}

\begin{figure}[h!] 
    \centering
     \begin{tikzpicture}[>=stealth, scale=3]
      \node (T) at ( 0,  1) {$A^1[\fr{sl}_{N},f_{n,1^m},f_{m-1,1^{n+1}},\psi] $};
      \node (L) at (-1,  0) {$ \cW^{1-\widetilde{\psi}}(\gs\gl_{m|N}, f_{m|m-1,1^{n+1}})$};
      \node (R) at ( 1,  0) {$ \cW^{1-\psi}(\gs\gl_{n+1|N}, f_{n+1|n,1^{m}})$};
      \node (B) at ( 0, -1) {$\cD^{1-\widetilde{\psi}}_{1/2}(m-1,n)\cong \cD^{1-\psi}_{1/2}(n,m-1)$};

      \draw[->] (T) -- node[above left]  {$\cV^{\psi-1}(\fr{gl}_m)-\textup{Com}$} (L);
      \draw[->] (T) -- node[above right] {$\cV^{\widetilde{\psi}-1}(\fr{gl}_{n+1})-\textup{Com}$} (R);
      \draw[->] (L) -- node[below left]  {$\cV^{\widetilde{\psi}-1}(\fr{gl}_{n+1})-\textup{Com}$} (B);
      \draw[->] (R) -- node[below right] {$\cV^{\psi-1}(\fr{gl}_{m})-\textup{Com}$} (B);
    \end{tikzpicture}\qquad
    \caption{Kernel VA interpretation of the Feigin-Frenkel type duality.}
    \label{fig:Xduality1}
\end{figure}
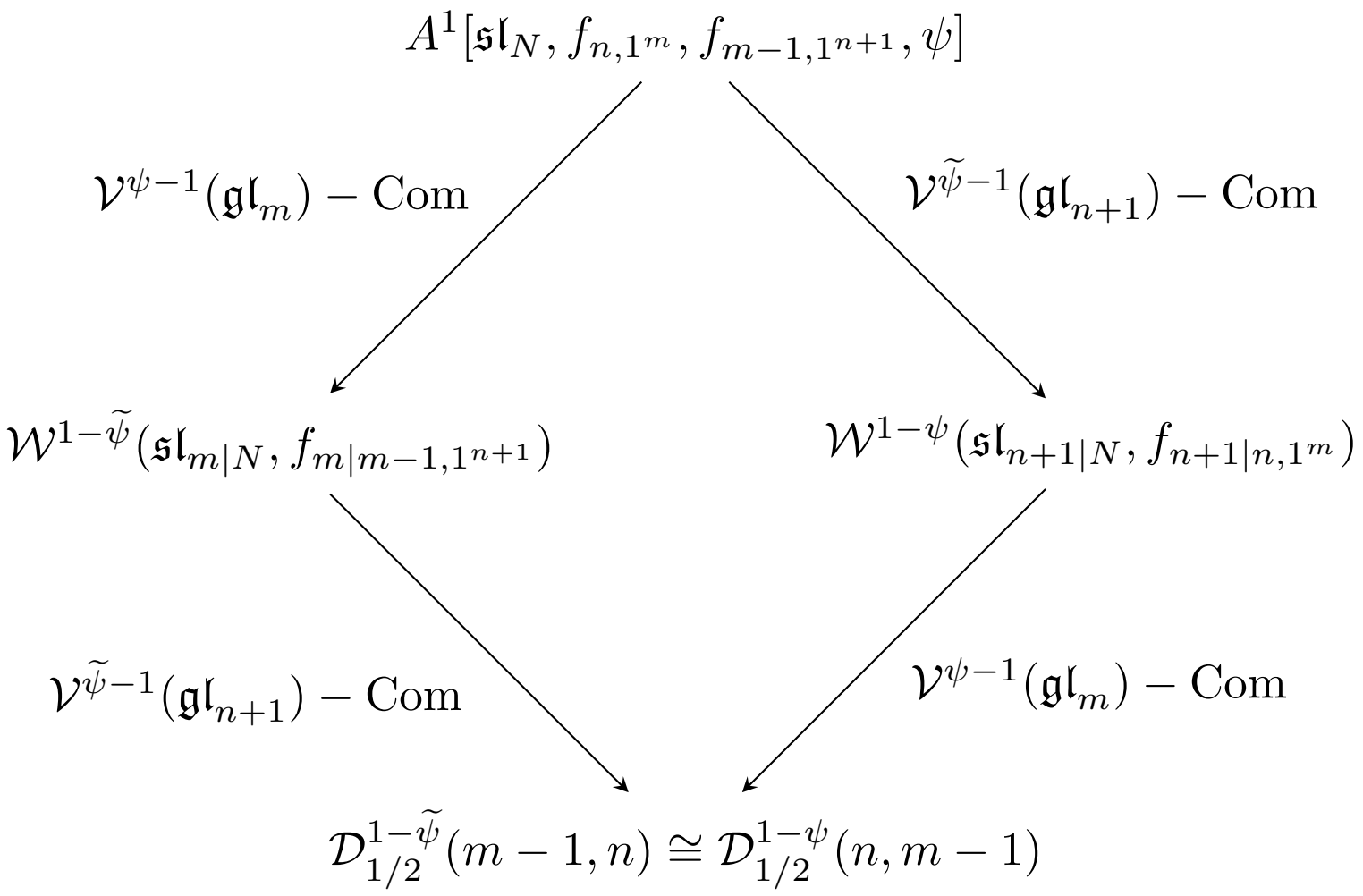

Finally, using Theorem \ref{thm:dualityconjecture} and the iterated reduction Theorem \ref{thm:iterate reduction}, the dualities in Theorem \ref{thm: FF N=2} can be explained naturally via the commutativity of the coset functors. Fix $N=m+n$, $\psi=k+N$ and $\widetilde{\psi}=l+N$ so that $(1-\psi)(1-\widetilde{\psi})=1$. From Theorem \ref{thm:dualityconjecture}, one has
\begin{equation}
\begin{split}
\text{Com}\big(\cV^{\psi-1}(\fr{gl}_m), A^1[\fr{sl}_{n+m},f_{n,1^m},\psi ]\big) &\cong \cW^{1-\widetilde{\psi}}(\gs\gl_{m|n+m}, f_{m|1^N}), \\
\text{Com}\big(\cV^{\widetilde{\psi}-1}(\fr{gl}_{n+1}), A^1[\fr{sl}_{n+m},f_{m-1,1^{n+1}},\psi ]\big) &\cong \cW^{1-\psi}(\gs\gl_{n+1|n+m}, f_{n+1|1^N}).
\end{split}
\end{equation}
Thus, via Theorem \ref{thm: iterated}, we get 
\begin{equation}
\begin{split}
\text{Com}\big(\cV^{\psi-1}(\fr{gl}_m), A^1[\fr{sl}_{n+m},f_{n,1^m},f_{m-1,1^{n+1}}, \psi ]\big) &\cong \cW^{1-\widetilde{\psi}}(\gs\gl_{m|n+m}, f_{m|m-1,1^{n+1}}), \\
\text{Com}\big(\cV^{\widetilde{\psi}-1}(\fr{gl}_n), A^1[\fr{sl}_{n+m},f_{n,1^m}, f_{m-1,1^{n+1}},\psi ]\big) &\cong \cW^{1-\psi}(\gs\gl_{n+1|n+m}, f_{n+1|n, 1^{m}}).
\end{split}
\end{equation}
and hence,
\begin{equation}
\begin{split}
\mathcal D^{1-\psi}_{1/2}(n, m-1) &= \text{Com}\left(\cV^{\psi-1}(\fr{gl}_{m}), \cW^{1-\psi}(\gs\gl_{n+1|n+m}, f_{n+1|n, 1^{m}})\right) \\
&= \text{Com}\left(\cV^{\psi-1}(\fr{gl}_{m}) \otimes V^{\widetilde{\psi}-1}(\fr{gl}_{n+1}), A^1[\fr{sl}_{n+m},f_{n,1^m}, f_{m-1,1^{n+1}},\psi ]\right)\\
&= \text{Com}\left(\cV^{\widetilde{\psi}-1}(\fr{gl}_{n+1}), \cW^{1-\widetilde{\psi}}(\gs\gl_{m|n+m}, f_{m|m-1,1^{n+1}})\right)\\
&= \mathcal D_{1/2}^{1-\widetilde \psi}(m-1, n).
\end{split}
\end{equation}
This can be summarized as a diagram in Figure \ref{fig:Xduality1}.

\begin{figure}[h!] 
    \centering
     \begin{tikzpicture}[>=stealth, scale=3]
      \node (T) at ( 0,  1) {$A^1[\fr{sl}_{N},f_{n,1^m},f_{m+1,1^{n-1}},\psi] $};
      \node (L) at (-1,  0) {$ \cW^{\widetilde{\psi}-1}(\gs\gl_{N|m}, f_{m+1,1^{n-1}|m})\otimes \cF(2)$};
      \node (R) at ( 1,  0) {$ \cW^{\psi-1}(\gs\gl_{N|n-1}, f_{n,1^m|n-1})\otimes \cF(2)$};
      \node (B) at ( 0, -1) {$\cE^{\widetilde{\psi}-1}_{-1/2}(m,n-1)\cong \cE^{\psi-1}_{-1/2}(n-1,m)$};

      \draw[->] (T) -- node[above left]  {$\cV^{\psi-1}(\fr{gl}_m)-\textup{Com}$} (L);
      \draw[->] (T) -- node[above right] {$\cV^{\widetilde{\psi}-1}(\fr{gl}_{n-1})-\textup{Com}$} (R);
      \draw[->] (L) -- node[below left]  {$\cV^{\widetilde{\psi}-1}(\fr{gl}_{n-1})-\textup{Com}$} (B);
      \draw[->] (R) -- node[below right] {$\cV^{\psi-1}(\fr{gl}_{m})-\textup{Com}$} (B);
    \end{tikzpicture}\qquad
    \caption{Kernel VA interpretation of the Feigin-Frenkel type duality.}
    \label{fig:Xduality2}
\end{figure}
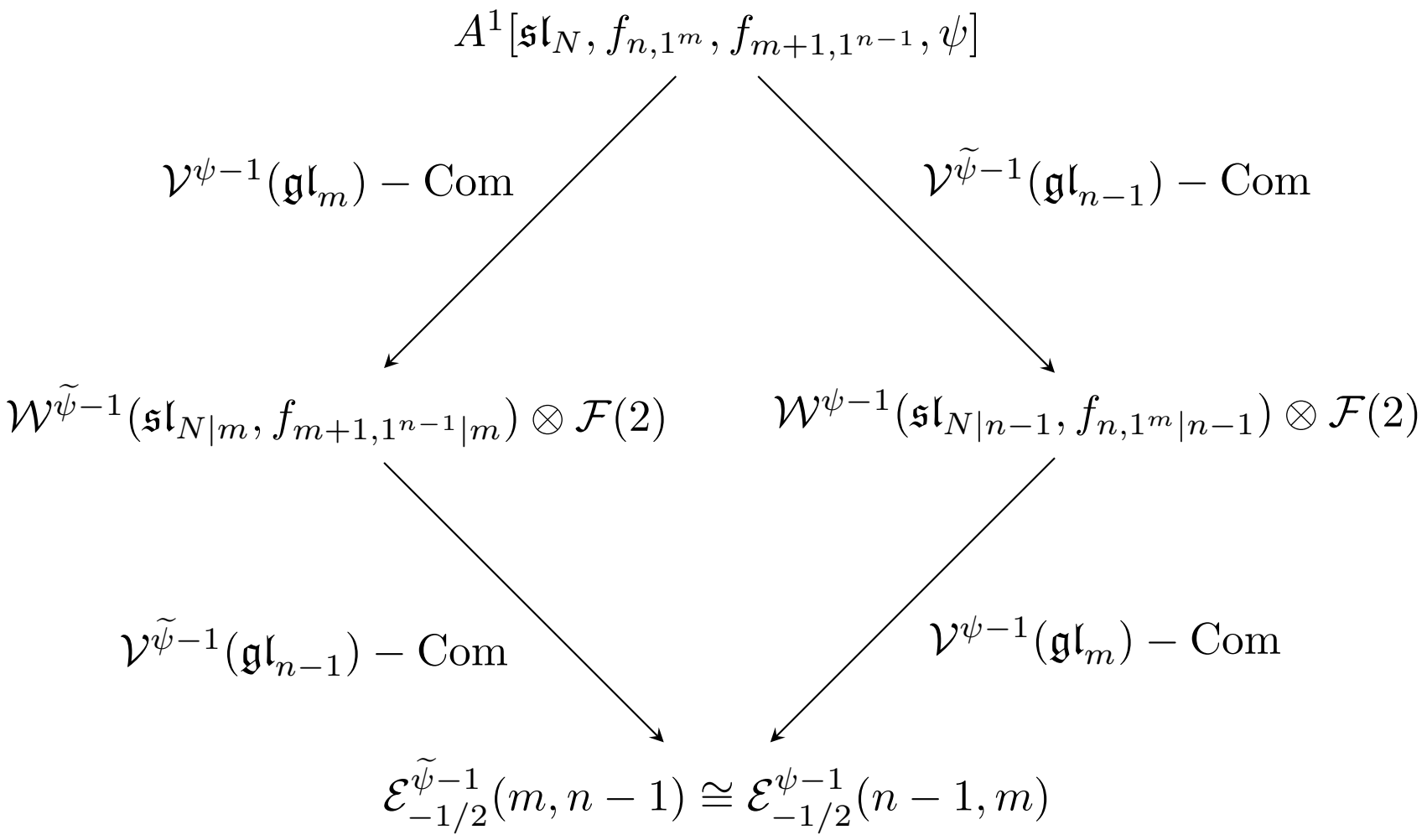

One can explain the duality for $\cE^{\psi}_{1/2}(m,n)$ similarly, which can be summarized as in Figure \ref{fig:Xduality2}.

\appendix

\section{Explicit forms of low-weight generators of $\cW_{\pm,\infty}\subset \cW^{-1/2}_{1|1\times\infty}$}\label{appW}
The strong generators of the commuting Virasoros have the form 
\begin{equation}\label{eq: W2}
\begin{split}
    W^{2}_{\pm}&:=\frac{1}{2}T^2\pm\frac{1}{2D}Q^2\\
    \end{split}
\end{equation}
where $T^2$ and $Q^2$ are given by
\begin{equation}
\begin{split}
    T^2&:=L-\frac{c}{2(c+3)}(:\!b\partial c\!:-:\!\partial bc\!:)-\frac{3}{c+3}:\!bcH\!:-\frac{3}{2(c+3)}:\!HH\!:.\\
    Q^2&:=(c+3)c(c-1)(L-4W^{2,\bot})+\frac{9(c-1)^2}{c+3}:\!bcH\!:+\frac{\sqrt{3}\sqrt{9(c-1)^4c^2\lambda^2-D^2}}{\sqrt{c+3}}(:\!bG^-\!:+:\!cG^+\!:)\\
    &+\frac{3(c-1)^2c^2\lambda}{2(c+3)}(:\!b\partial c\!:-:\!\partial bc\!:).
    \end{split}
\end{equation}
Note that here we have made a specific choice of generators that satisfy $\sigma W^{2}_{\pm} = W^{2}_{\pm} $, where $\sigma$ is an extension of the $\WNtwo$ automorphism \eqref{eq: N=2 automorphism} by that of the fermion algebra $b\leftrightarrow c$.
Without such a choice, in fact a whole 1-parameter family of solutions can be found, but they are all related to the \eqref{eq: W2} by an appropriate rotation.

Similar, but more complicated formulas hold for weight three generators $W^{3}_{\pm}$
\begin{equation}
\begin{split}
    C_{:bcL:}&=\frac{3 \Omega  \left(D -3 (c-1)^2 c \lambda \right) \left(D -c \left(c^2-10
   c+9\right) \lambda \right)}{4 (c-1) c (c+3)^2 \left(c \left(c^2+6 c-7\right) \lambda
   +D \right)},\\
       C_{:bcHH:}&=-\frac{9 \Omega  \left(D -3 (c-1)^2 c \lambda \right) \left(D -c
   \left(c^2-10 c+9\right) \lambda \right)}{2 (c-1) c (c+3)^3 \left(c \left(c^2+6
   c-7\right) \lambda +D \right)},\\
   C_{:bcW^{2,\bot}:}&=-\frac{6 \Omega  \left(D -3 (c-1)^2 c \lambda \right)}{(c+3) \left(c \left(c^2+6
   c-7\right) \lambda +D \right)},\\
   C_{:bHG^{-}:}&=\frac{3 A D  \Omega  \left(D -c \left(c^2-10 c+9\right) \lambda
   \right)}{(c-1) c (c+3)^2 \left(c \left(c^2+6 c-7\right) \lambda +D \right)},\quad C_{:cHG^{+}:}=-C_{:bHG^{-}:},\\
  C_{:b\partial cH:}&= -\frac{9 \Omega  \left(D -3 (c-1)^2 c \lambda \right) \left(D -c
   \left(c^2-10 c+9\right) \lambda \right)}{8 c (c+3)^3 \left(c \left(c^2+6 c-7\right)
   \lambda +D \right)},\quad C_{:\partial bcH:}=-C_{:b\partial cH:},\\
   C_{:b\partial G^-:}&=\frac{D  \Omega  \left(D -c \left(c^2-10 c+9\right) \lambda \right)
   A}{4 (c-1) c (c+3) \left(c \left(c^2+6 c-7\right)
   \lambda +D \right)},\quad C_{:c\partial G^+:}=-C_{:b\partial G^-:},\\
  C_{:b\partial^2c:}&= -\frac{\Omega  \left(D -3 (c-1)^2 c \lambda \right) \left(D -c \left(c^2-10
   c+9\right) \lambda \right)}{16 (c+3)^3 \left(c \left(c^2+6 c-7\right) \lambda +D
   \right)},\quad C_{:\partial^2bc:}=C_{:b\partial^2c:},\\
   C_{:bW^{2,-}:}&= \frac{2 D  \Omega  A}{c \left(c^2+6 c-7\right)\lambda +D},\quad C_{:cW^{2,+}:}= C_{:bW^{2,-}:},\\
   C_{:HHH:}&= -\frac{3 \Omega  \left(D -c \left(c^2-10 c+9\right) \lambda \right) \left(c
   \left(c^2+14 c-15\right) \lambda +D \right)}{2 (c-1) c (c+3)^3 \left(c
   \left(c^2+6 c-7\right) \lambda +D \right)},\\
   C_{:HW^{2,\bot}:}&=\frac{2 \Omega  \left(c \left(c^2-34 c+33\right) \lambda -3 D \right)}{(c+3)
   \left(c \left(c^2+6 c-7\right) \lambda +D \right)},\\
   C_{:LH:}&=\frac{\Omega  (D -(c-9) (c-1) c \lambda ) ((c-1) c (c+9) \lambda +D )}{(c-1)
   c (c+3)^2 ((c-1) c (c+7) \lambda +D )},\\
  C_{:G^+G^-:}&= -\frac{3 \Omega  (D -(c-9) (c-1) c \lambda ) ((c-1) c (5 c+3) \lambda +D
   )}{4 (c-1) c (c+3)^2 ((c-1) c (c+7) \lambda +D )},\\
  C_{:\partial b G^-:}&= -\frac{3 A D  \Omega  (D -(c-9) (c-1) c \lambda )}{4 c (c+3)^2 ((c-1) c
   (c+7) \lambda +D )},\quad C_{:\partial c G^+:}=-C_{:\partial b G^-:},\\
  C_{:\partial b \partial c:}&=  \frac{\Omega  (D -(c-9) (c-1) c \lambda ) \left(D -3 (c-1)^2 c \lambda
   \right)}{4 (c+3)^3 ((c-1) c (c+7) \lambda +D )},\\
  C_{\partial L}&= \frac{3 \Omega  (D -(c-9) (c-1) c \lambda ) ((c-1) c (5 c+3) \lambda +D )}{8
   (c-1) c (c+3)^2 ((c-1) c (c+7) \lambda +D )},\\
    C_{\partial^2 H}&= \frac{\Omega  (D -(c-9) (c-1) c \lambda ) ((c-4) D +(c-1) c ((c-9) c-24)
   \lambda )}{8 (c-1) c (c+3)^2 ((c-1) c (c+7) \lambda +D )},\\
   C_{W^{3,\bot}}&= -\frac{4 (c-1) c (c+3) \Omega }{3 ((c-1) c (c+7) \lambda +D )},\\
   C_{W^{2,\top}}&= \Omega.
    \end{split}
\end{equation}
where we set 
\[A=-\frac{\sqrt{3} \sqrt{9 (c-1)^4 c^2 \lambda ^2-D ^2}}{2 \sqrt{c+3} D },\quad \Omega=-\frac{2 \sqrt{\frac{2}{3}} \sqrt{c-1} c (c+3)^{3/2} ((c-1) c (c+7) \lambda -D
   )}{D  \sqrt{-3 (c-9) c^2 (c-1)^3 \lambda ^2+2 (c-21) c (c-1) D  \lambda +5
   D ^2}}.\]
   In the above, $\Omega$ is chosen to match the normalization of the $W^3_{\pm}$ fields in (\cite{Lin21} Sec. 5, Postulate 3),
   \[W^3_{\pm}(z)W^3_{\pm}(w)\sim \frac{c_{\pm D}}{3}(z-w)^{-6}+\dotsb.\]

\end{document}